\documentclass[11pt,a4paper]{article}

\usepackage{jheppub}

\usepackage[T1]{fontenc}
\usepackage[utf8]{inputenc}

\usepackage{amsthm}
\usepackage{mathtools}
\usepackage{bm}

\usepackage{subcaption}

\usepackage{xcolor}
\usepackage{enumitem}
\usepackage{booktabs}
\usepackage{tabularx}

\hypersetup{
  bookmarksopen=true,
  colorlinks=true,
  linkcolor=blue,
  citecolor=blue,
  urlcolor=blue
}

\preprint{RIKEN-iTHEMS-Report-26, STUPP-26-308
}

\title{Lorentzian quantum cosmology with backreaction of matter}

\author[a,b]{Masazumi Honda,}
\author[b]{Daisuke Kogure,}
\author[b]{and Kentaroh Yoshida}

\affiliation[a]{
RIKEN Center for Interdisciplinary Theoretical
and Mathematical Sciences (iTHEMS),
Wako, Saitama 351-0198, Japan
}

\affiliation[b]{
Graduate School of Science and Engineering,
Saitama University,
255 Shimo-Okubo, Sakura-ku,
Saitama 338-8570, Japan
}

\emailAdd{masazumi.honda-at-riken.jp}
\emailAdd{kogure.d.816-at-ms.saitama-u.ac.jp}
\emailAdd{kenyoshida-at-mail.saitama-u.ac.jp}

\abstract{
We study how matter backreaction affects Lorentzian quantum cosmology using an exactly solvable minisuperspace model of four-dimensional Einstein gravity coupled to a homogeneous scalar field.
We ask how the initial and final values of the scalar field affect which saddle-point geometries contribute to the transition amplitude.
For suitable boundary data, an analysis based on Picard--Lefschetz theory reveals a contributing saddle in the lower half of the complex lapse plane whose semiclassical weight in the transition amplitude is exponentially suppressed. 
As in the corresponding sector of Jackiw--Teitelboim quantum cosmology, this saddle is of no-boundary type by the lapse-based criterion and of tunneling type by the amplitude-based criterion.
We also identify parameter regions in which the set of contributing saddles changes across a Stokes line.
We use resurgence to analyze one such jump and show that the additional contribution from the lower-half-plane saddle exactly cancels the discontinuity in the Borel resummation around a real saddle, leaving the full transition amplitude continuous.
We further show that tensor perturbations around lower-half-plane saddles are Gaussian suppressed, whereas those around upper-half-plane saddles exhibit inverse-Gaussian enhancement, relating the lapse-based classification to perturbative stability.
Comparing the fixed-background approximation with the fully coupled theory, we find that matter backreaction brings a wider range of boundary data into the regime where an exponentially suppressed lower-half-plane saddle can contribute.
On a fixed background, the linearized scalar equation about the potential minimum can also admit nontrivial solutions that vanish at both boundaries. 
These Dirichlet zero modes disappear at finite parameter values in the fully coupled theory.
}
\begin{document}

\date{\today}
\maketitle

%%%%%%%%%%%%%%%%%%%%%%%%%%%%%%%%%%%%%%%%%%%%%%%%%%%%%%%%%%%
%%%%%%%%%%%%%%%%%%%%%%%%%%%%%%%%%%%%%%%%%%%%%%%%%%%%%%%%%%%
\section{Introduction}
%%%%%%%%%%%%%%%%%%%%%%%%%%%%%%%%%%%%%%%%%%%%%%%%%%%%%%%%%%%
%%%%%%%%%%%%%%%%%%%%%%%%%%%%%%%%%%%%%%%%%%%%%%%%%%%%%%%%%%%

Quantum cosmology aims to describe the origin and early-time evolution of the Universe within a quantum framework. 
In the path-integral approach, cosmological transition amplitudes and, with an appropriate boundary prescription, wave functions of the Universe are formally represented as sums over geometries and matter-field configurations satisfying prescribed boundary data \cite{PhysRevD.28.2960,PhysRevD.38.2468}. 
Two well-known proposals for the wave function of the Universe are the Hartle--Hawking no-boundary proposal \cite{PhysRevD.28.2960} and Vilenkin's tunneling proposal \cite{PhysRevD.30.509}.\footnote{
For early proposals on the quantum creation of the Universe, see Refs.~\cite{ADLinde_1984,RUBAKOV1984280, zeldovich1984quantum,Linde1984QuantumCreation}. For a recent review of the no-boundary proposal,
see Ref.~\cite{LEHNERS20231}.
}
The former was originally formulated in terms of a Euclidean path integral, whereas the latter is usually characterized by an outgoing-wave boundary condition for the Wheeler--DeWitt equation. These proposals provide distinct prescriptions that have played a central role in discussions of the quantum creation of the Universe from ``nothing'' \cite{VILENKIN198225}. 
The action of the Euclidean Einstein gravity is unbounded below under conformal rescalings of the metric, and the resulting divergence of the naive path integral over real Euclidean metrics is known as the conformal factor problem~\cite{GIBBONS1978141}.
This motivated the study of steepest-descent contours in the space of
complex metrics by Halliwell and Louko~\cite{PhysRevD.39.2206}.
Feldbrugge, Lehners, and Turok subsequently applied Picard--Lefschetz
theory \cite{Pham1983, witten2010, 10.1098/rspa.1991.0119,10.1098/rspa.1997.0122} to the Lorentzian lapse integral~\cite{PhysRevD.95.103508}.
In this formulation, the original oscillatory integral is defined by deforming the integration contour into a suitable combination of Lefschetz thimbles. 
This method makes it possible to determine which complex saddle points contribute to the gravitational path integral. 
This approach has been applied to several minisuperspace models and has clarified the relation between Lorentzian path integrals, tunneling saddle points, no-boundary saddle points, and Stokes phenomena \cite{PhysRevD.95.103508, PhysRevD.110.083508,Bramberger:2019zks, vrcy-y61l, PhysRevD.98.066003,PhysRevD.105.043529,PhysRevD.96.043505,PhysRevLett.122.201302,Fanaras_2022,Narain2021GaussBonnet,Narain2022Surprises,Ailiga2024LorentzianRobin,PhysRevD.109.023504,PhysRevD.111.063503, PhysRevD.97.023509,Chou:2024sgk,Honda2026,Honda:2026joe,PhysRevD.103.106008,JCAP.2022.01.008,PhysRevD.109.043525}. 

In four-dimensional pure Einstein gravity with a positive cosmological constant, Picard-Lefschetz analyses imply that the saddle contributing to the amplitude for creation from nothing is of tunneling type~\cite{PhysRevD.95.103508,PhysRevD.110.083508}.\footnote{
One subtlety concerns the range of the lapse integral. The result quoted here assumes $N\in \mathbb{R}_+$ in the original path integral.
On a contour from $-\infty$ to $+\infty$ passing above $N=0$, only tunneling saddles contribute~\cite{PhysRevD.97.023509}. If the contour passes below $N=0$, Hartle--Hawking saddles also contribute and dominate the background  amplitude~\cite{PhysRevD.96.043505,PhysRevD.97.023509,z59k-v3l8}.
For recent discussions on lapse contours in several gravitational setups, see e.g.~\cite{PhysRevD.111.066014,Honda:2026joe,Matsui:2026pax,Miyaji:2026zon}.
}
This tunneling saddle has an exponentially suppressed semi-classical weight, yet tensor fluctuations around it are
enhanced~\cite{PhysRevD.97.023509,PhysRevLett.119.171301}.
Tunneling saddles have also been found in studies of creation from nothing in other spacetime dimensions~\cite{Honda2026,Honda:2026joe}.
In a two-dimensional linear dilaton gravity known as Jackiw--Teitelboim (JT) gravity~\cite{Jackiw:1984je,Teitelboim:1983ux}, suitable boundary values of the dilaton select a saddle whose contribution to the amplitude is again exponentially suppressed. 
Here, however, the direction of Wick rotation and the suppression of probe scalar fluctuations are both consistent with a no-boundary interpretation of this saddle~\cite{vrcy-y61l}.

The result in JT gravity raises the question of whether a saddle with an exponentially suppressed weight and stable perturbations can also contribute in four-dimensional Einstein gravity coupled to matter.
More broadly, to what extent does matter influence the quantum evolution of the early Universe?
For transitions between universes of finite size, few studies have examined how matter backreaction affects which saddles contribute to the Lorentzian path integral.
The exactly solvable gravity--scalar models introduced by Garay, Halliwell and Mena Marug\'an~\cite{PhysRevD.43.2572} have been used to study gravitational decoupling~\cite{PhysRevD.97.025002} and homogeneous
inflationary transitions~\cite{Bramberger:2019zks}.
In the latter study, the authors considered both Dirichlet and Robin boundary conditions.
For certain Dirichlet data, they found that a saddle in the lower half of the complex lapse plane contributes with an exponentially suppressed weight.
While its semiclassical weight suggests a tunneling-type classification, the direction of Wick rotation suggests a no-boundary-type classification.
This leaves open which classification is supported by the behavior of its tensor perturbations.
Furthermore, although matter backreaction is incorporated in their exact treatment, its specific effects relative to the fixed-background approximation remain to be clarified.

To address these questions, we determine how the initial and final values of the scalar field affect which geometries contribute to the Lorentzian transition amplitude at fixed boundary scale factors.
We consider both the cosh potential studied in Ref.~\cite{Bramberger:2019zks} and the exponential potential in the same family of models.
For generic Dirichlet data at both boundaries, we systematically investigate the Lefschetz-thimble structure over a broader parameter range.
The path integral reduces exactly to a single lapse integral, allowing us to identify the contributing saddles using Picard–Lefschetz theory. 

In the cosh model, we recover the saddle structure of four-dimensional pure gravity when the boundary separation is dominated by the change in scale factor. 
When the scalar-field displacement dominates, a real saddle can contribute either alone or together with a saddle on the negative imaginary lapse axis. 
Following earlier studies of pure gravity and JT gravity \cite{PhysRevD.95.103508,PhysRevD.97.023509,vrcy-y61l,Honda2026,Honda:2026joe}, we characterize this imaginary saddle by its semiclassical weight and the direction of Wick rotation. 
We find that a saddle in the lower half of the complex lapse plane can contribute with an exponentially suppressed semiclassical weight and still give rise to Gaussian-suppressed tensor perturbations. 
The tensor perturbations thus support the no-boundary-type classification inferred from the direction of Wick rotation, even though the background weight is of tunneling type.
We also identify parameter regions in which the set of contributing saddles changes across a Stokes line.
We use resurgence \cite{Ecalle:LesFonctionsResurgentes} to analyze a Stokes jump and show that the additional contribution from a lower-half-plane saddle exactly cancels the discontinuity in the Borel sum around a real saddle, leaving the full amplitude continuous.\footnote{
For reviews of resurgence, see Refs.~\cite{costin2008asymptotics,Mari_o_2014,DORIGONI2019167914,ANICETO20191,2014arXiv1405.0356S}.}

Finally, by exploiting the exact solvability of the model, we isolate the effects of matter backreaction through a direct comparison between the fixed-background approximation and the fully coupled theory. 
We trace how Dirichlet zero modes of scalar perturbations about the potential minimum disappear as full backreaction is restored and determine how the gravitational response modifies both the coefficients and the functional form of the lapse action. 
In particular, 
the fixed-background approximation can give the wrong sign for a coefficient in the lapse action and thereby misclassify matter-dominated transitions as geometry-dominated. 
For some of these transitions, the lower half plane saddle contributes to the fully coupled amplitude with an exponentially suppressed weight.

This paper is organized as follows. In Section~\ref{section:set_up}, we briefly review the Lorentzian formulation of the exactly soluble scalar-field minisuperspace model and derive the reduced lapse integral under Dirichlet boundary conditions. The resulting on-shell action takes the general form $S_c\propto AN^3+BN+C/N$. We then investigate, in Section~\ref{section:thimble}, the Lefschetz-thimble structure, first for the special case $A=0$, for which the lapse integral has the same mathematical structure as in JT quantum cosmology~\cite{vrcy-y61l}, and subsequently for the generic case $A\neq0$. 
We determine the contributing saddle points and compare two criteria for classifying them as tunneling-type or no-boundary-type, showing that the lapse-based and amplitude-based classifications need not coincide.
In addition, in Subsection~\ref{subsection:resurgence}, we investigate the associated Stokes phenomena using resurgence theory. 
We analyze how the contributing saddle-point configurations change across the Stokes lines and show that the full transition amplitude remains continuous across the Stokes line.
To investigate the physical significance of the lapse-based classification, we study the stability of gravitational tensor and matter-field perturbations in Section~\ref{section:instability}, focusing on its relation to the sign of $\operatorname{Im}N_c$. We subsequently examine the effects of matter backreaction on Dirichlet zero modes and 
the coefficients of the lapse action in
Section~\ref{section:backreaction}. 
Finally, Section~\ref{section:conclusions} is devoted to conclusion and discussion.

%%%%%%%%%%%%%%%%%%%%%%%%%%%%%%%%%%%%%%%%%%%%%%%%%%%%%%%%%%%
%%%%%%%%%%%%%%%%%%%%%%%%%%%%%%%%%%%%%%%%%%%%%%%%%%%%%%%%%%%
%\section{The soluble scalar-field model}
\section{A solvable gravity–scalar minisuperspace model}
\label{section:set_up}
%%%%%%%%%%%%%%%%%%%%%%%%%%%%%%%%%%%%%%%%%%%%%%%%%%%%%%%%%%%
%%%%%%%%%%%%%%%%%%%%%%%%%%%%%%%%%%%%%%%%%%%%%%%%%%%%%%%%%%%

Garay, Halliwell, and Mena Marugán studied the Euclidean path integral for a solvable gravity--scalar minisuperspace model in Ref.~\cite{PhysRevD.43.2572}, including its saddle-point structure and steepest-descent contours. Here we review the Lorentzian formulation of the same model. 
The action with a positive cosmological constant $\Lambda$ is given by
\begin{align}
  S = \frac{1}{16\pi G}\int \mathrm{d}^4 x \sqrt{-g} \left( R - 2\Lambda \right) + S_{\mathrm{matter}} +S_B ,
\end{align}
where $S_B$ is the boundary term appropriate for fixed induced metrics on the initial and final spatial slices at $t=0$ and $t=1$.
The matter action $S_{\mathrm{matter}}$ in terms of the rescaled scalar field $\phi (x)$ and potential $V(\phi )$ reads\footnote{
For a minimally coupled scalar field $\tilde{\phi}(x)$ with the Lagrangian
$\frac{1}{2} \Bigl[ \sqrt{-g}(-g^{\mu\nu} \partial_\mu \tilde{\phi}(x) \partial_\nu \tilde{\phi}(x) - \tilde{V}(\tilde{\phi}) )\Bigr]$,
our conventions are $\tilde{\phi}(x) =  \sqrt{\frac{3}{4\pi G}}\phi(x)$ and $\tilde{V}(\tilde{\phi}) =  \frac{3}{4\pi G} V(\phi )$.
}
\begin{equation}
  S_{\mathrm{matter}}
  = -\frac{3}{8\pi G}
    \int d^4x\,\sqrt{-g}\,
    \left[
      g^{\mu\nu}\partial_\mu\phi\,\partial_\nu\phi
      + V(\phi)
    \right] .
\end{equation}
In the minisuperspace model, we take the scalar field to be homogeneous, $\phi=\phi(t)$, and use the homogeneous and isotropic metric
\begin{align}
  \mathrm{d} s^2 = -\frac{N^2(t)}{a^2(t)}\mathrm{d} t^2 + a^2(t) \mathrm{d} \Omega_3^2,
\end{align}
where $N(t)$ is the rescaled lapse function,\footnote{
It is related to the usual ADM lapse function by $N_{\mathrm{ADM}}(t)=N(t)/a(t)$.
}
$a(t)$ is the scale factor and $\mathrm{d} \Omega_3^2 $ denotes the 3-dimensional metric with curvature constant $K$. 
Defining
\begin{align}
  U(\phi ) := \frac{1}{3}\Lambda + V(\phi) ,
\end{align}
we obtain
\begin{align}\label{equation:action_origin}
    S =  \frac{3V_3}{8\pi G } \int_0^1 \mathrm{d} t \, N(t)\left[ -\frac{a^2(t)\dot{a}^2(t)}{N^2(t)} + K\right.
    + \left.\frac{a^4(t)\dot{\phi}^2(t)}{N^2(t)}  - a^2(t)U(\phi) \right] ,
\end{align}
where $V_3$ denotes the three-dimensional volume factor. 
In this expression, the relative sign between the potential and kinetic terms differs from that in the Euclidean signature~\cite{PhysRevD.43.2572}. For convenience, we make the following change of variables:
\begin{align}
    x(t) :=  a^2(t) \cosh(2\phi(t)),\quad y(t) :=  a^2(t) \sinh(2\phi(t)) ,
\end{align}
and under these changes of variables, the action \eqref{equation:action_origin} is given by
\begin{align}\label{equation:action}
  S =&  \frac{3V_3}{8\pi G} \int_0^1 \mathrm{d} t\,  N(t)\left[ -\frac{\dot{x}^2(t) - \dot{y}^2(t)}{4N^2(t)} + K -f(x,y)  \right] ,
\end{align}
where $f(x,y) : = a^2(t)U(\phi)$. 
We choose the effective potential to be
\begin{align}
  U(\phi) = \alpha\cosh (2\phi(t)) + \beta \sinh(2\phi(t))
\end{align}
with $\alpha>0$ and $|\beta|\leq\alpha$, so that $U$ is bounded below.
This choice gives $f(x,y)=\alpha x+\beta y$, making the path integral
over $x$ and $y$ Gaussian at fixed lapse.
Note that we have $\alpha > 0$, because the constant term in the expansion of $\cosh (2\phi(t))$ plays the role of the positive cosmological constant. 
Thus, the action \eqref{equation:action} becomes 
\begin{align}
  S[N,x,y] =  \frac{3V_3}{8\pi G} \int_0^1 \mathrm{d} t\,  N(t)\left[ -\frac{\dot{x}^2(t) - \dot{y}^2(t)}{4N^2(t)}+ K  -\alpha x(t) -\beta y(t)  \right].
\end{align}
To preserve reparameterization invariance, we use the Batalin-Fradkin-Vilkovisky formalism \cite{FRADKIN1975224,BATALIN1977309} and adopt the gauge-fixing condition $\dot{N}(t) = 0$. The gravitational transition amplitude can be expressed as follows:\footnote{
Here we adopt the covariant path-integral measure associated with the minisuperspace metric ~\cite{PhysRevD.38.2468}. The measure factor $\sqrt{|\det G_{AB}|}=4a^3$ precisely cancels the field-dependent part of the Jacobian associated with the transformation from $(a,\phi)$ to $(x,y)$. Hence, the induced measure is proportional to $\mathcal{D}x\,\mathcal{D}y$, and no additional field-dependent Jacobian factor arises.
}
\begin{align}
  G[x_f,y_f ; x_i,y_i] = \int_0^\infty \mathrm{d} N \int \mathcal{D}x \mathcal{D}y \exp \left[\frac{i S[N,x,y]}{\hbar}\right].
\end{align}
where we consider the integration of the lapse function over $N\in(0,\infty)$, since this choice of the lapse ensures causality \cite{PhysRevLett.50.705}. For discussions of alternative lapse integration contours and their interpretation in Lorentzian quantum cosmology, see Refs.~\cite{PhysRevD.95.103508,PhysRevD.96.043505,PhysRevD.97.023509} and Appendix~\ref{app:alternative_path}.
This involves an integral over the lapse $N$ and a path integral over all configurations of the minisuperspace variables $x(t)$ and $y(t)$
\cite{PhysRevD.38.2468}.
Following the standard prescription for exactly soluble minisuperspace models, we extend the integration ranges of $x$ and $y$ to the full real line.\footnote{
Although the variables $x$ and $y$, obtained from real $a$ and $\phi$ are restricted to the physical domain $x>|y|$, we define the reduced path integral over $x,y\in \mathbb{R}$, following Refs. \cite{PhysRevD.43.2572,PhysRevD.105.043529}. This extension avoids technical difficulties associated with restricting all intermediate paths to the physical domain and allows the Gaussian path integral to be evaluated exactly. The external boundary data are chosen within the physical domain. For a related discussion of restricting the path integral to the physical domain, see Ref.~\cite{PhysRevD.108.103540}.
}
We stress that the boundary conditions considered in this paper are Dirichlet conditions at both endpoints. Namely, the initial and final values of $x$ and $y$, or equivalently those of the scale factor and the scalar field, are fixed.
This setup should be distinguished from no-boundary prescriptions based on a regularity condition imposed at the initial boundary \cite{PhysRevD.105.043529}.

Since the action contains only linear potentials, the path integral can be evaluated exactly. The classical equations of motion are
\begin{align}
\ddot{x}=2\alpha N^2,\quad\ddot{y}=-2\beta N^2,
\end{align}
subject to the boundary conditions
\begin{align}
   x(0)=x_i,\quad x(1)=x_f,\quad y(0)=y_i,\quad y(1)=y_f. 
\end{align}
The corresponding classical solutions are
\begin{align}\label{eq:classical_solution}
\begin{split}
&x_c(t)=x_i+(x_f-x_i)t+\alpha N^2t(t-1)\\
&y_c(t)=y_i+(y_f-y_i)t-\beta N^2t(t-1).
\end{split}
\end{align}
Writing the paths as $x=x_c+X$ and $y=y_c+Y$ with $X(0)=X(1)=Y(0)=Y(1)=0$, the action decomposes into
\begin{align}
S=S_c+\frac{3V_3}{8\pi G}\int_0^1 \mathrm{d}t\, 
\left(-\frac{\dot X^2-\dot Y^2}{4N}\right),
\end{align}
where
\begin{align}
S_c=\frac{3V_3}{8\pi G}\int_0^1\mathrm{d}t\, \left[-\frac{\dot x_c^{\,2}-\dot y_c^{\,2}}{4N}+N(K-\alpha x_c-\beta y_c)\right].
\end{align}
Since the fluctuation fields describe free particles and the action $S_c$ evaluated at the classical solution \eqref{eq:classical_solution} yields
\begin{align}\label{eq:onshell_full_action}
S_c=\frac{3V_3}{8\pi G}\left( AN^3 + BN + \frac{C}{N}\right),
\end{align}
where
\begin{align}
\begin{split}
    &A:= \frac{1}{12}(\alpha^2-\beta^2), \quad 
    B:= K-\frac{\alpha}{2}(x_f+x_i)-\frac{\beta}{2}(y_f+y_i)\\
&\text{and}\quad 
C:= \frac14\left[(y_f-y_i)^2-(x_f-x_i)^2\right],
\end{split}
\label{eq:parameter}
\end{align}
the transition amplitude becomes
\begin{align}
G [x_f,y_f ; x_i,y_i ] 
=\frac{1}{8\pi G}\frac{3V_3}{4\pi\hbar}\int_0^\infty\frac{\mathrm{d} N}{N}\exp\left(\frac{iS_c}{\hbar}\right).
\label{eq:integral}
\end{align}
This expression will serve as the starting point for the Lefschetz thimble analysis in the next section.

%%%%%%%%%%%%%%%%%%%%%%%%%%%%%%%%%%%%%%%%%%%%%%%%%%%%%%%%%%%
%%%%%%%%%%%%%%%%%%%%%%%%%%%%%%%%%%%%%%%%%%%%%%%%%%%%%%%%%%%
\section{Lefschetz thimble analyses}
\label{section:thimble}
%%%%%%%%%%%%%%%%%%%%%%%%%%%%%%%%%%%%%%%%%%%%%%%%%%%%%%%%%%%
%%%%%%%%%%%%%%%%%%%%%%%%%%%%%%%%%%%%%%%%%%%%%%%%%%%%%%%%%%%
In this section, we analyze the Lefschetz thimble structure of the Lorentzian lapse integral \eqref{eq:integral} in the gravity-scalar minisuperspace model presented in Section~\ref{section:set_up}.
We divide the space of the parameters $(A,B,C)$ given in \eqref{eq:parameter} into regions based on physical grounds and examine how the thimble decomposition varies across these regions.

We first distinguish the two regimes according to the form of the potential $U(\phi)$.
For $A=0$, the potential becomes a single exponential while for $A\neq 0$, it can be written as $\cosh$-type after a constant shift of $\phi$.
Therefore we label the two regimes based on $A$ as follows:
\[
A=0: \text{Exp regime } ,\quad A\neq 0: \text{Cosh regime } .
\]
We further distinguish the parameter regime based on the boundary data. 
Note that for $a_i ,a_f >0$, $C$ can be rewritten as follows:
\[
  C 
  = a_i^2 a_f^2 \left[ \sinh^2(\phi_f - \phi_i)
    - \sinh^2\!\left(\ln\frac{a_f}{a_i}\right)
  \right].
\]
This implies that the sign of $C$ determines which of $|\phi_f - \phi_i |$ and $\left| \ln\frac{a_f}{a_i} \right|$ is larger.
Therefore we label the two regimes based on $C$ as follows:\footnote{
In the limit of vanishing initial size relevant to creation from nothing, $a_i\to0$ at fixed $a_f$ and finite scalar boundary values, we always have $C\to-a_f^4/4<0$, placing the transition in the geometry-dominated regime.
}
\[
  \begin{aligned}
    C<0 &\quad\Longleftrightarrow\quad
    \Bigl| \ln \frac{a_f}{a_i}\Bigr|  > \lvert\phi_f-\phi_i\rvert
    &&\quad \text{Geometry-dominated boundary separation (G)},\\
    C>0 &\quad\Longleftrightarrow\quad
    \Bigl| \ln \frac{a_f}{a_i}\Bigr|  < \lvert\phi_f-\phi_i\rvert
    &&\quad \text{Matter-dominated boundary separation (M)}.
  \end{aligned}
\]
Within each class of boundary separations, we further distinguish transitions using the parameter $B$, which can be written as
\[
B = K - \tfrac{1}{2}\bigl[a_i^2 U(\phi_i) + a_f^2 U(\phi_f)\bigr] .
\]
This compares the spatial curvature parameter $K$ with the average of $a^2 U(\phi)$ at the two boundaries.
In the following, we focus on a closed universe ($K>0$), for which the boundary data allow $B$ to take either sign.
The realization of these parameter regions in terms of the boundary data $(a_i,\phi_i)$ and $(a_f,\phi_f)$ is illustrated in Appendix~\ref{app:parameter_regions}.
We also briefly comment on the relation between these parameter regions and inflation in Appendix~\ref{subsec:inflation}.
Below we analyze the Exp regime first and then turn to the Cosh regime, treating geometry-dominated and matter-dominated boundary separations separately in each case.

%%%%%%%%%%%%%%%%%%%%%%%%%%%%%%%%%%%%%%%%%%%%%%%%%%%%%%%%%%%
\subsection{An exponential scalar potential ($A=0$)}
%%%%%%%%%%%%%%%%%%%%%%%%%%%%%%%%%%%%%%%%%%%%%%%%%%%%%%%%%%%
We first consider the case of an exponential scalar potential $(A=0)$.\footnote{
Parametrically it corresponds to $\beta =\pm \alpha$. Yet since the field reflection $\phi \rightarrow -\phi$ interchanges the two cases, we can take $\alpha =\beta$ so that $U(\phi ) =\alpha e^{2\phi}$.
}
For this case, the cubic term of the action $S_c$ in \eqref{eq:onshell_full_action} vanishes,
\begin{align}
S_c=\frac{3V_3}{8\pi G}\left(BN+\frac{C}{N}\right).
\end{align}

Within each class of boundary separations, we further divide the regions based on the sign of the parameter $B$.
The physical meaning of this distinction follows from the Hamiltonian constraint, which, evaluated on the classical solution at fixed $N$, reads
\begin{align}
\frac{\partial S_c}{\partial N}=\frac{3V_3}{8\pi G}\left( B-\frac{C}{N^2}\right) =0 .
\end{align}
When $B$ and $C$ have the same sign, the constraint admits a positive real lapse $N=\sqrt{C/B}$ and hence a real classical trajectory in the extended minisuperspace $(x,y)$.
When $B$ and $C$ have the opposite sign, no real lapse $N$ satisfies the constraint, so no real Lorentzian trajectory connects the prescribed boundary data. 
We label the classically allowed and classically forbidden transitions by (i) and (ii), respectively.
Combining this distinction with the G/M classification gives the following four regions:\footnote{
The boundaries $B=0$ and $C=0$ are singular limits of the saddle-point description and are not included in the four-region classification. For $C\rightarrow 0$, the saddle point $N_c = \pm \sqrt{C/B}$ approaches $N=0\, (z\rightarrow -\infty)$, whereas for $B\rightarrow 0$ it escapes to $N= \infty\, (z \rightarrow \infty) $. In both limits, the action $S_c \propto \sqrt{BC}$ and hence the argument of the Bessel/Hankel functions vanishes, so that the isolated saddle-point approximation is nonuniform. At $C=0\, (B=0)$, the original lapse integral is logarithmically divergent at $N=0 \, (N=\infty)$. A detailed analysis of these singular boundaries is beyond the scope of this work.
}
\begin{description}
  \item[(Exp-G-i)] $B<0,\ C<0$ (classically allowed)
  \item[(Exp-G-ii)] $B>0,\ C<0$ (classically forbidden)
  \item[(Exp-M-i)] $B>0,\ C>0$ (classically allowed)
  \item[(Exp-M-ii)] $B<0,\ C>0$ (classically forbidden)  
\end{description}

The first two are Geometry-dominated regimes, whereas the latter two are Matter-dominated regimes. 
For $\alpha=\beta$, the transition amplitude is given by the same integral as that of JT gravity \cite{vrcy-y61l} up to mapping of the parameters.\footnote{
Here is a physical interpretation: switching to the Jordan frame $g^J_{\mu\nu}=\Phi ^{-1}g_{\mu\nu}$ with $\Phi =e^{-2\phi}$, we can rewrite the bulk Lagrangian for the general potential as 
\[
\sqrt{-g_J}\, \Bigl[ \Phi \bigl(R_J -3(\alpha+\beta) \bigr) -3(\alpha-\beta) \Phi ^3\Bigr].
\]
For the exponential potential $\beta=\alpha$, the cubic term vanishes and the action becomes that of the four dimensional linear dilaton gravity.
In the homogeneous and isotropic sector, the reduced bulk action takes essentially the same form as the JT minisuperspace model.
In our model, the spatial curvature term $+K$ can outweigh the negative potential contribution to $B$, allowing $B>0$.
The same lapse dependence occurs in Kantowski--Sachs quantum cosmology~\cite{PhysRevD.42.3997}, whose relation to JT gravity has also been studied~\cite{Fanaras_2022}.
}

To make the comparison with JT gravity explicit, the JT on-shell action can be written in the present notation as $B_\text{JT} N + C_\text{JT}/N$, with $B_\text{JT} = -2\pi \Lambda <0$. Therefore, the $B>0$ regions, including Region (Exp-G-ii), which will later be identified as the upper-half-plane region, cannot be realized in that JT setup. In the present four-dimensional scalar-field model, by contrast, the boundary data allow $B$ to take either sign, making Region (Exp-G-ii) accessible. However, the regions of $C>0$ are not accessible in the case of creation from nothing $a_i=0$.

To evaluate the transition amplitude, we use the method of Lefschetz thimbles \cite{Pham1983, witten2010, 10.1098/rspa.1991.0119,10.1098/rspa.1997.0122}. 
For this purpose, it is convenient to introduce the change of variables $N = e^z$ and write the transition amplitude as
\begin{align}
    G(\hbar) = \frac{1}{8\pi G}\frac{3V_3}{4\pi \hbar} \int_{-\infty}^{\infty} \mathrm{d}z\, \exp \left[ F(z) \right]  
\end{align}
where we have defined
\begin{align}
    F(z) : = \frac{i S_c}{\hbar} = \frac{i}{\hbar} \frac{3V_3}{8\pi G}\left[ Be^z + Ce^{-z} \right].
\end{align}
Here and below, we use $F$ interchangeably as a function of $N$ and of $z=\log N$. 
The saddle points are given by the stationary condition, $\frac{\mathrm{d} F(z)}{\mathrm{d}z}=0$:
\begin{align}
    z^{(m)}_{\pm} = \ln \left( \pm \sqrt{\frac{C}{B}} \right)+2\pi im,
\label{eq:saddle_z}
\end{align}
where $m \in \mathbb{Z}$, and the branch cut of the logarithm is placed on the negative real axis and the convention $\log(-1) = -\pi i$.
The solutions $z_{\pm}^{(m)}$ are equivalent to\footnote{
In Eqs.~\eqref{eq:saddle_z} and~\eqref{eq:saddle_N}, $\sqrt{C/B}$ denotes $\sqrt{C}/\sqrt{B}$, where we choose the branch of square root such that $\sqrt{x}>0$ for $x>0$ and $\sqrt{x}=i\sqrt{|x|}$ for $x<0$.
}
\begin{align}
    N_{\pm} = \pm \sqrt{\frac{C}{B}}.
\label{eq:saddle_N}
\end{align}
It is not a priori obvious which complex saddle points contribute to the integral. To resolve this, we deform the original contour into a superposition of Lefschetz thimbles (steepest descent paths) \cite{Pham1983, witten2010, 10.1098/rspa.1991.0119,10.1098/rspa.1997.0122}. 
On each thimble $J_{z_s}$ associated with a saddle point $z_s$, the imaginary part $\text{Im}[F(z)]$ is constant, while the real part $\text{Re}[F(z)]$ monotonically decreases away from $z_s$. Thus, the integral becomes
\begin{align}
G(\hbar) = \frac{1}{8\pi G}\frac{3V_3}{4\pi\hbar} \sum_{z_s} n_{z_s} \int_{J_{z_s}} \mathrm{d}z\, \exp[F(z)],    
\end{align}
where the Stokes multiplier $n_{z_s} \in \mathbb{Z}$ dictates the contribution of each saddle point $z_s$.

Before discussing the four parameter regions, we clarify the terminology used below. We employ two operational criteria that have been used in previous Lorentzian quantum cosmology studies. 

First, we refer to a saddle point with $\operatorname*{Re} F(N_c)<0$, corresponding to an exponentially suppressed semiclassical amplitude, as tunneling-type, while a saddle point with $\operatorname*{Re} F(N_c)>0$ is referred to as no-boundary-type in the amplitude-based classification \cite{PhysRevD.95.103508,PhysRevD.110.083508}. 

Second, we adopt the lapse-based classification according to the sign of $\operatorname*{Im}N_c$, which specifies the direction of Wick rotation of the lapse. A saddle point in the upper half of the complex lapse plane, $\operatorname*{Im}N_c>0$, is called tunneling-type, whereas one in the lower half-plane, $\operatorname*{Im}N_c<0$, is called no-boundary-type \cite{PhysRevD.31.1777,vrcy-y61l,PhysRevD.100.123543}. 
The two operational classifications are summarized in Table~\ref{tab:classification}.

\begin{table}[t]
    \centering
    \begin{tabular}{lcc}
        \toprule
        Classification & Tunneling-type & No-boundary-type \\
        \midrule
        Amplitude-based
        & $\operatorname{Re} F(N_c)<0$
        & $\operatorname{Re} F(N_c)>0$ \\
        Lapse-based
        & $\operatorname{Im} N_c>0$
        & $\operatorname{Im} N_c<0$ \\
        \bottomrule
    \end{tabular}
    \caption{Operational classifications of saddle points
    into tunneling-type and no-boundary-type according to
    the amplitude-based and lapse-based criteria.}
    \label{tab:classification}
\end{table}

These terms are used here as operational classifications of saddle points and do not imply that the full Vilenkin or Hartle--Hawking boundary prescription has been imposed. Nevertheless, the lapse-based classification is not merely a formal characterization of the saddle points, but also carries physical significance. As we discuss in Sec.~\ref{section:instability}, whether the lapse saddle point lies in the upper or lower half-plane is related to the stability or instability of perturbations.

We next examine whether the full transition amplitude satisfies the outgoing-wave boundary condition of Vilenkin's tunneling proposal~\cite{PhysRevD.30.509}.
This condition requires that the wave function contain only outgoing waves at large $a_f$~\cite{PhysRevD.98.066003}.
At finite $a_f$, we distinguish between outgoing and incoming waves locally by examining how the WKB phase $\operatorname{Re}S_c(N_c)/\hbar$ of each leading semiclassical contribution $e^{iS_c(N_c)/\hbar}$ varies with $a_f$~\cite{PhysRevD.98.066003}.
From Eq.~\eqref{equation:action_origin}, the momentum conjugate to the scale factor is $p_a=-\frac{3V_3}{4\pi G}\frac{a^2\dot a}{N}$, which is negative for an expanding universe.
The Hamilton--Jacobi relation identifies the final momentum with $\partial_{a_f}S_c(N_c)$, with the other boundary data held fixed.
In the semiclassical Lorentzian regime, an outgoing wave is therefore characterized by $\partial_{a_f}\operatorname{Re}S_c(N_c)<0$.
Using the saddle-point condition and Eqs.~\eqref{eq:onshell_full_action} and \eqref{eq:parameter}, we obtain
\begin{align}
 \frac{\partial\operatorname{Re}S_c(N_c)}{\partial a_f}=-\frac{3V_3a_f}{8\pi G}\operatorname{Re}N_c\left[U(\phi_f)+\frac{a_f^2-a_i^2\cosh[2(\phi_f-\phi_i)]}{|N_c|^2}\right].
 \label{eq:outgoing_condition}
\end{align}
For geometry-dominated boundary separations ($C<0$) with $a_f>a_i$, we have
\begin{align}
    a_f^2-a_i^2\cosh[2(\phi_f-\phi_i)]
    >\frac{a_f^4-a_i^4}{2a_f^2}>0.
    \label{eq:outgoing_geometry}
\end{align}
Since $U(\phi_f)>0$, the WKB phase gradient has the opposite sign to $\operatorname{Re}N_c$.
Consequently, saddle points with $\operatorname{Re}N_c>0$ and $\operatorname{Re}N_c<0$ correspond to outgoing and incoming waves, respectively.
By contrast, for matter-dominated boundary separations ($C>0$), the sign of the WKB phase gradient cannot be determined solely from the sign of $\operatorname{Re}N_c$.
We examine the distinction between outgoing and incoming waves in this regime in Appendix~\ref{subsec:outgoing_matter}.
However, for purely imaginary lapse saddles, $\operatorname{Re}S_c(N_c)=0$ irrespective of the sign of $C$, so their leading semiclassical contributions have no oscillatory WKB phase.
The distinction between outgoing and incoming waves 
cannot be made within parameter regions where these saddles remain purely imaginary.

\subsubsection{Geometry-dominated boundary separation $(C<0)$}

%%%%%%%%%%%%%%%%%%%%%%%%%%%%%%%%%%%%%%%%%%%
\begin{figure}[t]
  \centering
  \includegraphics[keepaspectratio, width=0.5\linewidth]{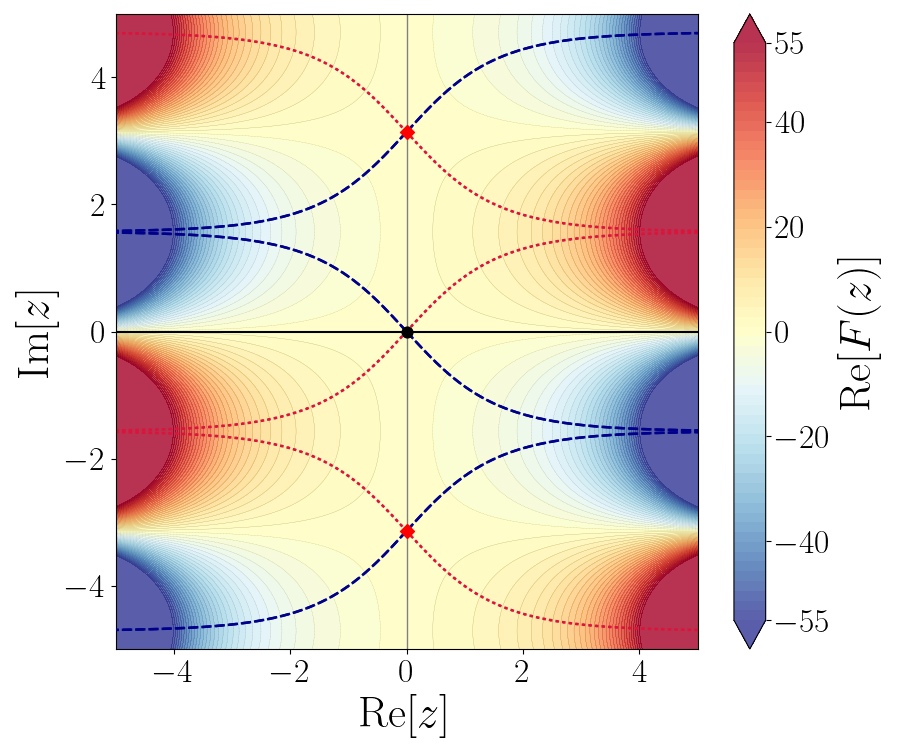}
    \caption{
    Contour plot of $\operatorname{Re}[F(z)]$ in the complex $z$ plane for $B=C=-1, \hbar=1$, corresponding to the parameter Region (Exp-G-i), where $B<0$ and $C<0$. The saddle points $z_{+}^{(m)}$ and $z_{-}^{(m)}$ are marked by black and red circles, respectively. The blue dashed and red dotted curves represent the corresponding Lefschetz thimbles and dual thimbles, respectively. The original integration contour is shown as a horizontal black line.}
  \label{figure:Bm_Cm}
\end{figure}
%%%%%%%%%%%%%%%%%%%%%%%%%%%%%%%%%%%%%%%%%%%

\subsubsection*{\underline{Region (Exp-G-i)} ($B<0, C<0$)}

Fig.~\ref{figure:Bm_Cm} exhibits the thimble structure at a representative point of Region (Exp-G-i).
In this region, the saddle point $z^{(0)}_+ = \frac{1}{2}\ln\left(\frac{|C|}{|B|}\right)$ unambiguously contributes to the integral. By Cauchy's integral theorem, its associated thimble is equivalent to the original contour.

The real lapse saddle $N_+$ gives a real classical trajectory in the extended $(x,y)$ minisuperspace. 
This trajectory describes a real Lorentzian evolution of $(a,\phi)$ provided that $x_c(t)>|y_c(t)|$ throughout the interval.
%Indeed, 
Evaluating the exponent at the saddle point $N_+$ yields
\begin{align}
F(N_+ ) &= -\frac{2i}{\hbar} \frac{3V_3}{8\pi G} \sqrt{|BC|} .
\end{align}
The exponent is therefore purely imaginary, yielding an oscillatory classical contribution whose phase satisfies the Hamilton-Jacobi equation derived from the Hamiltonian constraint.
Since $N_+>0$, the corresponding wave is outgoing for $a_f>a_i$.
Indeed, the saddle-point action in the large-$a_f$ limit behaves as
\begin{equation}
    S_c(N_+)=-\frac{3V_3}{8\pi G}
    \sqrt{\frac{U(\phi_f)}{2}}\,a_f^3+O(a_f),
\end{equation}
which explicitly exhibits the outgoing-wave behavior.

As in JT gravity~\cite{vrcy-y61l}, by introducing the change of variables $z = z_s + \delta z$, the path integral can be analytically evaluated in terms of the modified Bessel function of the second kind, $K_0$, and subsequently rewritten using the Hankel function of the second kind, $H_0^{(2)}$, as follows:
\begin{align}
\begin{split}
    G(\hbar) =&\frac{1}{8\pi G} \frac{3V_3}{4\pi\hbar}   \int_{-\infty}^{\infty} \mathrm{d} \delta z \exp \left[ -\frac{3V_3}{8\pi G} \frac{2i}{\hbar}\sqrt{|BC|}\cosh \delta z \right]\\
    =&  \frac{1}{8\pi G} \frac{3V_3}{2\pi\hbar} K_0 \left( \frac{3V_3}{8\pi G} \frac{2i}{\hbar} \sqrt{|BC|} \right)\\
    =&  -\frac{1}{8\pi G} \frac{3V_3}{4\hbar}i H_0^{(2)} \left(\frac{3V_3}{8\pi G} \frac{2}{\hbar} \sqrt{|BC|} \right).
\end{split}
\end{align}
In the $\hbar \rightarrow 0$ limit, the saddle-point approximation is valid.

\subsubsection*{\underline{Region (Exp-G-ii)} ($B>0, C<0$)}
%%%%%%%%%%%%%%%%%%%%%%%%%%%%%%%%%%%%%%%%%%%%%%
\begin{figure}[t]
  \centering
  \begin{minipage}[t]{0.5\linewidth}
    \centering
    \includegraphics[keepaspectratio,width=\linewidth]{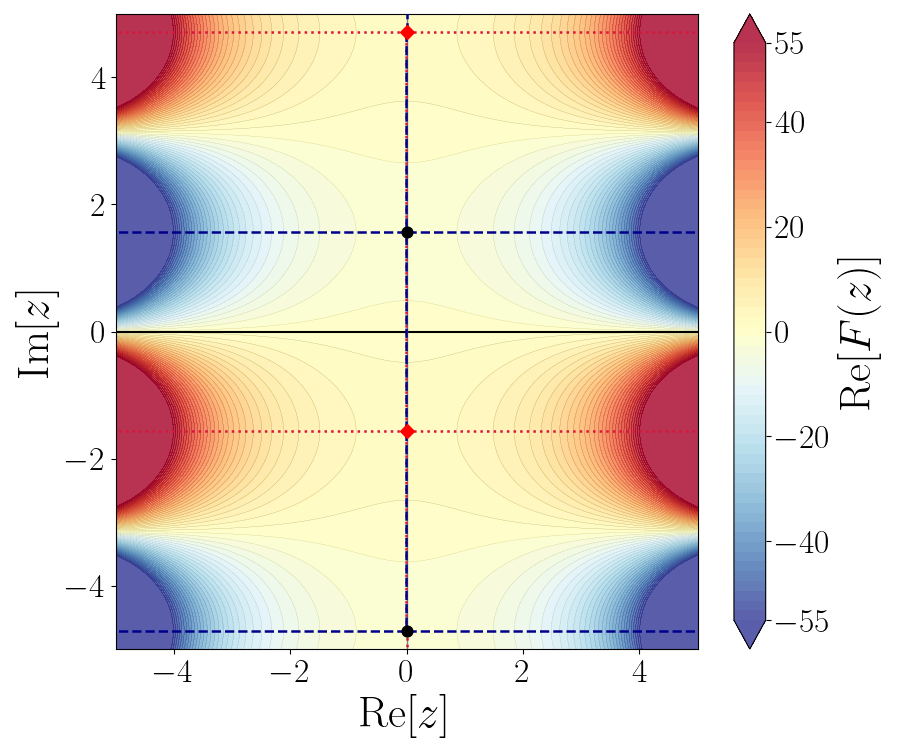}
    \subcaption{$\theta=0$}
    \label{figure:Bp_Cm_theta0}
  \end{minipage}
  \\[10pt]
  \begin{minipage}[t]{0.5\linewidth}
    \centering
    \includegraphics[keepaspectratio,width=\linewidth]{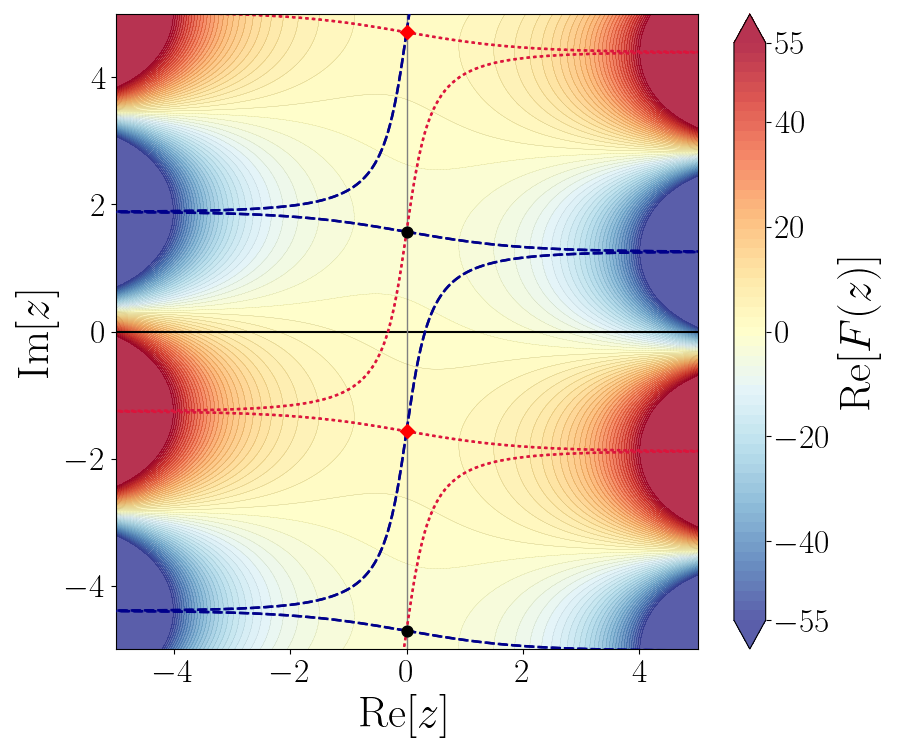}
    \subcaption{$\theta=-\frac{\pi}{10}$}
    \label{figure:Bp_Cm_thetam}
  \end{minipage}\begin{minipage}[t]{0.5\linewidth}
    \centering
    \includegraphics[keepaspectratio,width=\linewidth]{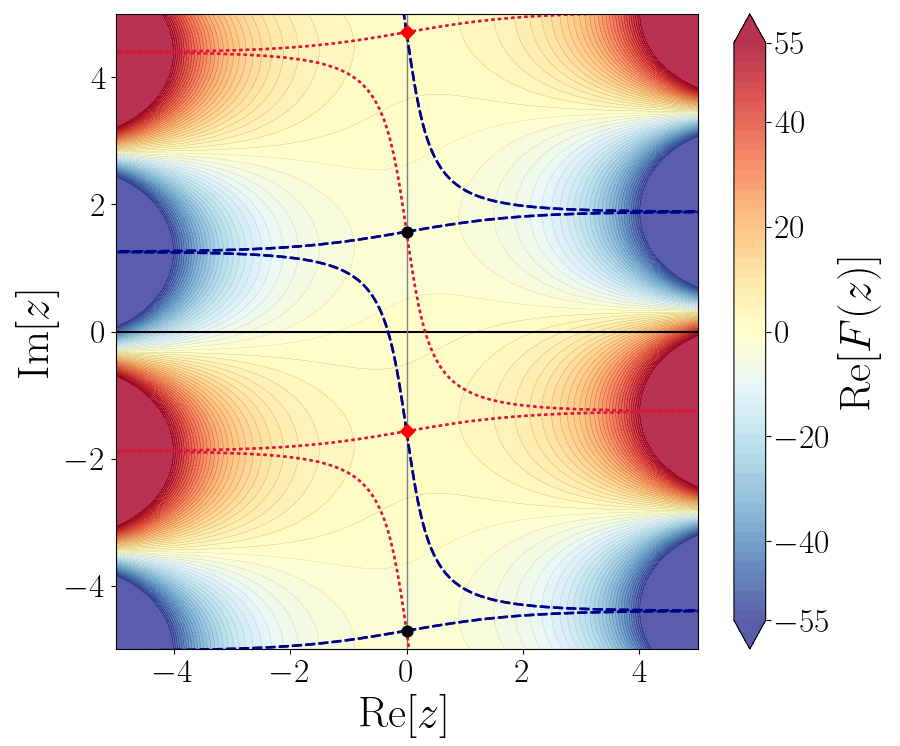}
    \subcaption{$\theta=+\frac{\pi}{10}$}
    \label{figure:Bp_Cm_thetap}
  \end{minipage}
  \caption{A plot similar to Fig.~\ref{figure:Bm_Cm}
    for $B=1$ and $C=-1$, corresponding to parameter
    Region (Exp-G-ii), together with the complex
    deformation of the contour induced by a phase
    rotation of $\hbar$, with $\hbar=|\hbar|e^{i\theta}$.}
  \label{figure:Bp_Cm}
\end{figure}
%%%%%%%%%%%%%%%%%%%%%%%%%%%%%%%%%%%%%%%%%%%
Fig.~\ref{figure:Bp_Cm_theta0} illustrates the case where the parameters $B$ and $C$ have opposite signs, corresponding to Region (Exp-G-ii).
In this region, the Lefschetz thimbles intersect more than one saddle point, so that the associated thimble decomposition is no longer unique. To clarify this behavior, we extend the parameter $\hbar$ into the complex plane by writing $\hbar = |\hbar|e^{i\theta}$, carry out the Lefschetz thimble analysis for complex $\hbar$, and then take the limits $\theta \to 0_\pm$ to obtain the corresponding thimble decomposition for positive real $\hbar$.
\footnote{
To ensure convergence at both ends of the $z$-integration contour for complex $\hbar = |\hbar|e^{i\theta}$, we simultaneously shift the contour. For $B>0, C<0$, we take $\mathcal{C}_\theta = \mathbb{R} + i\epsilon $ with $\epsilon > |\theta|$. Choosing, for example, $\epsilon = c|\theta|$ with $c>1$, the deformed contour continuously approaches the original Lorentzian contour as $\theta \rightarrow 0_\pm$.
}

As shown in Figs.~\ref{figure:Bp_Cm_thetam} and \ref{figure:Bp_Cm_thetap}, the saddle point contributing to the integral is $z^{(0)}_+ = \frac{1}{2} \ln{\frac{|C|}{B}} + i\frac{\pi}{2}$ in both limits $\theta \to 0_\pm$.
This indicates that the lapse saddle point is located in the upper half of the complex lapse plane, $\operatorname*{Im} N_+ > 0$, and is therefore classified as tunneling-type according to the lapse-based criterion.
Evaluating the action at the saddle point yields a negative real exponent,
%a negative sign, 
which exponentially suppresses the transition amplitude:
\begin{align}
F(N_+ ) = -\frac{2}{\hbar} \frac{3V_3}{8\pi G} \sqrt{B|C|} 
\end{align}
Therefore, the corresponding contribution is exponentially suppressed and is classified as tunneling-type according to the amplitude-based criterion.
Despite this agreement, the distinction between outgoing and incoming waves
%WKB branches 
cannot be made because $N_+$ is purely imaginary.\footnote{
This also applies to Region (Exp-M-ii) discussed below.
Taking the large-$a_f$ limit while keeping the other boundary data fixed necessarily leads to $B<0$ and $C<0$, so that the transition eventually belongs to Region (Exp-G-i), where the contributing saddle yields an outgoing WKB wave for sufficiently large $a_f$.
}

Furthermore, the transition amplitude can be evaluated in the same manner as in Region (Exp-G-i), yielding
\begin{align}
\begin{split}
G(\hbar)=& \frac{1}{8\pi G} \frac{3V_3}{4\pi\hbar}  \int_{-\infty}^{\infty} \mathrm{d} \delta z \exp \left[ -\frac{3V_3}{8\pi G} \frac{2}{\hbar}\sqrt{B|C|}\cosh \delta z \right]\\
    =&  \frac{1}{8\pi G} \frac{3V_3}{2\pi\hbar} K_0 \left( \frac{3V_3}{8\pi G} \frac{2}{\hbar} \sqrt{B|C|} \right).
\end{split}
\end{align}
The resulting transition amplitude is exponentially suppressed, indicating a quantum transition from $(a_i,\, \phi_i) \to (a_f,\, \phi_f).$ 

\subsubsection{Matter-dominated boundary separation $(C>0)$}

\subsubsection*{\underline{Region (Exp-M-i)} ($B > 0,C > 0$)}
%%%%%%%%%%%%%%%%%%%%%%%%%%%%%%%%%%%%%%%%%%%
\begin{figure}[t]
  \centering
  \includegraphics[keepaspectratio, width=0.50\linewidth]{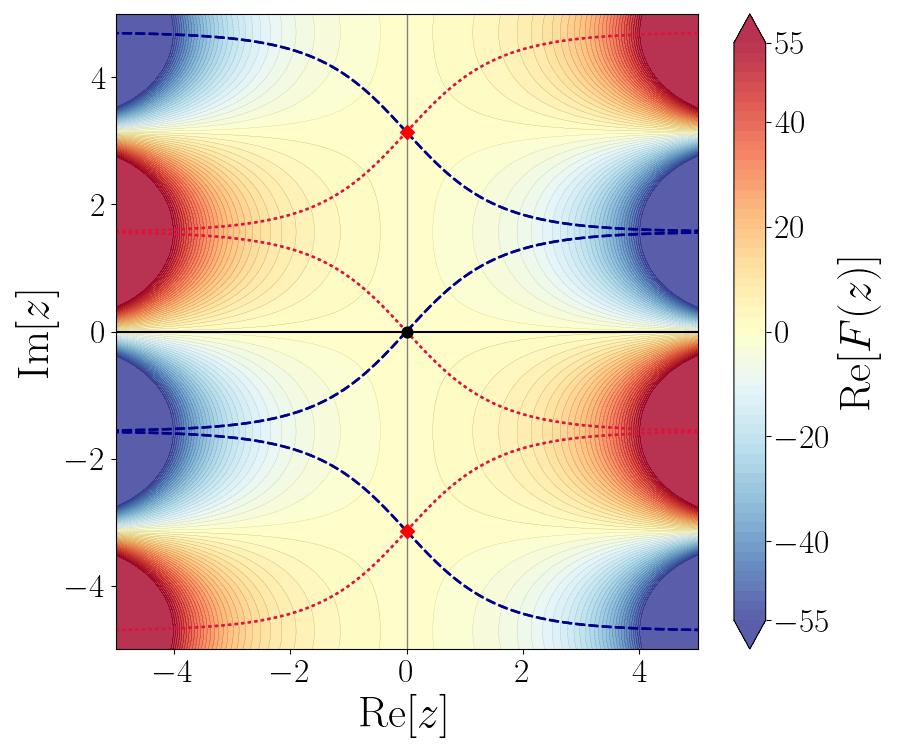}
  \caption{A plot similar to Fig.~\ref{figure:Bm_Cm}
for $B=1$ and $C=1$, corresponding to parameter Region (Exp-M-i). The contribution comes from the same saddle point as in Region (Exp-G-i).}
  \label{figure:Bp_Cp}
\end{figure}
%%%%%%%%%%%%%%%%%%%%%%%%%%%%%%%%%%%%%%%%%%%
Let us turn to Region (Exp-M-i) illustrated in Fig.~\ref{figure:Bp_Cp}.
Although the saddle point in this case remains $z_+^{(0)}= \frac{1}{2}\ln\frac{C}{B}$ as in Region (Exp-G-i),  it yields an oscillatory contribution with the opposite phase, as shown by
\begin{align}
    F(N_+) = \frac{2i}{\hbar} \frac{3V_3}{8\pi G} \sqrt{BC}.
\end{align}
As shown in Appendix~\ref{subsec:outgoing_matter}, the contribution from the real saddle $N_+$ can correspond to either an outgoing or an incoming wave even for regular trajectories with $a_f>a_i$.

Similarly, the transition amplitude is evaluated as follows. Unlike the result in Region (Exp-G-i), the final expression is written in terms of the Hankel function of the first kind, $H_0^{(1)}$:
\begin{align}
\begin{split}
  G(\hbar)=& \frac{1}{8\pi G} \frac{3V_3}{4\pi\hbar}  \int_{-\infty}^{\infty} \mathrm{d} \delta z \exp \left[ \frac{3V_3}{8\pi G} \frac{i2}{\hbar}\sqrt{BC}\cosh \delta z \right]\\
    =&  \frac{1}{8\pi G} \frac{3V_3}{2\pi\hbar} K_0 \left( -i\frac{3V_3}{8\pi G} \frac{2}{\hbar} \sqrt{BC} \right)\\
    =&  \frac{1}{8\pi G} \frac{3V_3}{4\hbar}i H_0^{(1)} \left(\frac{3V_3}{8\pi G} \frac{2}{\hbar} \sqrt{BC} \right).
\end{split}
\end{align}
 As in Region (Exp-G-i), the saddle-point approximation is valid in the $\hbar \rightarrow 0$ limit.

\subsubsection*{\underline{Region (Exp-M-ii)} ($B<0, C>0$)}
% %%%%%%%%%%%%%%%%%%%%%%%%%%%%%%%%%%%%%%%%%%%
\begin{figure}[t]
  \centering
  \begin{minipage}[t]{0.5\linewidth}
    \centering
    \includegraphics[keepaspectratio,width=\linewidth]{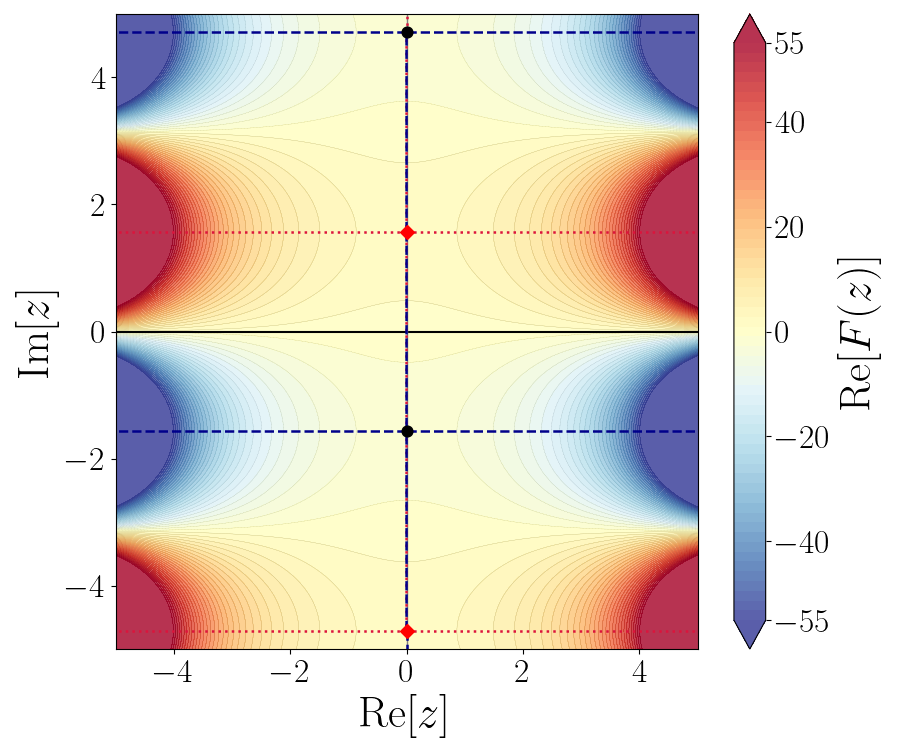}
    \subcaption{$\theta=0$}
    \label{figure:Bm_Cp_theta0}
  \end{minipage}
  \\[10pt]
  \begin{minipage}[t]{0.5\linewidth}
    \centering
    \includegraphics[keepaspectratio,width=\linewidth]{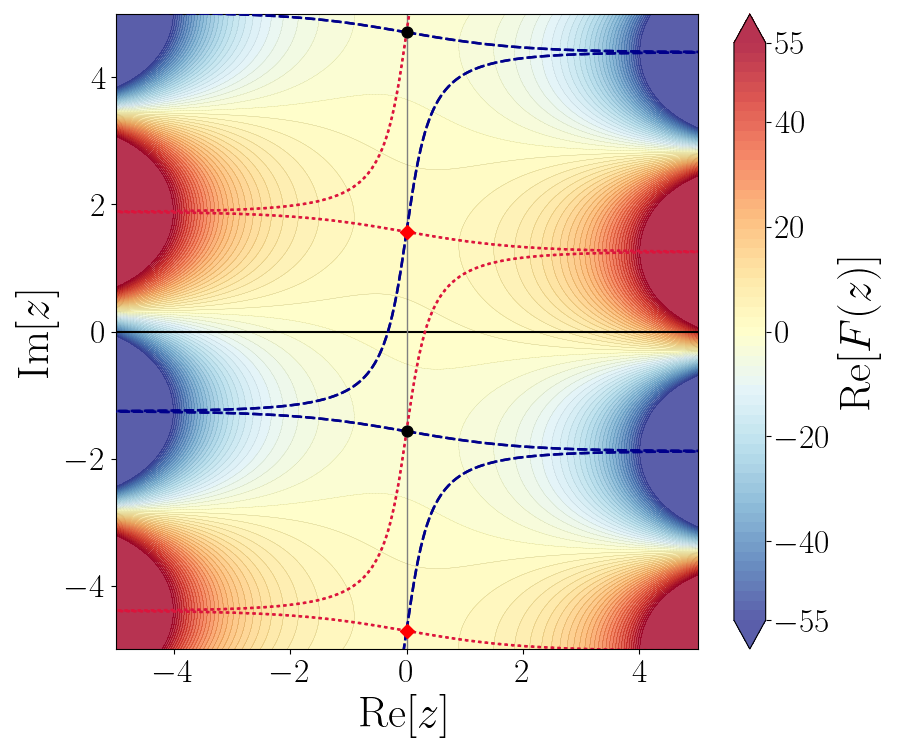}
    \subcaption{$\theta=-\frac{\pi}{10}$}
    \label{figure:Bm_Cp_thetam}
  \end{minipage}\begin{minipage}[t]{0.5\linewidth}
    \centering
    \includegraphics[keepaspectratio,width=\linewidth]{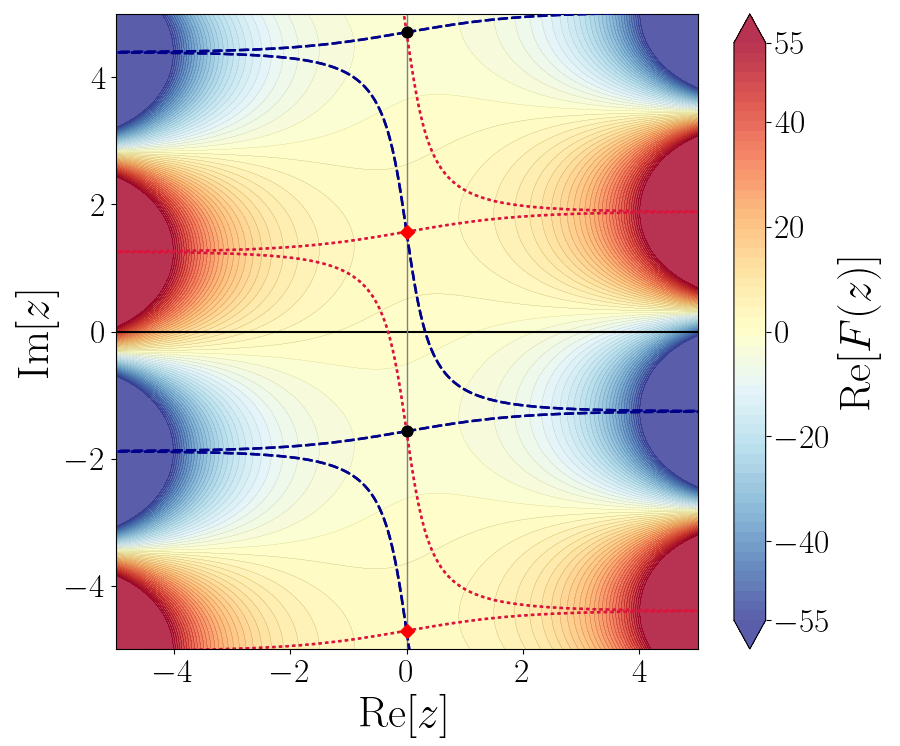}
    \subcaption{$\theta=+\frac{\pi}{10}$}
    \label{figure:Bm_Cp_thetap}
  \end{minipage}
  \caption{A plot similar to Fig.~\ref{figure:Bp_Cp}
    for $B=-1$ and $C=1$, corresponding to parameter
    Region (Exp-M-ii), together with the complex
    deformation of the contour induced by a phase
    rotation of $\hbar$, with $\hbar=|\hbar|e^{i\theta}$.}
  \label{figure:Bm_Cp}
\end{figure}
% %%%%%%%%%%%%%%%%%%%%%%%%%%%%%%%%%%%%%%%%%%%

Fig.~\ref{figure:Bm_Cp_theta0} illustrates the opposite-sign case, corresponding to Region (Exp-M-ii).
In this region, the Lefschetz thimbles intersect more than one saddle point as in Region (Exp-G-ii). Therefore, we perform the analysis by extending $\hbar$ to the complex plane, following the same procedure as in Region (Exp-G-ii).\footnote{
To ensure convergence at both ends of the $z$-integration contour for complex $\hbar=|\hbar|e^{i\theta}$, we simultaneously shift the contour, as in Region (Exp-G-ii). For $B<0,\ C>0$, we take $C_\theta=\mathbb{R}-i\epsilon$, with $\epsilon>|\theta|$.
}

As shown in Figs.~\ref{figure:Bm_Cp_thetam} and \ref{figure:Bm_Cp_thetap}, the saddle point contributing to the integral is $z^{(0)}_+ = \frac{1}{2} \ln{\frac{C}{|B|}} - i\frac{\pi}{2}$ in both limits $\theta \to 0_\pm$.
Thus, as in Region (Exp-G-ii), no ambiguity arises in the choice of the contributing saddle point.
Unlike in Region (Exp-G-ii), however, in this case, the lapse saddle point lies in the lower half of the complex lapse plane, $\operatorname*{Im} N_+ < 0$, and is therefore classified as no-boundary-type according to the lapse-based criterion.
Nevertheless, evaluating the action at the saddle point yields a negative real exponent, as in Region (Exp-G-ii):
\begin{align}
F(N_+ ) = \frac{-2}{\hbar} \frac{3V_3}{8\pi G} \sqrt{|B|C} 
\end{align}
% Therefore, according to the amplitude-based criterion, this is interpreted as a tunneling-type transition. Similarly to Region (Exp-G-ii), the analytical solution for the transition amplitude is expressed using the modified Bessel function of the second kind, $K_0$, as follows:
Therefore, according to the amplitude-based criterion, this is interpreted as a tunneling-type transition.
As in Region (Exp-G-ii), the distinction between outgoing and incoming waves 
%WKB branches 
cannot be made because $N_+$ is purely imaginary.

Similarly to Region (Exp-G-ii), the analytical solution for the transition amplitude is expressed using the modified Bessel function of the second kind, $K_0$, as follows:
\begin{align}
G(\hbar)=& \frac{1}{8\pi G} \frac{3V_3}{2\pi\hbar} K_0 \left( \frac{3V_3}{8\pi G} \frac{2}{\hbar} \sqrt{|B|C} \right).
\end{align}

For $A=0$, the lapse integral takes the same mathematical form as in JT quantum cosmology. The scalar-field boundary data, however, make Region (Exp-G-ii) accessible, whereas this region is absent in the JT gravity setup of Ref.~\cite{vrcy-y61l}, where the coefficient of the term linear in the lapse has a fixed sign. Within each class of boundary separations, the sign of $B$ distinguishes classically allowed and forbidden transitions.

Although the contributing lapse saddle points in Regions (Exp-G-ii) and (Exp-M-ii) lie in opposite half-planes, the transition amplitudes in both regions are expressed in terms of the modified Bessel function $K_0$ and are exponentially suppressed in the limit $\hbar\to0$. Consequently, in Region (Exp-M-ii), the lapse-based criterion classifies the contributing saddle point as no-boundary-type, whereas the amplitude-based criterion classifies it as tunneling-type. This demonstrates that the two criteria characterize distinct properties of the same complex saddle point.

% \subsubsection*{\underline{Relation to the outgoing-wave boundary condition}}
% Finally, we comment on the relation between the amplitude-based classification and the outgoing-wave boundary condition in Vilenkin's tunneling proposal~\cite{PhysRevD.30.509,PhysRevD.98.066003}.

% In Regions (Exp-G-ii) and (Exp-M-ii), the contributing tunneling-type saddles are purely imaginary, and hence their on-shell actions satisfy $\operatorname{Re}S_c(N_c)=0$.
% Their leading semiclassical contributions therefore have no oscillatory WKB phase, so the distinction between outgoing and incoming WKB branches cannot be made within these regions.\footnote{
% Taking the large-$a_f$ limit while keeping the other boundary data fixed necessarily leads to $B<0$ and $C<0$, so that the transition eventually belongs to Region (Exp-G-i).In Region (Exp-G-i), the contributing positive-real lapse saddle yields an outgoing WKB wave for sufficiently large $a_f$.
% }
% Thus, the tunneling-type classification according to the amplitude-based criterion does not by itself imply that the corresponding saddle satisfies Vilenkin's outgoing-wave boundary condition.

%%%%%%%%%%%%%%%%%%%%%%%%%%%%%%%%%%%%%%%%%%%%%%%%%%%%%%%%%%%
\subsection{A $\cosh$ scalar potential ($A\neq 0$)}
%%%%%%%%%%%%%%%%%%%%%%%%%%%%%%%%%%%%%%%%%%%%%%%%%%%%%%%%%%%
We now turn to the generic case $A\neq0$, for which the cubic term in the on-shell action is present. 
The saddle-point equation derived from Eq.~\eqref{eq:onshell_full_action} has the same algebraic structure as that encountered in four-dimensional pure gravity~\cite{PhysRevD.95.103508,PhysRevD.110.083508}.
As in the $A=0$ case, we introduce the variable transformation $N=e^z$ to analyze the Lefschetz thimbles. The saddle points are then given by
\begin{align}
\begin{split}
        z^{(m)}_{+\pm} &= \ln \left(+\sqrt{\frac{-B \pm \sqrt{B^2 +12AC}}{6A}} \right)+2\pi im\\
            z^{(m)}_{-\pm} &= \ln \left(- \sqrt{\frac{-B \pm \sqrt{B^2 +12AC}}{6A}} \right)+2\pi im
\end{split}
\end{align}
where $m \in \mathbb{Z}$, with the same branch convention for the logarithm as in the $A=0$ sector. 
Exponentiating these solutions gives the four lapse saddles
\begin{align}
        N_{+\pm} : = +\sqrt{\frac{-B \pm \sqrt{B^2+12AC}}{6A}},\quad
        N_{-\pm}: = -\sqrt{\frac{-B \pm \sqrt{B^2+12AC}}{6A}}.
\label{eq:saddleN-cosh}
\end{align}

The scalar-field boundary data allow $C$ to take either sign.
We first consider geometry-dominated boundary separations ($C<0$),
which include the pure-gravity case, and then turn to matter-dominated
boundary separations ($C>0$), which arise only in the presence of
matter.

%%%%%%%%%%%%%%%
\subsubsection{Geometry-dominated boundary separation ($C<0$)}
%%%%%%%%%%%%%%%%%%%%%%%%%%%%%%%%%%%%%%%%%%%

For geometry-dominated boundary separations ($C<0$), the classification for parameter space parallels that of four-dimensional pure Einstein gravity \cite{PhysRevD.95.103508,PhysRevD.110.083508}.\footnote{
In this regime, the parameters $A$, $B$ and $C$ here correspond to $\alpha$, $\beta$ and $\gamma$ in \cite{PhysRevD.110.083508} (up to the overall normalization)
}
The Hamiltonian constraint, evaluated on the classical solution at fixed $N$, reads
\begin{align}
    \frac{\partial S_c}{\partial N}
    = \frac{3V_3}{8\pi G}
    \left(3AN^2+B-\frac{C}{N^2}\right)=0.
\end{align}
For $B<-\sqrt{12A|C|}$, the constraint admits two distinct positive real lapse solutions, corresponding to classically allowed transitions in the extended
minisuperspace $(x,y)$. 
For $B>-\sqrt{12A|C|}$, no real lapse satisfies the constraint, and the transitions are classically forbidden. 
In the latter case, the lapse saddle points have both nonzero real and imaginary parts for $B^2+12AC<0$, whereas they are purely imaginary for $B^2+12AC>0$ and $B>0$. 

When the scalar field is held at its potential minimum $\phi_\ast$, these three cases have a simple interpretation in terms of the scale factors at the two boundaries.
The location and value of the minimum are given by
\begin{align}
  \phi_* = \frac14\ln\!\left(\frac{\alpha-\beta}{\alpha+\beta}\right),
  \qquad
  U(\phi_*) = \sqrt{\alpha^2-\beta^2} = \sqrt{12A}.
\end{align}
Setting $\phi_i=\phi_f=\phi_*$, we find 
\begin{align}
  B^2+12AC
  = \left( a_i^2 U(\phi_*)-K \right) \left( a_f^2 U(\phi_*)-K \right) .
\end{align}
The physical meaning of each factor follows from the local Hamiltonian constraint for $\phi(t)=\phi_*$,
\begin{align}
  \left(\frac{a\dot a}{N}\right)^2 = a^2 U(\phi_*)-K .
\end{align}
This implies that the classical turning point of the scale factor is at $a^2=K/U(\phi_*)$.
A boundary scale factor lies on the Lorentzian side of the turning point for $a^2 U(\phi_*)>K$ and on the Euclidean side for $a^2 U(\phi_*)<K$.
The factorization above then shows that the two boundary scale factors lie on opposite sides of the turning point if $B^2+12AC<0$ and on the same side if $B^2+12AC>0$. 
In the latter case, since 
\begin{align}
-2B= \left( a_i^2 U(\phi_*)  -K \right) +\left( a_f^2 U(\phi_*) -K \right) ,
\end{align}
both boundary scale factors lie on the Lorentzian side for $B<0$ and on the Euclidean side for $B>0$.
Excluding the degenerate boundaries $B^2+12AC=0$, we distinguish the following three regions,  giving in parentheses the physical interpretation of each transition when the scalar field is held at its potential minimum:
\begin{description}
  \item[(Cosh-G-i)] $C<0 , \, B^2+12AC >0, \, B<0$ (``Lorentzian-Lorentzian'' transition)
  \item[(Cosh-G-ii)] $C<0, \, B^2+12AC <0$ (mixed ``Euclidean-Lorentzian'' transition)
  \item[(Cosh-G-iii)] $C<0, \, B^2+12AC >0, \, B>0$ (``Euclidean-Euclidean'' transition)
\end{description}
As we show below, each region has qualitatively the same thimble structure as its counterpart in four-dimensional pure gravity \cite{PhysRevD.95.103508,PhysRevD.110.083508}.

%%%%%%%%%%%%%%%%%%%%%%%%%%%%%%%%%%%%%%%%%%%
\subsubsection*{\underline{Region (Cosh-G-i)} ($C<0 , \, B^2+12AC >0, \, B<0$)}
\begin{figure}[t]
  \centering
  \includegraphics[width=0.50\linewidth]{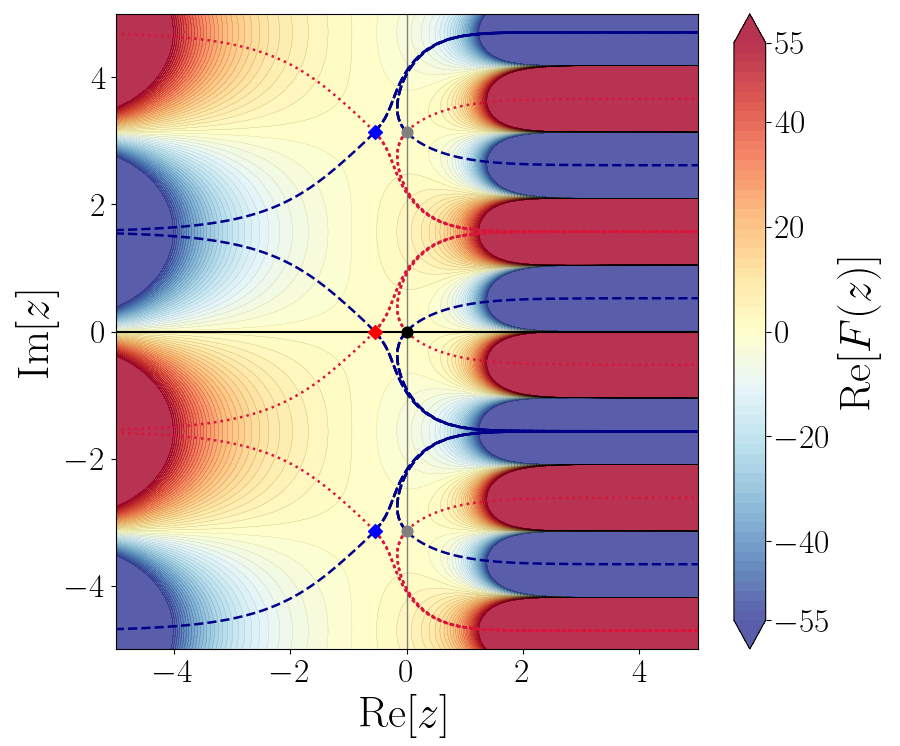}
  \caption{Contour plot of $\operatorname*{Re}[F(z)]$ in the complex $z$ plane for $A=1$, $B=-4$, $C=-1$, and $\hbar=1$, corresponding to the parameter Region (Cosh-G-i), where $C<0$, $B^2+12AC>0$, and $B<0$. The saddle points $z_{++}^{(m)}$, $z_{-+}^{(m)}$, $z_{+-}^{(m)}$, and $z_{--}^{(m)}$ are marked by black, gray, red, and blue circles, respectively. The blue dashed and red dotted curves represent the corresponding Lefschetz thimbles and dual thimbles, respectively. The original integration contour is shown as a horizontal black line.}
  \label{figure:Aneq0_Cm_Dp_Bm}
\end{figure}
%%%%%%%%%%%%%%%%%%%%%%%%%%%%%%%%%%%%%%%%%%%

In this region, the saddle points $z^{(0)}_{++}$ and $z^{(0)}_{+-}$ unambiguously contribute to the integral as illustrated in Fig.~\ref{figure:Aneq0_Cm_Dp_Bm}. 
Both contributing lapse saddle points are real,
$\operatorname*{Im}N_{++}=\operatorname*{Im}N_{+-}=0$, and satisfy
$\operatorname*{Re}F(N_{++})=\operatorname*{Re}F(N_{+-})=0$.
Hence, the transition amplitude is oscillatory.
Since both contributing saddles have positive real lapse, both contributions correspond to outgoing waves for $a_f>a_i$.
Indeed, the saddle-point actions in the large-$a_f$ limit behave as
\begin{equation}
    S_c(N_{+\pm})=
    -\frac{V_3\sqrt{U(\phi_*)}}{4\pi G}a_f^3
    \left[
    \cosh^3(\phi_f-\phi_*)
    \pm|\sinh(\phi_f-\phi_*)|^3
    \right]+O(a_f) ,
\end{equation}
which explicitly exhibits the outgoing character.

\subsubsection*{\underline{Region (Cosh-G-ii)} ($C<0$, $B^2+12AC<0$)}
% %%%%%%%%%%%%%%%%%%%%%%%%%%%%%%%%%%%%%%%%%%%
\begin{figure}[t]
  \centering
  \begin{minipage}[t]{0.5\linewidth}
    \centering
    \includegraphics[keepaspectratio,width=\linewidth]{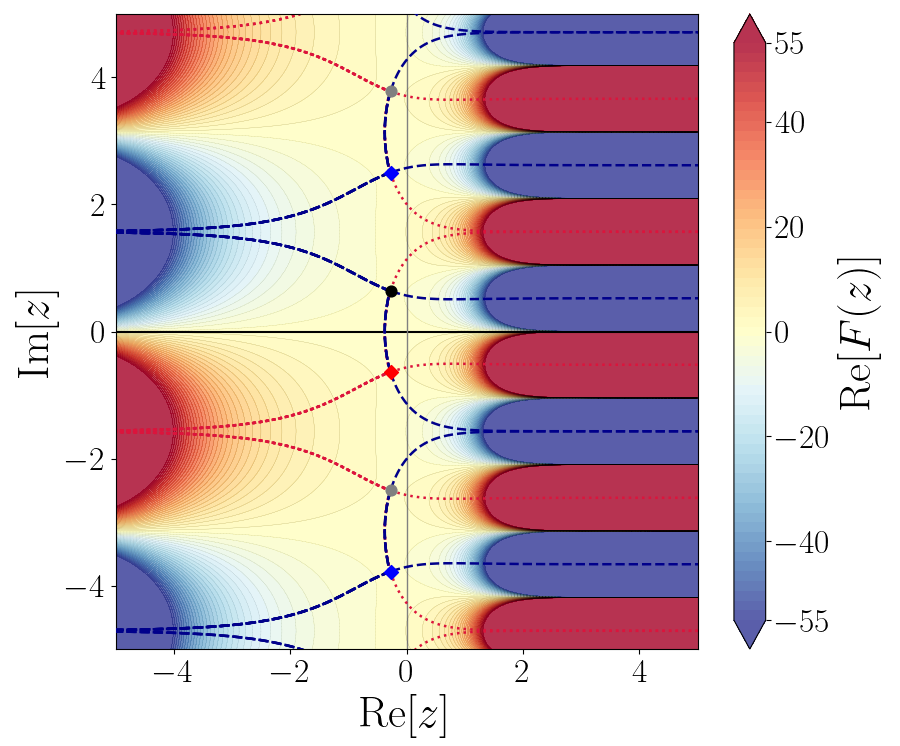}
    \subcaption{$\theta=0$}
    \label{figure:Aneq0_Cm_Dm_theta0}
  \end{minipage}
  \\[10pt]
  \begin{minipage}[t]{0.5\linewidth}
    \centering
    \includegraphics[keepaspectratio,width=\linewidth]{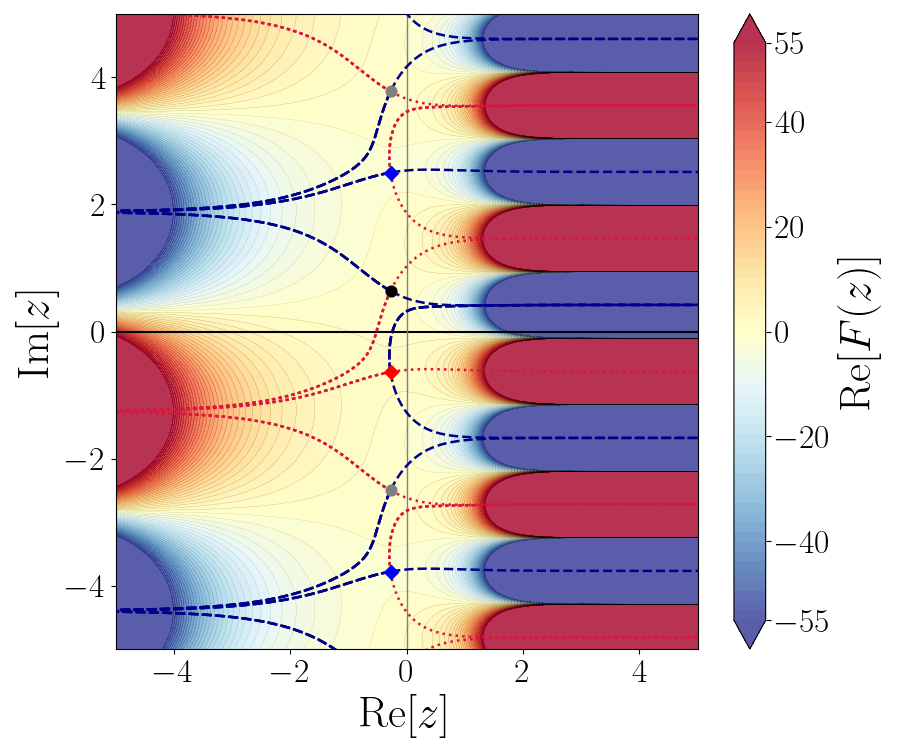}
    \subcaption{$\theta=-\frac{\pi}{10}$}
    \label{figure:Aneq0_Cm_Dm_thetam}
  \end{minipage}\begin{minipage}[t]{0.5\linewidth}
    \centering
    \includegraphics[keepaspectratio,width=\linewidth]{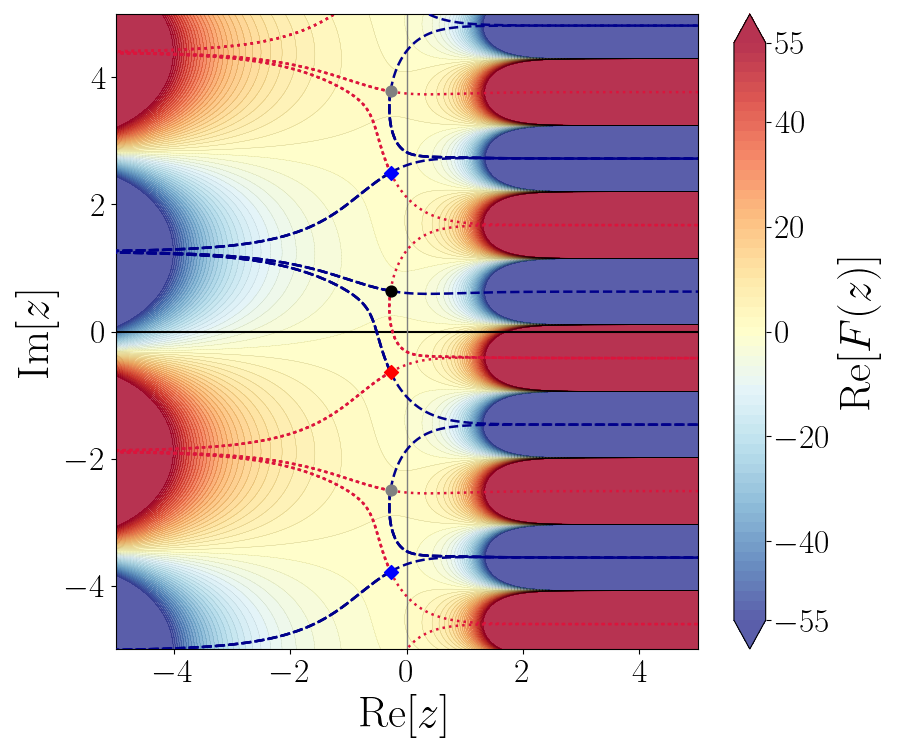}
    \subcaption{$\theta=+\frac{\pi}{10}$}
    \label{figure:Aneq0_Cm_Dm_thetap}
  \end{minipage}
  \caption{A plot similar to Fig.~\ref{figure:Aneq0_Cm_Dp_Bm}
    for $A=1,\, B=-1$ and $C=-1$, corresponding to parameter
    Region (Cosh-G-ii), together with the complex
    deformation of the contour induced by a phase
    rotation of $\hbar$, with $\hbar=|\hbar|e^{i\theta}$.}
  \label{figure:Aneq0_Cm_Dm}
\end{figure}
% %%%%%%%%%%%%%%%%%%%%%%%%%%%%%%%%%%%%%%%%%%%
We next consider Region (Cosh-G-ii) illustrated in Fig.~\ref{figure:Aneq0_Cm_Dm_theta0}. 
In this region, some Lefschetz thimbles pass through two saddle points, indicating that the parameters lie on a Stokes line. To resolve this degeneracy, we introduce a nonzero phase $\theta$, following the same prescription as in the $A=0$ analysis.
As shown in Figs.~\ref{figure:Aneq0_Cm_Dm_thetam} and \ref{figure:Aneq0_Cm_Dm_thetap}, the saddle point contributing to the integral is $z^{(0)}_{++}$ in both limits $\theta \to 0_\pm$.
This indicates that the lapse saddle point is located in the upper half of the complex lapse plane, $\operatorname{Im} N_{++}>0$, and is therefore classified as tunneling-type according to the lapse-based criterion. Moreover, since $\operatorname{Re}F(N_{++})<0$, the corresponding transition amplitude is exponentially suppressed and is also classified as tunneling-type according to the amplitude-based criterion. Thus, the two classifications agree in this region.
Moreover, since $\operatorname{Re}N_{++}>0$, the contributing
saddle exhibits outgoing behavior for $a_f>a_i$.
For $\phi_f=\phi_*$ and $a_i^2U(\phi_i)<K$, the large-$a_f$ limit can be taken within this region.
In this limit, the real part of the saddle-point action behaves as
\begin{equation}
    \operatorname{Re}S_c(N_{++})
    =-\frac{V_3\sqrt{U(\phi_*)}}{4\pi G}a_f^3+O(a_f),
\end{equation}
which explicitly exhibits the outgoing-wave behavior as in four-dimensional pure gravity~\cite{PhysRevD.95.103508}.\footnote{For generic fixed scalar-field boundary values, however, the large-$a_f$ limit need not remain within Region (Cosh-G-ii).}

\subsubsection*{\underline{Region (Cosh-G-iii)} ($C<0, \,  B^2+12AC>0, \, B>0$) }
%%%%%%%%%%%%%%%%%%%%%%%%%%%%%%%%%%%%%%%%%%%
\begin{figure}[t]
  \centering
  \begin{minipage}[t]{0.5\linewidth}
    \centering
    \includegraphics[keepaspectratio,width=\linewidth]{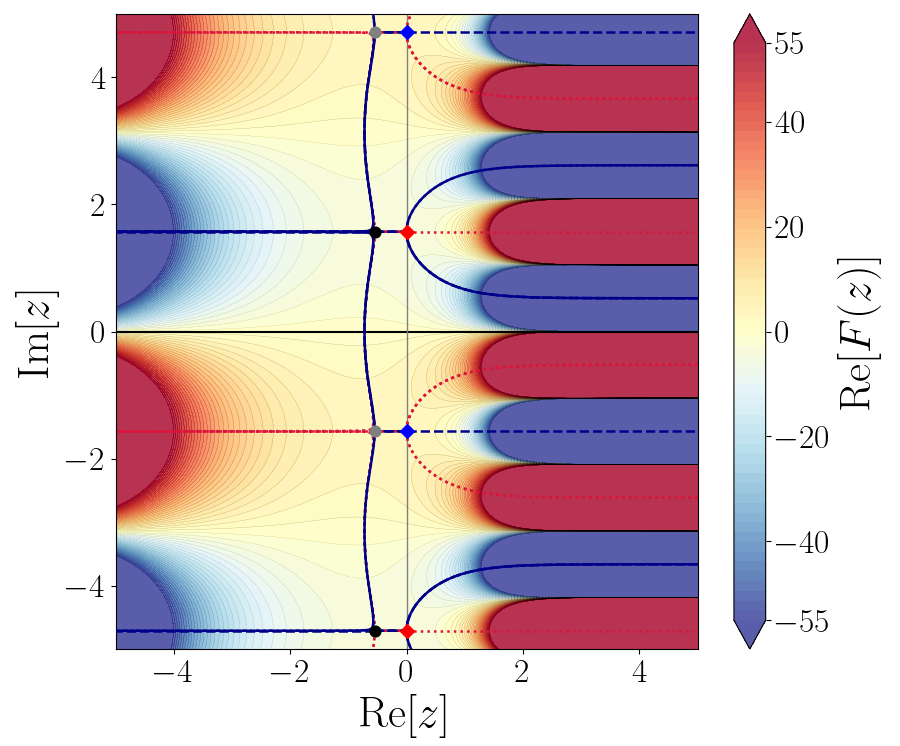}
    \subcaption{$\theta=0$}
    \label{figure:Aneq0_Cm_Dp_Bp_theta0}
  \end{minipage}
  \\[10pt]
  \begin{minipage}[t]{0.5\linewidth}
    \centering
    \includegraphics[keepaspectratio,width=\linewidth]{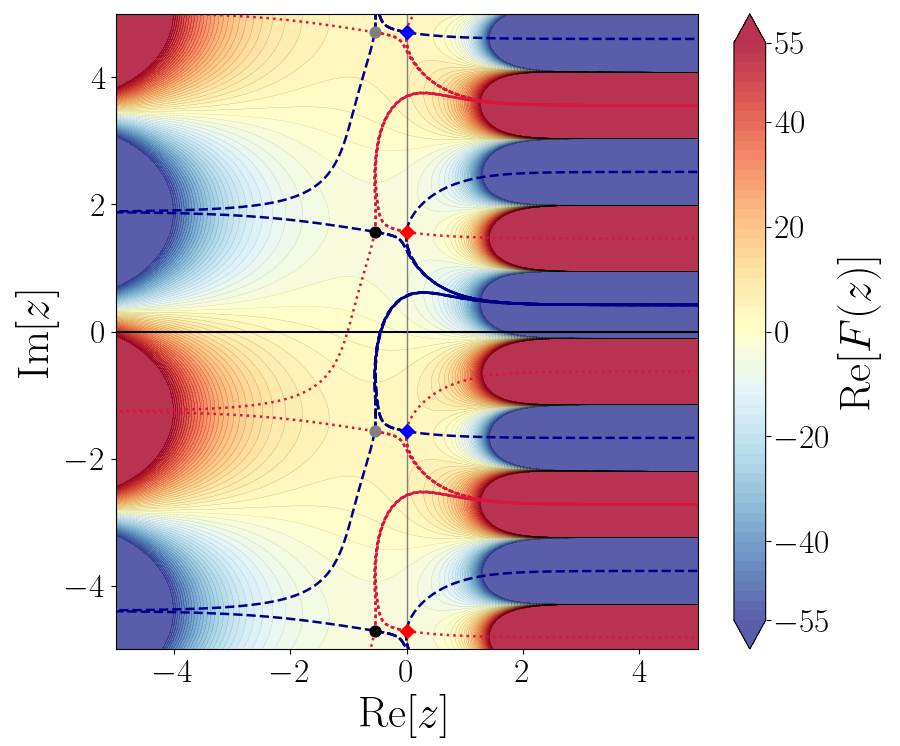}
    \subcaption{$\theta=-\frac{\pi}{10}$}
    \label{figure:Aneq0_Cm_Dp_Bp_thetam}
  \end{minipage}\begin{minipage}[t]{0.5\linewidth}
    \centering
    \includegraphics[keepaspectratio,width=\linewidth]{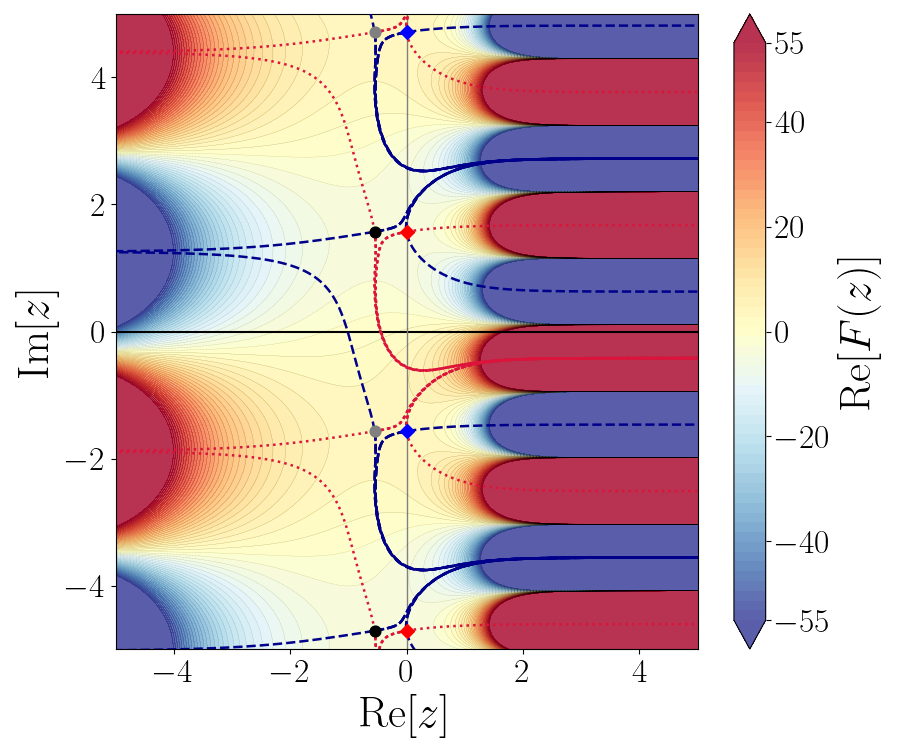}
    \subcaption{$\theta=+\frac{\pi}{10}$}
    \label{figure:Aneq0_Cm_Dp_Bp_thetap}
  \end{minipage}
  \caption{A plot similar to Fig.~\ref{figure:Aneq0_Cm_Dp_Bm}
    for $A=1,\, B=4$ and $C=-1$, corresponding to parameter
    Region (Cosh-G-iii), together with the complex
    deformation of the contour induced by a phase
    rotation of $\hbar$, with $\hbar=|\hbar|e^{i\theta}$.}
  \label{figure:Aneq0_Cm_Dp_Bp}
\end{figure}
%%%%%%%%%%%%%%%%%%%%%%%%%%%%%%%%%%%%%%%%%%%
We next turn to Region (Cosh-G-iii)
as shown in Fig.~\ref{figure:Aneq0_Cm_Dp_Bp_theta0}. 
As in Region (Cosh-G-ii), the thimble configuration lies on a Stokes line, and we, therefore, introduce a nonzero phase $\theta$ to resolve the thimble decomposition.
As shown in Figs.~\ref{figure:Aneq0_Cm_Dp_Bp_thetam} and \ref{figure:Aneq0_Cm_Dp_Bp_thetap}, a Stokes phenomenon occurs, and the set of contributing saddle points changes between the two lateral limits.
For $\theta\to0_+$, both $z_{++}^{(0)}$ and $z_{+-}^{(0)}$ contribute to the integral (Fig.~\ref{figure:Aneq0_Cm_Dp_Bp_thetap}), whereas for $\theta\to0_-$ only $z_{++}^{(0)}$ contributes (Fig.~\ref{figure:Aneq0_Cm_Dp_Bp_thetam}).
Both corresponding lapse saddle points lie in the upper half of the complex lapse plane, $\operatorname{Im}N_{++}>0$ and $\operatorname{Im}N_{+-}>0$.
Moreover, their saddle-point exponents satisfy $\operatorname{Re}F(N_{++})<0$ and $\operatorname{Re}F(N_{+-})<0$. Thus, both saddle points are classified as tunneling-type according to both the lapse-based and amplitude-based criteria.
Despite their classification as tunneling-type, both lapse saddles are purely imaginary, so the distinction between outgoing and incoming waves
cannot be made in either lateral limit.

%%%%
\subsubsection{Matter-dominated boundary separation ($C>0$)}
%%%

We now turn to matter-dominated boundary separations ($C>0$).
In contrast to the geometry-dominated case, for $C>0$, the Hamiltonian constraint always admits one positive real lapse solution, irrespective of the value of $B$.
Thus, the sign of $B$ no longer distinguishes classically allowed and forbidden transitions.

Instead, we focus on the competition between the spatial curvature and the effective potential along the classical trajectory. Using the Hamiltonian constraint, the on-shell action evaluated at the real lapse saddle $N_{++}$ can be
expressed as
\begin{align}
\begin{split}
    S_c(N_{++})&= \frac{3V_3}{4\pi G}N_{++}\int_0^1 dt\,\left[K-a_c^2 U(\phi_c)\right] \\
    %&= \frac{3V_3}{4\pi G}N_{++}\left(B+2AN_{++}^2\right)\\
    &= \frac{V_3}{4\pi G}N_{++}\left(2B+\sqrt{B^2+12AC}\right).
\end{split}
\end{align}
The sign of the on-shell action is determined by the relative size of the curvature and potential terms integrated along the trajectory in the extended $(x,y)$ minisuperspace.
When $x_c(t)>|y_c(t)|$ throughout the interval, this comparison has a direct interpretation along the real Lorentzian evolution of $a$ and $\phi$.
The spatial curvature term dominates for $B>-2\sqrt{AC}$, whereas the effective potential term dominates for $B<-2\sqrt{AC}$.
At $B=-2\sqrt{AC}$, the two contributions balance, and the on-shell action at the real saddle vanishes.\footnote{The on-shell action also vanishes at the purely
imaginary lapse saddles $N_{\pm-}$ for $B=2\sqrt{AC}$.
However, this condition does not correspond to the balance
between the spatial curvature and effective potential terms
along a real classical trajectory and hence does not enter
the present classification.}
We thus distinguish the following three regions, labeled (i), (ii), and (iii) for the curvature-dominated, effective-potential-dominated, and balanced cases, respectively:
\begin{description}
  \item[(Cosh-M-i)] $C>0, \, B>-2\sqrt{AC} $ (Curvature-dominated)
  \item[(Cosh-M-ii)] $C>0, \, B<-2\sqrt{AC}$ (Potential-dominated)
  \item[(Cosh-M-iii)] $C>0,\, B = -2\sqrt{AC}$ (Balanced)
\end{description}
These regions are new regions made accessible by the matter field. As in the sector $A=0$, the regions of $C>0$ are not accessible in the case of creation from nothing $a_i=0$.

%%%%%%%%%%%%%%%%%%%%%%%%%%%%%%%%%%%%%%%%%%%
\subsubsection*{\underline{Region (Cosh-M-i)} ($C>0$, $B>-2\sqrt{AC}$)}
\begin{figure}[t] 
\centering
\includegraphics[width=0.50\linewidth]{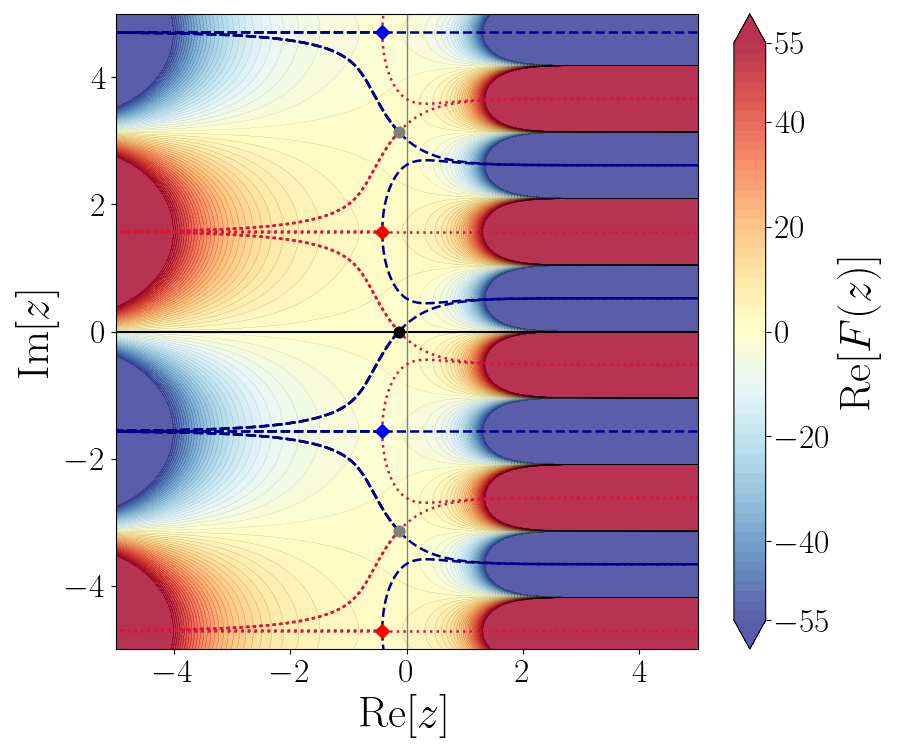}
	\caption{A plot similar to Fig.~\ref{figure:Aneq0_Cm_Dp_Bm} for $A=1,\, B=-1$ and $C=1$, corresponding to parameter Region (Cosh-M-i). }
	\label{figure:Aneq0_Cp_Blarge}
\end{figure} 
%%%%%%%%%%%%%%%%%%%%%%%%%%%%%%%%%%%%%%%%%%%

We first consider Region (Cosh-M-i) illustrated in Fig.~\ref{figure:Aneq0_Cp_Blarge}.
In this region, the saddle point $z^{(0)}_{++}$ unambiguously contributes to the integral. 
The contributing lapse saddle point is real, $\operatorname*{Im}N_{++}=0$, and satisfies $\operatorname*{Re}F(N_{++})=0$.
Hence, the transition amplitude is oscillatory.
As in Region (Exp-M-i), the real saddle $N_{++}$ can yield either an outgoing or an incoming wave even for regular trajectories with $a_f>a_i$ (see Appendix~\ref{subsec:outgoing_matter}).

\subsubsection*{\underline{Region (Cosh-M-ii)} ($C>0$, $B<-2\sqrt{AC}$)}
% %%%%%%%%%%%%%%%%%%%%%%%%%%%%%%%%%%%%%%%%%%%
\begin{figure}[t]
  \centering
  \begin{minipage}[t]{0.5\linewidth}
    \centering
    \includegraphics[keepaspectratio,width=\linewidth]{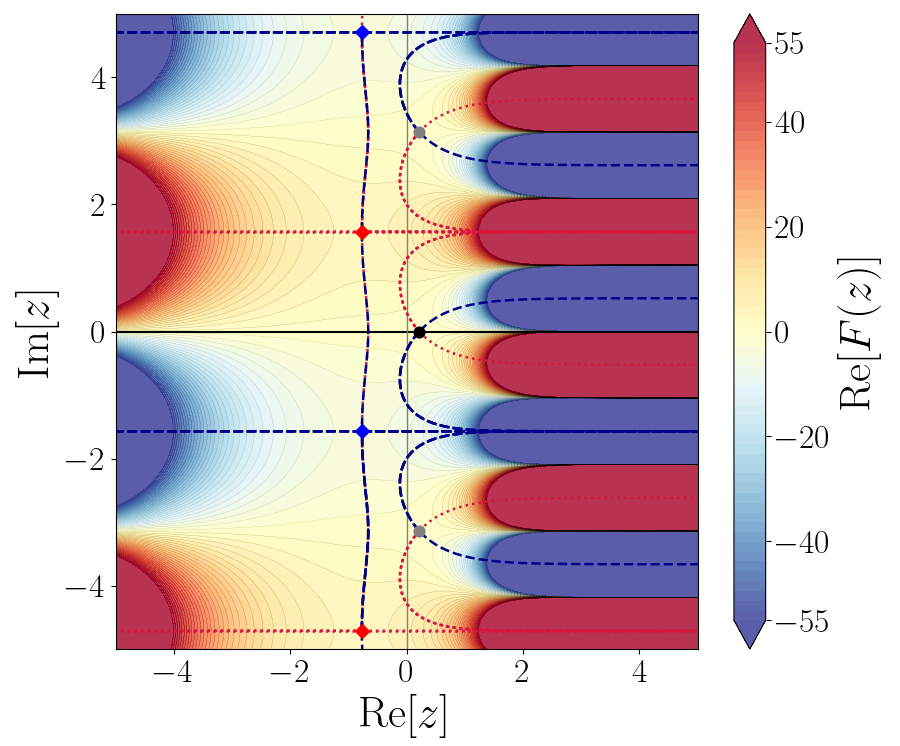}
    \subcaption{$\theta=0$}
    \label{figure:Aneq0_Cp_Bsmall_theta0}
  \end{minipage}
  \\[10pt]
  \begin{minipage}[t]{0.5\linewidth}
    \centering
    \includegraphics[keepaspectratio,width=\linewidth]{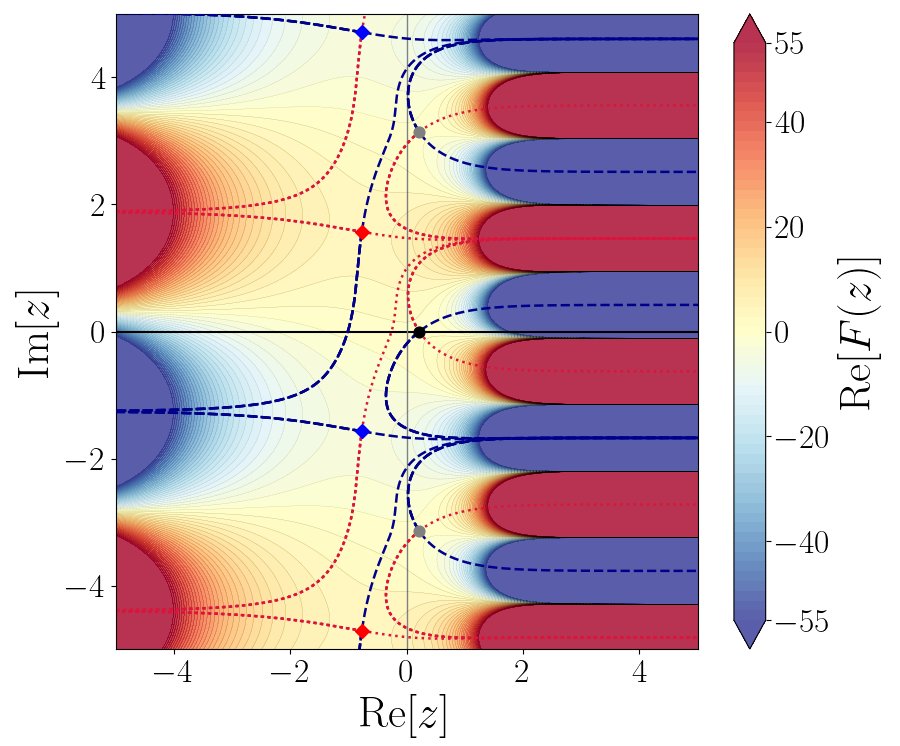}
    \subcaption{$\theta=-\frac{\pi}{10}$}
    \label{figure:Aneq0_Cp_Bsmall_thetam}
  \end{minipage}\begin{minipage}[t]{0.5\linewidth}
    \centering
    \includegraphics[keepaspectratio,width=\linewidth]{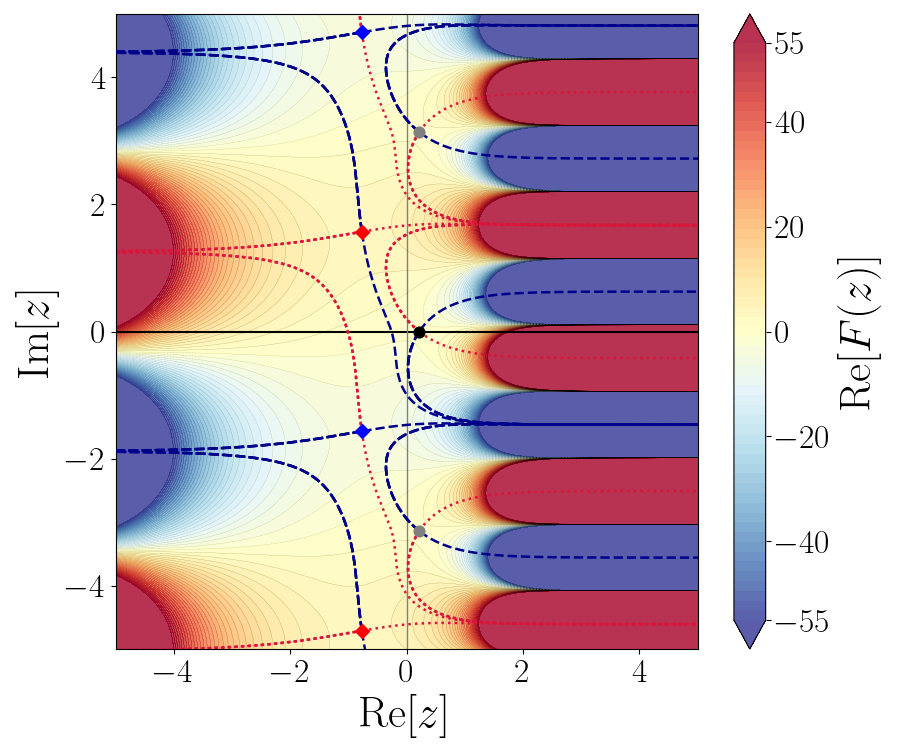}
    \subcaption{$\theta=+\frac{\pi}{10}$}
    \label{figure:Aneq0_Cp_Bsmall_thetap}
  \end{minipage}
  \caption{A plot similar to Fig.~\ref{figure:Aneq0_Cm_Dp_Bm}
    for $A=1,\, B=-4$ and $C=1$, corresponding to parameter
    Region (Cosh-M-ii), together with the complex
    deformation of the contour induced by a phase
    rotation of $\hbar$, with $\hbar=|\hbar|e^{i\theta}$.}
  \label{figure:Aneq0_Cp_Bsmall}
\end{figure}
% %%%%%%%%%%%%%%%%%%%%%%%%%%%%%%%%%%%%%%%%%%%

Fig.~\ref{figure:Aneq0_Cp_Bsmall_theta0} shows that Region (Cosh-M-ii) lies on a Stokes line at $\theta =0$.\footnote{
The right panel of Fig.~7 in Ref.~\cite{Bramberger:2019zks} shows the flows in the complex $N$-plane at a different point in this region, with $N =e^z$ in our notation. The authors identified the lower-half-plane saddle as contributing. Below we examine the thimble structures for nonzero $\theta$ and verify that this saddle contributes in both limits $\theta\to 0_\pm$.}
Indeed, at $\theta=0$, the figure shows a steepest descent connecting the two saddles  with purely imaginary lapse.
To resolve the degeneracy of the thimble decomposition, we give $\hbar$ a small phase $\theta$.\footnote{
For $A,C>0$, the integral along the real $z$-axis converges for small negative $\theta$. 
For small positive $\theta$, we keep the contour on the real axis throughout the region shown in Figs.~\ref{figure:Aneq0_Cp_Bsmall} and~\ref{figure:Aneq0_Cp_Bequal} and bend its tails into the adjacent decay sectors. For example, we may take $\operatorname{Im}z\to-2\theta$ as $\operatorname{Re}z\to-\infty$ and $\operatorname{Im}z\to\theta$ as $\operatorname{Re}z\to+\infty$.
}
As shown in Figs.~\ref{figure:Aneq0_Cp_Bsmall_thetam} and \ref{figure:Aneq0_Cp_Bsmall_thetap}, the saddle points contributing to the integral are $z^{(0)}_{++}$ and $z^{(0)}_{--}$ in both limits $\theta \to 0_\pm$.
The saddle point $N_{++}$ is real, $\operatorname{Im}N_{++}=0$, and its saddle-point exponent satisfies $\operatorname{Re}F(N_{++})=0$.
It therefore gives an oscillatory contribution.
By contrast, the saddle point $N_{--}$ lies in the lower half of the complex lapse plane, $\operatorname{Im}N_{--}<0$, while its saddle-point exponent satisfies $\operatorname{Re}F(N_{--})<0$.
Thus, $N_{--}$ is classified as no-boundary-type according to the lapse-based criterion, but as tunneling-type according to the amplitude-based criterion. Hence, the two classifications do not agree for this saddle point. This mismatch occurs even though the same set of saddle points contributes in both lateral limits $\theta\to0_\pm$, showing that it is not caused by an ambiguity in the contributing saddle point decomposition.

The contribution from $N_{++}$ corresponds to an outgoing wave for regular trajectories with $a_f>a_i$ (see Appendix~\ref{subsec:outgoing_matter}).
Despite its classification as tunneling-type according to the amplitude-based criterion, the distinction between outgoing and incoming waves cannot be made for $N_{--}$ because it is purely imaginary.

\subsubsection*{\underline{Region (Cosh-M-iii)} $(C>0, B=-2\sqrt{AC})$.}
% %%%%%%%%%%%%%%%%%%%%%%%%%%%%%%%%%%%%%%%%%%%
\begin{figure}[t]
  \centering
  \begin{minipage}[t]{0.5\linewidth}
    \centering
    \includegraphics[keepaspectratio,width=\linewidth]{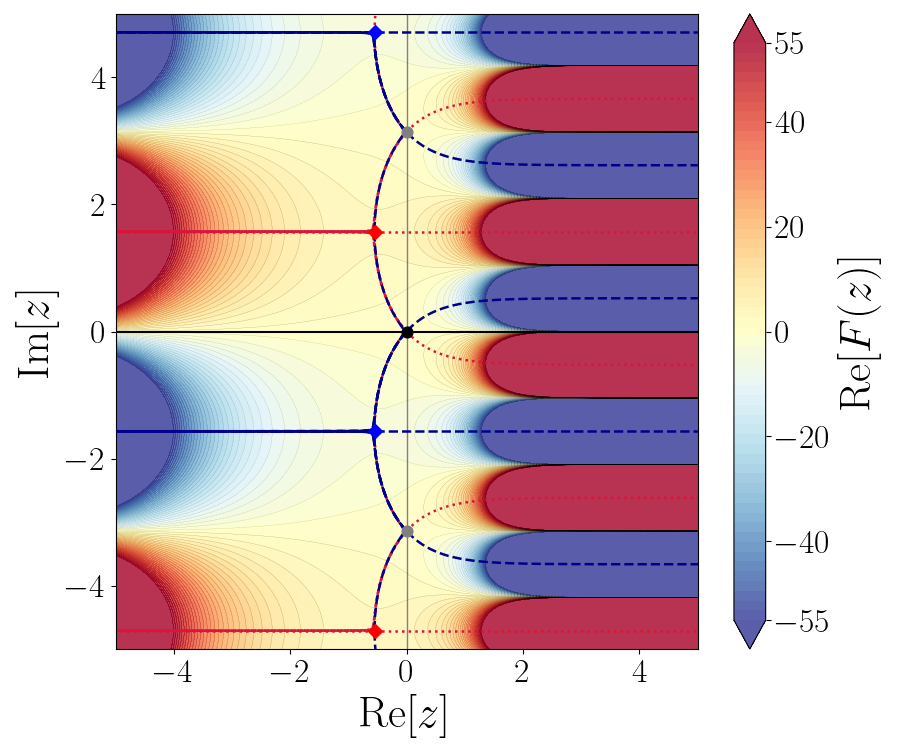}
    \subcaption{$\theta=0$}
    \label{figure:Aneq0_Cp_Bequal_theta0}
  \end{minipage}
  \\[10pt]
  \begin{minipage}[t]{0.5\linewidth}
    \centering
    \includegraphics[keepaspectratio,width=\linewidth]{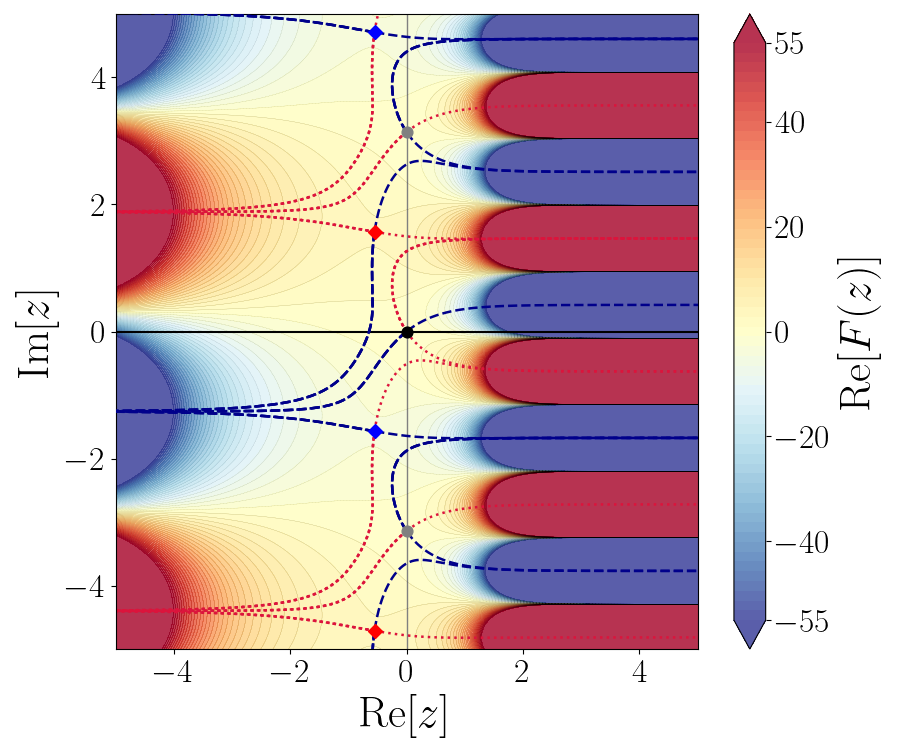}
    \subcaption{$\theta=-\frac{\pi}{10}$}
    \label{figure:Aneq0_Cp_Bequal_thetam}
  \end{minipage}\begin{minipage}[t]{0.5\linewidth}
    \centering
    \includegraphics[keepaspectratio,width=\linewidth]{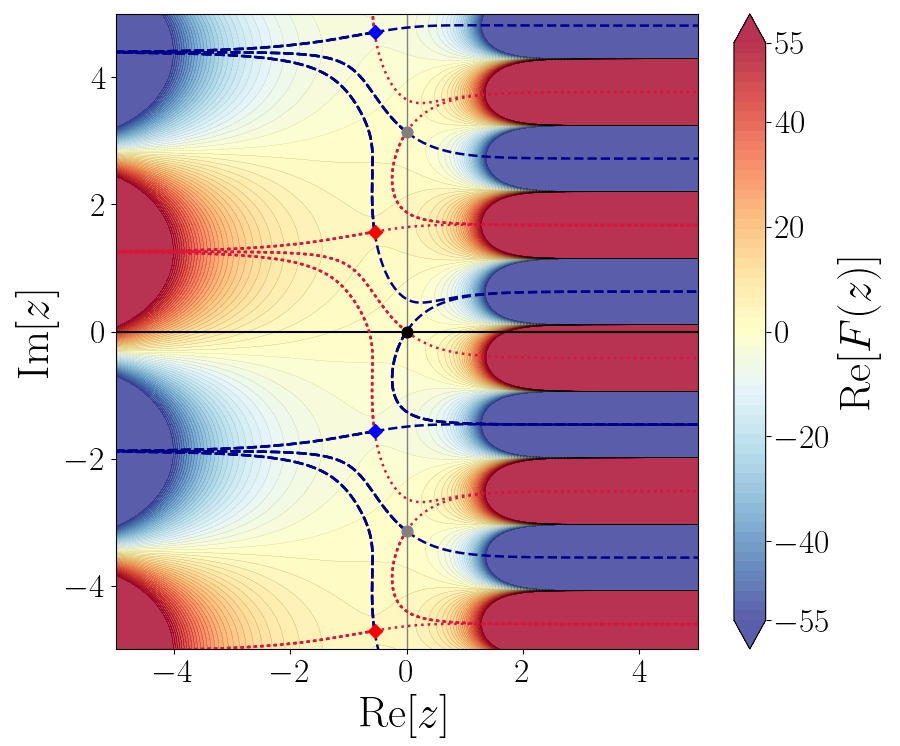}
    \subcaption{$\theta=+\frac{\pi}{10}$}
    \label{figure:Aneq0_Cp_Bequal_thetap}
  \end{minipage}
  \caption{A plot similar to Fig.~\ref{figure:Aneq0_Cm_Dp_Bm}
    for $A=1,\, B=-2$ and $C=1$, corresponding to parameter
    Region (Cosh-M-iii), together with the complex
    deformation of the contour induced by a phase
    rotation of $\hbar$, with $\hbar=|\hbar|e^{i\theta}$.}
  \label{figure:Aneq0_Cp_Bequal}
\end{figure}
% %%%%%%%%%%%%%%%%%%%%%%%%%%%%%%%%%%%%%%%%%%%

In Region (Cosh-M-iii), some Lefschetz thimbles pass through more than two saddle points, indicating that the parameters lie on a Stokes line, as shown in Fig.~\ref{figure:Aneq0_Cp_Bequal_theta0}. 
To resolve this degeneracy, we introduce a nonzero phase $\theta$ in the same manner as in Region (Cosh-G-ii). 
Only the real saddle $N_{++}$ contributes to the positive-real lapse integral in the lateral limit $\theta\to0_-$, whereas both the real saddle $N_{++}$ and the purely imaginary saddle $N_{--}$ contribute in the limit $\theta\to0_+$, as shown in Figs.~\ref{figure:Aneq0_Cp_Bequal_thetam} and \ref{figure:Aneq0_Cp_Bequal_thetap}, respectively.
We analyze this phenomenon using resurgence in Subsection~\ref{subsection:resurgence}, 
where we show that the full transition amplitude remains continuous across the Stokes line.
As in Region (Cosh-M-ii), the contribution from the real saddle $N_{++}$ corresponds to an outgoing wave for regular trajectories with $a_f>a_i$.
The purely imaginary saddle $N_{--}$ is again classified as no-boundary-type according to the lapse-based criterion and as tunneling-type according to the amplitude-based criterion.
Despite the latter classification, the distinction between outgoing and incoming waves cannot be made for $N_{--}$.

For $A\neq0$, the geometry-dominated regions reproduce the corresponding pure-gravity thimble structures \cite{PhysRevD.95.103508,PhysRevD.110.083508}, whereas the matter-dominated regions have no counterpart in pure gravity. The latter are distinguished by the competition between the spatial curvature and effective potential contributions integrated along 
%the real classical trajectory.
the trajectory at the real lapse saddle $N_{++}$.

The mismatch between the lapse-based and amplitude-based classifications found in the $A=0$ case persists in Regions (Cosh-M-ii) and (Cosh-M-iii). Since the set of contributing saddle points in Region (Cosh-M-ii) is identical in both lateral limits $\theta\to0_\pm$, this mismatch is not tied to an ambiguity in the thimble decomposition. Rather, the two criteria characterize distinct properties of complex saddle points. As we show in Sec.~\ref{section:instability}, the lapse-based classification is closely related to the stability of perturbations.
Furthermore, as we have seen in both the Exp and Cosh regimes, the amplitude-based classification as tunneling-type does not by itself imply that the corresponding saddle satisfies Vilenkin's outgoing-wave boundary condition.

As we mentioned, for a discussion of an alternative integration contour for the lapse function, see Appendix~\ref{app:alternative_path}.
For $N\in(-\infty,\infty)$, the contributing saddle points and the associated Stokes phenomena depend on whether the contour passes above or below the origin. The mismatch between the lapse-based and amplitude-based classifications also persists in several parameter regions.

%%%%%%%%%%%%%%%%%%
\subsection{Resurgence and the Stokes jump in Region~(Cosh-M-iii)}\label{subsection:resurgence}
%%%%%%%%%%%%%%%%%%
In Region (Cosh-M-iii), only the real saddle $N_{++}$ contributes in the limit $\arg\hbar\to0_-$, whereas the saddle $N_{--}$ on the negative
imaginary lapse axis also contributes in the limit $\arg\hbar\to0_+$.
A natural question is how these two limits can give the same transition amplitude.
Using resurgence, we show directly that the additional contribution from $N_{--}$ is exactly canceled by the ambiguity of the Borel resummation of the semiclassical expansion around $N_{++}$.\footnote{
Related to gravity and cosmology, resurgence theory and related resummation techniques have been applied to quantum cosmology \cite{PhysRevD.110.083508,vrcy-y61l,Honda:2026joe,Honda2026}, inflation \cite{Honda:2023unh,Li:2026Resurgence}, black hole quasinormal modes \cite{Hatsuda:2021gtn,Hatsuda:2019eoj,Matyjasek:2019eeu,Eniceicu:2019npi}, Jackiw--Teitelboim gravity \cite{Griguolo:2021wgy,Gregori:2021tvs,Eynard:2023qdr,Cotler:2024xzz,vrcy-y61l}, Schwarzian theory \cite{Behtash:2026qwj}
and string theory \cite{Marino:2008vx,Garoufalidis:2010ya,Chan:2010rw,Chan:2011dx,Schiappa:2013opa,Marino:2006hs,Marino:2007te,Marino:2008ya,Pasquetti:2009jg,Aniceto:2011nu,Santamaria:2013rua,Couso-Santamaria:2014iia,Grassi:2014cla,Couso-Santamaria:2015wga,Couso-Santamaria:2016vcc,Couso-Santamaria:2016vwq,Kuroki:2019ets,Kuroki:2020rgg,Dorigoni:2022bcx,Baldino:2022aqm,Schiappa:2023ned,Iwaki:2023cek,Alexandrov:2023wdj,Schwick:2026Resurgence}.
} 
The details of the derivation are presented in Appendix~\ref{app:stokes_IIvi}.\footnote{
In Region (Cosh-G-iii), apart from the different functional dependence of the measure on $N$, the corresponding analysis has already been carried out in four-dimensional pure gravity \cite{PhysRevD.110.083508}.
}

To obtain integral representations of the Borel sums, we first rewrite the thimble integral through $N_{++}$ as a Laplace transform.\footnote{
For related Laplace representations of saddle-point integrals, see
Refs.~\cite{Voros1983,10.1098/rspa.1991.0119,10.1098/rspa.1997.0122}.
This technique has been used in the context of supersymmetric gauge theories \cite{Russo:2012kj,Aniceto:2014hoa,Honda:2016mvg,Honda:2016vmv,Honda:2017cnz,Fujimori:2018nvz,Fujimori:2021oqg}, complex Chern--Simons theory~\cite{Gukov:2016njj}, and Virasoro conformal blocks~\cite{BenjaminCollierMaloneyMeruliya2023}.
}
%Introducing
In Region (Cosh-M-iii), where $C>0$ and $B=-2\sqrt{AC}$, we set
\begin{align}
    N=N_{++}e^u,\qquad N_{++}=\left(\frac{C}{A}\right)^{1/4}.
\end{align}
%the on-shell action can be written as
The on-shell action then takes the form
\begin{align}
    S_c=\sigma f(u),
\end{align}
where
\begin{align}
 \sigma:=\frac{3V_3}{8\pi G} A^{1/4}C^{3/4}, \quad f(u):=e^{3u}-2e^u+e^{-u}.
\end{align}
We further introduce
\begin{align}
    h:=\frac{\hbar}{\sigma},\qquad t:=-i[f(u)-f(0)]=-if(u).
\end{align}
Under this transformation, the two lateral thimble integrals associated with the saddle point $N_{++}$ can be expressed, up to an overall normalization common to the transition amplitude, as
\begin{align}
    I_{++}^{\pm}(h)=\int_0^{e^{\pm i0}\infty}\mathrm{d}t\,e^{-\frac{t}{h}}\rho_{++}(t),
\end{align}
where $\rho_{++}(t)$ is identified with the Borel transform of the semiclassical expansion around $N_{++}$, as discussed in Appendix~\ref{subsection:Borel}.
The integration contours correspond to the lateral limits $\theta\to0_\pm$ of $\hbar=|\hbar|e^{i\theta}$, respectively.

As shown in Appendix~\ref{subsection:Branch_structure}, $\rho_{++}(t)$ has a branch point on the positive real $t$-axis
at
\begin{align}
    t_*=\frac{16}{3\sqrt{3}},
\end{align}
which corresponds to the saddle point $N_{--}$.
The two lateral contours pass on opposite sides of the cut extending from $t_*$ to $+\infty$.
As shown in Appendix~\ref{subsection:Relation_to_thimble}, the two lateral continuations of one branch of the $N_{++}$ thimble coincide with the two branches of the $N_{--}$ thimble.
Across the associated branch cut, we obtain the exact identity
\begin{align}
    \operatorname{Disc}\rho_{++}(t) =-\rho_{--}(t),\qquad t>t_*,
    \label{eq:resurgent_relation_IIvi}
\end{align}
where
\begin{align}
    \operatorname{Disc}\rho_{++}(t):=\rho_{++}(t+i0)-\rho_{++}(t-i0),
\end{align}
and $\rho_{--}(t)$ is the Laplace density associated with the saddle point $N_{--}$. The contribution to the transition amplitude from the corresponding Lefschetz thimble $\mathcal{J}_{--}$ is given by
\begin{align}
\begin{split}
        I_{--}(h) &=\int_{\mathcal{J}_{--}}\mathrm{d}u\, \exp\left[\frac{i}{h}f(u)\right]\\
    &=\int_{t_*}^{\infty}\mathrm{d}t\,e^{-t/h}\rho_{--}(t).
\end{split}
\end{align}
Consequently, the difference between the two lateral Borel resummations is given by
\begin{align}\label{eq:stokes_discontinuity_IIvi}
\begin{split}
        I_{++}^{+}(h)-I_{++}^{-}(h)&=\int_{t_*}^{\infty}\mathrm{d}t\,
        e^{-\frac{t}{h}}\operatorname{Disc}\rho_{++}(t)\\
    &=-I_{--}(h).
\end{split}
\end{align}

In the Lefschetz-thimble decomposition, the $N_{++}$ thimble contributes with unit coefficient in both lateral limits, while the intersection number of the $N_{--}$ thimble changes from $n_{--}^{-}=0$ to $n_{--}^{+}=1$. 
Thus,
\begin{align}
    n_{--}^{+}-n_{--}^{-}=1.
\end{align}
The corresponding discontinuity of the transition amplitude therefore vanishes:
\begin{align}
\begin{split}
        G^{+}-G^{-}&=\left(I_{++}^{+}-I_{++}^{-}\right)+
    \left(n_{--}^{+}-n_{--}^{-}\right)I_{--}\\
    &=0.
\end{split}
\end{align}
The additional $N_{--}$ contribution in the $\theta \to0_+$ limit
exactly cancels the difference between the two lateral Borel sums
around $N_{++}$, so the two lateral limits give the same transition amplitude.
The full transition amplitude thus remains continuous across the Stokes line, where its Lefschetz-thimble decomposition jumps.

%%%%%%%%%%%%%%%%%%%%%%%%%%%%%%%%%%%%%%%%%%%%%%%%%%%%%%%%%%%
%%%%%%%%%%%%%%%%%%%%%%%%%%%%%%%%%%%%%%%%%%%%%%%%%%%%%%%%%%%
\section{Stability of tensor and matter perturbations}
\label{section:instability}
%%%%%%%%%%%%%%%%%%%%%%%%%%%%%%%%%%%%%%%%%%%%%%%%%%%%%%%%%%%
%%%%%%%%%%%%%%%%%%%%%%%%%%%%%%%%%%%%%%%%%%%%%%%%%%%%%%%%%%%
In this section, we analyze the perturbative instabilities of the tensor modes of gravity and of the matter-field perturbations. Perturbative fluctuations in Lorentzian quantum cosmology have been extensively discussed, particularly in connection with the stability of no-boundary-type and tunneling-type saddle points \cite{PhysRevLett.119.171301,PhysRevD.97.023509,PhysRevLett.121.081302,PhysRevD.98.103506,PhysRevD.99.066010,PhysRevD.99.043526,PhysRevD.107.043511,PhysRevD.110.023503,z59k-v3l8,PhysRevD.100.063517,PhysRevD.109.043525}.

%%%%%%%%%%%%%%%%%%%%%%%%%%%%%%%%%
\subsection{Gravitational tensor perturbations}
%%%%%%%%%%%%%%%%%%%%%%%%%%%%%%%%%
In four-dimensional pure Einstein gravity with a positive cosmological constant, Feldbrugge, Lehners, and Turok studied tensor perturbations around closed de Sitter saddles with vanishing initial scale factor \cite{PhysRevLett.119.171301,PhysRevD.97.023509}.
They found Gaussian suppression at saddles in the lower half of the complex lapse plane and inverse-Gaussian enhancement at saddles in the upper half.
However, for the positive-real lapse contour, only the saddle in the upper-right quadrant contributes, while the lower-half-plane saddles do not.

Here we ask whether this relation persists when a homogeneous scalar field backreacts on the geometry.
We examine tensor perturbations around the contributing saddles across the parameter regions classified in Sec.~\ref{section:thimble}.
Of particular interest is the contributing saddle $N_{--}$ in Region~(Cosh-M-ii).
The lapse-based criterion classifies it as a no-boundary-type saddle because it lies in the lower half of the lapse plane, while the amplitude-based criterion classifies it as a tunneling-type saddle because its background contribution is exponentially suppressed.
The question is then whether tensor perturbations around this saddle still exhibit the Gaussian suppression found at lower-half-plane saddles in pure gravity.

We focus on a single tensor harmonic mode $h$. 
The quadratic action is given by

\begin{align}
S^{(2)}=\frac{\mathcal{N}}{2N_c}\int_0^1 \mathrm{d}t\,\left[a_c^4\dot h^{\,2}-\ell(\ell+2)N_c^2 h^2\right],
\end{align}
where $\mathcal{N}$ is a positive constant, $\ell$ labels the tensor harmonic mode, and $a_c$ and $N_c$ denote the background classical scale factor and the saddle-point lapse, respectively. 
The corresponding perturbation equation is
\begin{align}\label{equation:tensor_mode_EoM}
\frac{\mathrm{d}}{\mathrm{d}t}\left(a_c^4\dot h\right)+N_c^2\ell(\ell+2)h=0.
\end{align}
Using the equation of motion, the quadratic action can be written entirely as a boundary term,
\begin{align}
S_{\mathrm{on}}^{(2)}=\frac{\mathcal{N}}{2N_c}\left[a_c^4h\dot h\right]_{0}^{1}.
\end{align}

In the following, 
we restrict the analysis to backgrounds satisfying $a_c (t)\neq0$ $(0\leq t\leq 1 )$

and impose the Dirichlet boundary conditions
\begin{align}
  h(0) = 0, \qquad h(1) = h_f \in \mathbb{R}.
\end{align}

The stability of the tensor perturbation is then determined by the sign of $\operatorname{Re}(iS_{\mathrm{on}}^{(2)})$.
Multiplying Eq.~\eqref{equation:tensor_mode_EoM} by the complex conjugate $h^*$ of $h$ and integrating by parts, we obtain
\begin{align}
\left[ a_c^4 h^* \dot h\right]_{0}^{1}=\int_0^1 \mathrm{d}t\,\left[a_c^4 |\dot h|^2-N_c^2\ell(\ell+2)|h|^2\right].
\end{align}
Since the boundary values of $h$ are real, this gives
\begin{align} 
  \operatorname{Re}\!\left(iS_{\mathrm{on}}^{(2)}\right)
  = \frac{\mathcal{N}}{2}\int_0^1 \mathrm{d}t\,
    \left[
      \operatorname{Re}\!\left(\frac{i\,a_c^4(t)}{N_c}\right)
      |\dot h|^2
      + \ell(\ell+2)\operatorname{Im}N_c\,|h|^2
    \right].
\label{eq:tensor_stability_origin}
\end{align}
Therefore, the Gaussian behavior of the perturbation can be read off directly from Eq.~\eqref{eq:tensor_stability_origin} in the following three cases. 
Otherwise, it requires a separate analysis:
\begin{itemize}
    \item[(A)]
    $\operatorname{Re}\!\left(\frac{i\,a_c^4(t)}{N_c}\right) >0$ and $\operatorname{Im}N_c >0$
    imply
    \begin{align}
    \operatorname{Re}\left(iS_{\mathrm{on}}^{(2)}\right)>0,
    \end{align}
    corresponding to an inverse-Gaussian. The tensor perturbation is therefore unstable.
    \item[(B)]
    $\operatorname{Re}\!\left(\frac{i\,a_c^4(t)}{N_c}\right) <0$ and $\operatorname{Im}N_c <0$
    imply
    \begin{align}
    \operatorname{Re}\left(iS_{\mathrm{on}}^{(2)}\right)<0,
    \end{align}
    corresponding to Gaussian suppression. The tensor perturbation is therefore stable.
    \item[(C)]
    $\operatorname{Re}\!\left(\frac{i\,a_c^4(t)}{N_c}\right) =0$ and $\operatorname{Im}N_c =0$
    imply
    \begin{align}
    \operatorname{Re}\left(iS_{\mathrm{on}}^{(2)}\right)=0.
    \end{align}
    In this case the quadratic contribution is of Lorentzian/Fresnel type, and the present criterion does not determine the stability.
\end{itemize}

We now apply these criteria to the contributing saddles found in Sec.~\ref{section:thimble}.
For the purely imaginary lapse saddles, $a_c^4(t)$ is real and positive throughout the interval on the regular backgrounds considered here. Hence,
\begin{align}
    \operatorname{Re}\!\left(\frac{i\,a_c^4(t)}{N_c}\right)
    = \frac{a_c^4(t)}{|N_c|^2}\,\operatorname{Im}N_c \quad (N_c \in i\mathbb{R} ).
\end{align}
Both terms in the integrand of Eq.~\eqref{eq:tensor_stability_origin} thus have the sign of $\operatorname{Im}N_c$.
Therefore the tensor perturbation exhibits inverse-Gaussian enhancement at the positive imaginary saddles and Gaussian suppression at the negative imaginary saddles.
The real lapse saddles fall into class (C) and give an oscillatory contribution whenever the Dirichlet problem has a unique solution.
Only Region (Cosh-G-ii) requires a separate analysis.
There, the contributing saddle $N_{++}$ has both a nonzero real part and a positive imaginary part. 
Appendix~\ref{app:complex_saddle} shows that $\operatorname{Re}\left( \frac{i a_c^4(t)}{N_{++}} \right)>0$ throughout $0<t<1$. 
This saddle therefore also belongs to class~(A) and gives inverse-Gaussian enhancement.
Table~~\ref{tab:saddle_classification} summarizes the results.

\begin{table}[t]
\centering
\begin{tabular}{cll}
\toprule
Class & Region & Behavior \\
\midrule
(A) & (Exp-G-ii) & Inverse Gaussian \\
    & (Cosh-G-ii), (Cosh-G-iii)  \\
\midrule
(B) & (Exp-M-ii) & Gaussian suppression \\
    & (Cosh-M-ii), (Cosh-M-iii) ($N_{--}$) & \\
\midrule
(C) & (Exp-M-i), (Exp-G-i) & Oscillatory \\
    & (Cosh-G-i), (Cosh-M-i) & (away from Dirichlet zero modes)\\
    & (Cosh-M-ii), (Cosh-M-iii) ($N_{++}$) & \\
\bottomrule
\end{tabular}
\caption{Classification of tensor perturbations in each region.
}
\label{tab:saddle_classification}
\end{table}

In summary, 
for the regular backgrounds considered here, tensor perturbations exhibit inverse-Gaussian enhancement at contributing upper-half-plane saddles and Gaussian suppression at contributing lower-half-plane saddles.
For real lapse saddles away from Dirichlet zero modes, the quadratic contribution is oscillatory and the Gaussian criterion is inconclusive.
In Region (Cosh-M-ii), we find that tensor perturbations are Gaussian-suppressed around $N_{--}$, a lower-half-plane saddle whose background contribution is exponentially suppressed.
As shown in Sec.~\ref{section:thimble}, this saddle contributes to the positive-real lapse integral in both lateral limits $\arg\hbar\to0_\pm$.
In pure gravity with vanishing initial scale factor, the lower-half-plane saddles likewise suppress tensor perturbations, but their background weights are exponentially enhanced and they do not contribute to the positive-real lapse contour~\cite{PhysRevD.97.023509,PhysRevLett.119.171301}.
Thus, although the amplitude-based criterion classifies $N_{--}$ as tunneling-type, the Gaussian suppression of its tensor perturbations is consistent with its no-boundary-type classification based on the direction
of Wick rotation~\cite{PhysRevD.96.043505,PhysRevLett.122.201302,PhysRevD.31.1777}.

%%%%%%%%%%%%%%%%%%%%%%%%%%%%%%%%%%%%%%%%%%%%%%%%%%%%%%
\subsection{Matter perturbations}
%%%%%%%%%%%%%%%%%%%%%%%%%%%%%%%%%%%%%%%%%%%%%%%%%%%%%%
In this subsection, we investigate two aspects of matter-field perturbations on a fixed gravitational background.
First, we examine the stability of matter perturbations by analyzing the Gaussian behavior of the semiclassical amplitude.
Second, we determine when the linearized matter equation admits Dirichlet zero modes.\footnote{
Related aspects of the degeneracy of boundary-value problems have been studied in connection with caustics in quantum cosmology \cite{Guralnik2022} and zeros of fluctuation determinants in one-loop analyses of tensor perturbations \cite{Mallik2026IR,Ailiga2026IR}. The relation between zero modes and the bifurcation or coalescence of classical solutions has also been studied in the context of Euclidean instantons \cite{PhysRevD.88.104012,PhysRevD.84.105004}.}
In Sec.~\ref{section:backreaction}, we track these zero modes as we restore matter backreaction and approach the fully coupled theory.

To define the fixed-background approximation, we first introduce a bookkeeping parameter $\lambda$ that controls the backreaction of the matter field on the gravitational background. We write

\begin{align}\label{eq:lambda_action}
\begin{split}
  S_{\lambda} &:= S_{\mathrm{bg}}[a;N] +
\lambda S_{\mathrm{m}}[a,\phi;N]\\&=\kappa\int_0^1\mathrm{d}t\,N\left[-\frac{a^2\dot a^{\,2}}{N^2}+K-\Lambda_{\mathrm{bg}}a^2\right.+\left.\lambda\left(\frac{a^4\dot\phi^{\,2}}{N^2}-a^2\left[U(\phi)-\Lambda_{\mathrm{bg}}\right]\right)\right],
\end{split}
\end{align}
where
\begin{align}
\kappa:=\frac{3V_3}{8\pi G},\quad\Lambda_{\mathrm{bg}}:=\frac{\Lambda}{3}.
\end{align}
The limit $\lambda \rightarrow 0_+$ corresponds to the theory in which the gravitational background is determined independently of the matter field, whereas $\lambda=1$ gives the fully coupled theory. 

Let $N_{\mathrm{bg}}$ denote a saddle point of the lapse integral for $\lambda =0$.
For fixed boundary scale factors $a_i$ and $a_f$, the corresponding background solution is
\begin{align}\label{eq:matter_fixed_background}
a_{\mathrm{bg}}^2(t) = a_i^2 + \left(a_f^2-a_i^2\right)t+\Lambda_{\mathrm{bg}}N_{\mathrm{bg}}^2t(t-1).
\end{align}
Since $(a_{\mathrm{bg}},N_{\mathrm{bg}})$ satisfies the background equations of motion, the on-shell action takes the form\footnote{
Strictly speaking, the on-shell action can be nonanalytic at $\lambda=0$ for special choices of the parameters and boundary data and it can change the order of the remainder. This subtlety does not affect the argument below which uses only the linear term.
}
\begin{align}\label{eq:lambda_onshell_expansion}
S_{\lambda,\mathrm{on}} =S_{\mathrm{bg,on}}[a_{\mathrm{bg}},N_{\mathrm{bg}}]+\lambda S_{\mathrm{m}}[a_{\mathrm{bg}},N_{\mathrm{bg}},\phi] +O(\lambda^2).
\end{align}
Thus, to first order in $\lambda$, the matter field can be analyzed on the fixed gravitational background $(a_{\mathrm{bg}},N_{\mathrm{bg}})$. The modification of the background geometry and of the lapse saddle point due to backreaction will be considered in Sec.~\ref{section:backreaction}.

On this fixed background, the matter action is
\begin{align}\label{eq:fixed_background_matter_action}
S_{\mathrm{m}}[a_{\mathrm{bg}},N_{\mathrm{bg}},\phi]=\kappa\int_0^1 \mathrm{d}t\,N_{\mathrm{bg}}\left[\frac{a_{\mathrm{bg}}^4\dot\phi^{\,2}}{N_{\mathrm{bg}}^2}-a_{\mathrm{bg}}^2\left(U(\phi)-\Lambda_{\mathrm{bg}}\right)\right].
\end{align}
In the Cosh regime, the potential can be written as
\begin{align}
U(\phi)=\mu\cosh\left[2(\phi-\phi_*)\right],
%V(\phi)=\mu\cosh\left[2(\phi-\phi_*)\right],
\end{align}
where $\phi_\ast$ denotes the location of the potential minimum and
\begin{align}
\mu := \sqrt{\alpha^2-\beta^2} .
\end{align}

We expand the scalar field about the constant solution at $\phi_\ast$:
\begin{align}
\phi(t)=\phi_*+\epsilon\chi(t)+O(\epsilon^2),
\end{align}
where $\epsilon$ is a small perturbation parameter. 

The $\mathcal{O}(\epsilon^2 )$ coefficient of the matter action is

\begin{align}\label{eq:matter_quadratic_action}
S_{\mathrm{m}}^{(2)}=\kappa\int_0^1 \mathrm{d}t\,\left[\frac{a_{\mathrm{bg}}^4}{N_{\mathrm{bg}}}\dot\chi^{\,2}-2\mu N_{\mathrm{bg}}a_{\mathrm{bg}}^2\chi^2
\right] ,
\end{align}
and therefore the corresponding perturbation equation for $\chi$ is 
\begin{align}\label{eq:matter_pert_eom}
\frac{\mathrm{d}}{\mathrm{d}t}\left(a_{\mathrm{bg}}^4\dot\chi\right)+2\mu N_{\mathrm{bg}}^2a_{\mathrm{bg}}^2\chi=0.
\end{align}

\subsubsection{Gaussian behavior of matter perturbations}

We first examine the stability of matter perturbations around the background saddle points.
Using the equation of motion \eqref{eq:matter_pert_eom}, the quadratic action can be written entirely as a boundary term,
\begin{align}\label{eq:matter_onshell_action}
S_{\mathrm{m,on}}^{(2)}=\frac{\kappa}{N_{\mathrm{bg}}}\left[a_{\mathrm{bg}}^4\chi\dot\chi\right]_{0}^{1}.
\end{align}
As in the case of tensor perturbations, we restrict the analysis to backgrounds satisfying $a_{\mathrm{bg}}(t)\neq0$ $(0\leq t\leq 1)$ and impose the Dirichlet boundary conditions
\begin{align}
    \chi(0)=0,\qquad \chi(1)=\chi_f\in\mathbb{R}.
\end{align}
The stability of the matter perturbation is then determined by the sign of $\operatorname{Re}(iS_{\mathrm{m,on}}^{(2)})$.
Multiplying Eq.~\eqref{eq:matter_pert_eom} by the complex conjugate $\chi^*$ of $\chi$ and integrating by parts, we obtain
\begin{align}\label{eq:matter_boundary_identity}
\left[a_{\mathrm{bg}}^4\chi^*\dot\chi\right]_{0}^{1}
=\int_0^1 \mathrm{d}t\,\Bigl[ a_{\mathrm{bg}}^4|\dot\chi|^2-2\mu N_{\mathrm{bg}}^2a_{\mathrm{bg}}^2|\chi|^2 \Bigr].
\end{align}
Since the boundary values of $\chi$ are real, this gives
\begin{align}
\operatorname{Re}\!\left(iS_{\mathrm{m,on}}^{(2)}\right)
=\kappa\int_0^1 \mathrm{d}t\,
\left[
    \operatorname{Re}\!\left(\frac{i\,a_{\mathrm{bg}}^4(t)}{N_{\mathrm{bg}}}\right)|\dot\chi|^2
    +2\mu\operatorname{Im}\!\left(N_{\mathrm{bg}}a_{\mathrm{bg}}^2(t)\right)|\chi|^2
\right].
\label{eq:matter_stability_origin}
\end{align}
Therefore, the Gaussian behavior of the matter perturbation can be read off directly from Eq.~\eqref{eq:matter_stability_origin} in the following three cases.
In the remaining cases, a separate analysis is required:
\begin{itemize}
    \item[(A)]
    $\operatorname{Re}\!\left(\frac{i\,a_{\mathrm{bg}}^4(t)}{N_{\mathrm{bg}}}\right)>0$ and $\operatorname{Im}\!\left(N_{\mathrm{bg}}a_{\mathrm{bg}}^2(t)\right)>0$ imply
    \begin{align}
        \operatorname{Re}\left(iS_{\mathrm{m,on}}^{(2)}\right)>0,
    \end{align}
    corresponding to inverse-Gaussian enhancement.
    The matter perturbation is therefore unstable.

    \item[(B)]
    $\operatorname{Re}\!\left(\frac{i\,a_{\mathrm{bg}}^4(t)}{N_{\mathrm{bg}}}\right)<0$ and $\operatorname{Im}\!\left(N_{\mathrm{bg}}a_{\mathrm{bg}}^2(t)\right)<0$ imply
    \begin{align}
        \operatorname{Re}\left(iS_{\mathrm{m,on}}^{(2)}\right)<0,
    \end{align}
    corresponding to Gaussian suppression.
    The matter perturbation is therefore stable.

    \item[(C)]
    $\operatorname{Re}\!\left(\frac{i\,a_{\mathrm{bg}}^4(t)}{N_{\mathrm{bg}}}\right)=0$ and $\operatorname{Im}\!\left(N_{\mathrm{bg}}a_{\mathrm{bg}}^2(t)\right)=0$ imply
    \begin{align}
        \operatorname{Re}\left(iS_{\mathrm{m,on}}^{(2)}\right)=0.
    \end{align}
    In this case, the quadratic contribution is of Lorentzian/Fresnel type, and the present criterion does not determine the stability.
\end{itemize}

For purely imaginary lapse saddles ($N_{\mathrm{bg}}\in i\mathbb{R}$), the background scale factor $a_{\mathrm{bg}}(t)$ is real throughout $0\leq t\leq 1$.
Consequently,
\begin{align}
    \operatorname{Re}\!\left(\frac{i\,a_{\mathrm{bg}}^4(t)}{N_{\mathrm{bg}}}\right)&=\frac{a_{\mathrm{bg}}^4(t)}{|N_{\mathrm{bg}}|^2}\operatorname{Im}N_{\mathrm{bg}},\\
    \operatorname{Im}\!\left(N_{\mathrm{bg}}a_{\mathrm{bg}}^2(t)\right)&=a_{\mathrm{bg}}^2(t)\operatorname{Im}N_{\mathrm{bg}}.
\end{align}
Both terms in the integrand of Eq.~\eqref{eq:matter_stability_origin} thus have the sign of $\operatorname{Im}N_{\mathrm{bg}}$.
Therefore, the matter perturbation exhibits inverse-Gaussian enhancement at the positive imaginary saddles and Gaussian suppression at the negative imaginary saddles.
For real lapse saddles, $a_{\mathrm{bg}}(t)$ is also real, and hence these saddles fall into class~(C).

We apply this classification to the lapse saddles of the background action.
The saddle points are the same as those in
four-dimensional pure gravity \cite{PhysRevD.95.103508, PhysRevD.110.083508}. 
Depending on the boundary data, the saddles that contribute to the positive-real lapse integral lie on the real axis, on the positive imaginary axis, or in the first quadrant. 
Only the last case may require a separate analysis.
Appendix~\ref{app:matter_pertubation} shows  
that all such genuinely complex saddles
%that this saddle
also give rise to inverse-Gaussian enhancement of matter perturbations.
Table~\ref{tab:matter_saddle_classification} summarizes the results.
\begin{table}[t]
\centering
\begin{tabular}{cll}
\toprule
Class & Lapse saddle point & Behavior \\
\midrule
(A) & Purely imaginary ($\operatorname{Im}N_{\mathrm{bg}}>0$)
    & Inverse Gaussian \\
    & Genuinely complex ($\operatorname{Im}N_{\mathrm{bg}}>0$) & \\
(B) & No contributing saddle & -- \\
(C) & Real & Oscillatory\\
& & (away from Dirichlet zero modes)\\
\midrule
%Other case 
Other & Genuinely complex ($\operatorname{Im}N_{\mathrm{bg}}>0$)
    & Inverse Gaussian \\
\bottomrule
\end{tabular}
\caption{Classification of matter perturbations around the  contributing saddle points of the background action. Some genuinely complex saddles belong to class (A), while the remaining ones require a separate analysis.
}
\label{tab:matter_saddle_classification}
\end{table}

In summary, within the fixed-background approximation considered here, matter perturbations exhibit inverse-Gaussian enhancement at contributing upper-half-plane saddles.
The corresponding lower-half-plane saddles give Gaussian suppression but do not contribute to the positive-real lapse integral.
Thus, unlike in the tensor perturbation analysis on the fully coupled backgrounds, no contributing saddle gives Gaussian suppression in the present approximation.
For real lapse saddles, the quadratic contribution is oscillatory 
whenever the Dirichlet problem has a unique solution, and the Gaussian criterion is then inconclusive.
We next determine when a Dirichlet zero mode makes this approximation
singular.

%%%
\subsubsection{Dirichlet zero modes}

We next investigate whether the linearized matter equation \eqref{eq:matter_pert_eom} admits nontrivial solutions satisfying homogeneous Dirichlet boundary conditions. 
We refer to such solutions as Dirichlet zero modes.
When such a mode is present, the matter action is flat through quadratic order along this direction.
The usual Gaussian approximation is therefore singular, and evaluating the contribution of this mode to the semiclassical amplitude requires higher-order terms.
For a real lapse, varying the initial scalar momentum at fixed initial field value then leaves the final field value unchanged to first order.
This focusing of neighboring classical trajectories is called a caustic \cite{Horie2000}.\footnote{
The term ``caustic'' originated in geometrical optics, where it denotes a curve or surface along which neighboring light rays focus. A familiar example is the pattern of bright lines on the bottom of a pool on a sunny day. }
We examine how the existence of such zero modes depends on the location of the background lapse saddle point in the complex plane.

Let $u(t)$ be a nontrivial solution of the linearized equation \eqref{eq:matter_pert_eom} satisfying $u(0)=u(1)=0$, and define
\begin{align}
r(t):=a_{\mathrm{bg}}^2(t)u(t).
\end{align}
Then $r(t)$ satisfies
\begin{align}\label{eq:matter_zero_mode_eom}
\ddot{r}+W_{\mathrm{bg}}(t)r=0,\quad W_{\mathrm{bg}}(t):=\frac{2N_{\mathrm{bg}}^2(\mu-\Lambda_{\mathrm{bg}})}{a_{\mathrm{bg}}^2(t)}.
\end{align}
Since only the trivial solution exists for $\Lambda_{\mathrm{bg}}=\mu$, we assume $\Lambda_{\mathrm{bg}}\neq\mu$ in what follows.
Multiplying this equation by $r^*$ and using the Dirichlet boundary conditions gives
\begin{align}\label{eq:matter_zero_mode_condition}
\int_0^1 \mathrm{d}t\,|\dot r|^2=\int_0^1 \mathrm{d}t\,W_{\mathrm{bg}}(t)|r|^2.
\end{align}

For genuinely complex $N_{\mathrm{bg}}$ with $N_{\mathrm{bg}}^2\notin\mathbb{R}$, one finds
\begin{align}
\operatorname{Im}W_{\mathrm{bg}}(t)=\frac{2(\mu-\Lambda_{\mathrm{bg}})\left[a_i^2+(a_f^2-a_i^2)t\right]\operatorname{Im}N_{\mathrm{bg}}^2}{|a_{\mathrm{bg}}^2(t)|^2}.
\end{align}
Its sign is fixed throughout the interval. Therefore,
\begin{align}
\int_0^1 \mathrm{d}t\,\operatorname{Im}W_{\mathrm{bg}}(t)|r|^2\neq0
\end{align}
for a nontrivial solution, which is incompatible with
Eq.~\eqref{eq:matter_zero_mode_condition}. Hence, no Dirichlet zero mode exists when $N_{\mathrm{bg}}^2\notin\mathbb{R}$. 

We next consider the case for a purely imaginary $N_{\mathrm{bg}}$ with $N_{\mathrm{bg}}^2<0$. 
In this case, note that Eq.~\eqref{eq:matter_fixed_background} gives $a_{\mathrm{bg}}^2(t)>0$ for $0<t<1$.
Multiplying the perturbation equation \eqref{eq:matter_pert_eom} by $u^*$ and integrating by parts, we obtain
\begin{align}
\int_0^1 \mathrm{d}t\,
\Bigl[ a_{\mathrm{bg}}^4|\dot{u}|^2 +2\mu |N_{\mathrm{bg}}|^2 a_{\mathrm{bg}}^2|u|^2 \Bigr] =0.
\end{align}
Since $\mu>0$, the integral is strictly positive for any nontrivial $u$.
Hence no Dirichlet zero mode exists for a purely imaginary $N_{\mathrm{bg}}$.

For real $N_{\mathrm{bg}}$ with $N_{\mathrm{bg}}^2>0$, by contrast, such an exclusion is not possible.
The zero-mode equation takes the form
\begin{align}
-\ddot r=2N_{\mathrm{bg}}^2(\mu-\Lambda_{\mathrm{bg}})\frac{1}{a_{\mathrm{bg}}^2(t)}r.
\end{align}
Since $a_{\mathrm{bg}}^2(t)>0$, this is a regular Sturm--Liouville problem with positive weight $1/a_{\mathrm{bg}}^2(t)$ and eigenvalue parameter $2N_{\mathrm{bg}}^2(\mu-\Lambda_{\mathrm{bg}})$.
Denoting its discrete eigenvalues by $0<\lambda_1<\lambda_2<\cdots$, a Dirichlet zero mode exists precisely at
\begin{align}
\mu_n=\Lambda_{\mathrm{bg}}+\frac{\lambda_n}{2N_{\mathrm{bg}}^2},\quad n=1,2,\ldots.
\end{align}
Thus, for a fixed real lapse saddle, the quadratic contribution is oscillatory away from the discrete values $\mu_n$, at which a Dirichlet zero mode makes the Gaussian approximation singular.

So far, however, the gravitational background and the lapse saddle point have been kept fixed at their $\lambda=0$ values. In the next section, we restore the backreaction encoded by $\lambda$ and examine how the background solution, the lapse saddle point, and the fixed-background zero-mode structure are reorganized.

%%%%%%%%%%%%%%%%%%%%%%%%%%%%%%%%%%%%%%%%%%%%%%%%%%%%%%%%%%%
%%%%%%%%%%%%%%%%%%%%%%%%%%%%%%%%%%%%%%%%%%%%%%%%%%%%%%%%%%%
\section{Role of matter backreaction}
\label{section:backreaction}
%%%%%%%%%%%%%%%%%%%%%%%%%%%%%%%%%%%%%%%%%%%%%%%%%%%%%%%%%%%
%%%%%%%%%%%%%%%%%%%%%%%%%%%%%%%%%%%%%%%%%%%%%%%%%%%%%%%%%%%

In the previous section, we found that matter perturbations on a fixed gravitational background can exhibit Dirichlet zero modes for the real lapse sector.
In this section, we investigate the role of matter backreaction by comparing the probe approximation with the fully coupled theory using the parameter $\lambda$ introduced in Sec.~\ref{section:instability}.
First, we revisit the Dirichlet zero modes found in the fixed-background analysis and examine how they disappear as the full backreaction is restored.
We then investigate to what extent the probe approximation reproduces the matter corrections to the coefficients $A$, $B$, and $C$ of the lapse action.
Finally, we show that neglecting gravitational backreaction leads to additional lapse-dependent terms that are absent in the fully coupled theory.

%%%%%%%%%%%%%%%%%%%%%%%%%%%%%%%%%%%%%%%%%%%%%%%%%%%%%%%%%%%
\subsection{Backreaction on matter perturbations}
\label{sec:backreact_pert}
%%%%%%%%%%%%%%%%%%%%%%%%%%%%%%%%%%%%%%%%%%%%%%%%%%%%%%%%%%%
Gravitational backreaction can qualitatively alter the zero-mode structure \cite{Shaposhnikov2005,PhysRevD.83.104025}.
While previous work has investigated the lifting of symmetry-generated zero modes in Euclidean instantons \cite{Ivo2025}, we focus on Dirichlet zero modes.
Exploiting the exact solvability of the model, we analytically track their disappearance as full matter backreaction is restored and establish their absence in the fully coupled theory under certain nondegeneracy conditions, even for nonconstant scalar-field configurations.

For the constant configuration $\phi=\phi_*$, matter backreaction can be incorporated into an effective cosmological constant,
\begin{align}\label{eq:Lambda_lambda}
\Lambda_\lambda := \Lambda_{\mathrm{bg}} + \lambda \left(\mu-\Lambda_{\mathrm{bg}} \right).
\end{align}
Thus, the backreacted background is obtained from the fixed-background solution by the replacement $\Lambda_{\mathrm{bg}}\rightarrow\Lambda_\lambda$:
\begin{align}\label{eq:a_lambda_background}
a_\lambda^2(t;N_\lambda)= a_i^2 +\left(a_f^2-a_i^2 \right)t+\Lambda_\lambda N_\lambda^2t(t-1).
\end{align}
The lapse $N_\lambda$ is determined simultaneously by $\partial_N S_\lambda[a_\lambda,\phi_*;N]=0$.
Explicitly,
\begin{align}\label{eq:N_lambda}
    N_\lambda^2=\frac{-2\left[K-\frac{\Lambda_\lambda}{2}\left(a_i^2+a_f^2\right)\right]}{\Lambda_\lambda^2}\pm\frac{\sqrt{4\left[K-\frac{\Lambda_\lambda}{2}\left(a_i^2+a_f^2\right)\right]^2-\Lambda_\lambda^2\left(a_f^2-a_i^2\right)^2}}{\Lambda_\lambda^2}.
\end{align}
We first reconsider the Dirichlet zero mode around the constant solution. Let $u(t)$ denote the Dirichlet zero mode and define
\begin{align}
r_\lambda(t) :=a_\lambda^2(t)u(t).
\end{align}
Repeating the fixed-background analysis gives
\begin{align}\label{eq:backreacted_zero_mode}
\ddot r_\lambda + W_\lambda(t)r_\lambda =0, \quad W_\lambda(t) :=\frac{2\left(\mu-\Lambda_\lambda\right) N_\lambda^2}{a_\lambda^2(t)}.
\end{align}
Using Eq.~\eqref{eq:Lambda_lambda},
\begin{align}\label{eq:mu_minus_Lambda_lambda}
\mu-\Lambda_\lambda =(1-\lambda)\left(\mu-\Lambda_{\mathrm{bg}}\right).
\end{align}

At $\lambda=1$, the effective potential $W_\lambda$ vanishes identically, and Eq.~\eqref{eq:backreacted_zero_mode} reduces to $\ddot r_1=0$.
Together with the Dirichlet conditions $r_1(0)=r_1(1)=0$, this admits only the trivial solution. Hence, the Dirichlet zero mode found in the fixed-background approximation is absent in the fully coupled theory.\footnote{
Here is another viewpoint in terms of caustics.
At $\lambda=1$, solving $\ddot r_1=0$ with only the initial condition $u(0)=0$ gives $u(1)=(a_i^2/a_f^2)\dot u(0)$.
For $a_i,a_f>0$, a nonzero perturbation of the initial scalar velocity
therefore changes the final field value to first order, so the caustic
found in the probe approximation is absent.}

To see how the zero mode disappears as $\lambda\rightarrow1$, 
we follow the zero-mode condition along the real-lapse branches with $a_\lambda^2(t)>0$ throughout the interval.
For $0<\lambda<1$, $W_\lambda(t)$ has the sign of $\mu-\Lambda_{\mathrm{bg}}$.
The integrated zero-mode equation then requires $\mu>\Lambda_{\mathrm{bg}}$ for a nontrivial Dirichlet solution. 
We therefore restrict attention to
\begin{align}
    N_\lambda^2>0,\qquad 0<\lambda<1,\qquad \mu>\Lambda_{\mathrm{bg}}.
\end{align}
The two real-lapse branches satisfy
\begin{align}\label{eq:lambda_branches}
    \Lambda_\lambda N_{\lambda,\pm}^2
    =a_i^2+a_f^2 -\frac{2K}{\Lambda_\lambda}\pm2\sqrt{a_i^2a_f^2-\frac{K(a_i^2+a_f^2)}{\Lambda_\lambda}+\frac{K^2}{\Lambda_\lambda^2}}.
\end{align}

%%%%%%%%%%%%%%%%%%%%%%%%%%%%%%%%%%%%%%%%%%%%%%%%%%%
\subsubsection{Disappearance of Dirichlet zero modes as $\lambda\to1$}
\label{sec:disappearance_zero_modes}

We now examine how the Dirichlet zero modes disappear as the full backreaction is restored on the two real-lapse branches.
We assume that neither endpoint is a turning point of the scale factor, so the two branches are distinct.
The detailed derivations are given in Appendix~\ref{app:dirichlet_zero_modes}.

For the minus branch, the minimum of the background scale factor is attained at one of the endpoints.
As shown in Appendix~\ref{app:dirichlet_zero_modes}, the effective potential satisfies
\begin{align}
    0<W_{\lambda,-}(t)<\frac{2(1-\lambda)}{\lambda}\frac{|a_f^2-a_i^2|}{\min\{a_i^2,a_f^2\}}=:M(\lambda),
\end{align}
where the upper bound is independent of $\mu$.
The Poincaré inequality then implies that the existence of a nontrivial Dirichlet zero mode requires
\begin{align}
    \pi^2<M(\lambda).
\end{align}
Since $M(\lambda)\to0$ as $\lambda\to1$, this condition cannot be satisfied for $\lambda$ sufficiently close to one, irrespective of the value of $\mu$.

For the plus branch, by contrast, the background scale factor attains its minimum in the interior of the interval.
On any bounded interval $0\leq\mu\leq L$, the effective potential satisfies
\begin{align}
    \|W_{\lambda,+}\|_\infty\leq C_L(1-\lambda)\to0\qquad(\lambda\to1),
\end{align}
where $C_L$ is a constant independent of $\lambda$.
Therefore, if a Dirichlet zero mode persists as $\lambda\to1$, the corresponding value of $\mu$ must diverge.

As shown in Appendix~\ref{app:dirichlet_zero_modes}, in the simultaneous limit $\lambda\to1$ and $\mu\to\infty$ with $(1-\lambda)\sqrt{\mu}$ held fixed, the effective potential reduces to a delta-function potential.
The resulting zero-mode condition yields the asymptotic behavior
\begin{align}
    \mu_+(\lambda)\sim\frac{K(a_i+a_f)^2}{4\pi^2a_i^2a_f^2(1-\lambda)^2},\qquad\lambda\to1^-.
    \label{eq:zero_mode_runaway}
\end{align}
Thus, the zero-mode parameter diverges as the full backreaction is restored, leaving no Dirichlet zero mode at any finite $\mu$.
This result also holds for $a_i=a_f$, for which only the plus branch admits a nonzero real lapse.

\subsubsection{Absence of Dirichlet zero modes in the fully coupled theory}

We now extend the analysis from the constant solution $\phi=\phi_*$ to general classical solutions of the fully coupled theory.
Before gauge fixing, an infinitesimal time reparametrization that vanishes at both endpoints preserves the Dirichlet data and describes the same classical trajectory.
We ask whether there is also a physical Dirichlet zero mode, that is, a solution of the linearized equations that deforms the trajectory itself while preserving both endpoint configurations to first order.

To test for such a mode, we fix the initial configuration $(a_i^2,\phi_i)$ and assume that $a_i,a_f>0$ and $\frac{\mathrm{d}a^2}{\mathrm{d}t}\neq0$ at both endpoints.
At the initial endpoint, the Hamiltonian constraint then determines the gravitational momentum locally on the chosen branch once the initial scalar momentum $\Pi_i$ is specified.
At the final endpoint, each nearby trajectory has a unique local intersection with $a^2=a_f^2$.
We denote the final scalar value at this intersection by $\phi_f(\Pi_i;a_f^2)$.
A physical Dirichlet zero mode exists if varying $\Pi_i$ leaves $\phi_f$ unchanged to first order.
This is the caustic condition:
\begin{align}
    \left.\frac{\mathrm{d}\phi_f}{\mathrm{d}\Pi_i}\right|_{a_f^2}=0.
\end{align}

We evaluate this endpoint response using the fully coupled on-shell action $S_c(N)$.
Let $N_c\neq0$ be a nondegenerate lapse saddle.
The initial scalar momentum is given by $\Pi_i=-\left.\partial_{\phi_i}S_c\right|_{N=N_c}$.
Since the lapse saddle point $N_c$ depends on $\phi_f$, we must take this dependence into account when computing the total derivative of $\Pi_i$.
Differentiating the saddle-point condition $\left.\partial_N S_c\right|_{N=N_c}=0$ and substituting the resulting $\mathrm{d}N_c/\mathrm{d}\phi_f$ into the total derivative of $\Pi_i$, we obtain
\begin{align}
    \left.\frac{\mathrm{d}\Pi_i}{\mathrm{d}\phi_f}\right|_{a_f^2}
    =\left[-\partial_{\phi_i}\partial_{\phi_f}S_c +\frac{(\partial_{\phi_i}\partial_N S_c )(\partial_N\partial_{\phi_f}S_c )}{\partial_N^2S_c}\right]_{N=N_c}.
\end{align}
Using the explicit form of the on-shell action $S_c (N)$,
we find that the derivative factorizes in terms of the endpoint gravitational velocities:\footnote{
The endpoint gravitational velocities follow from the classical solutions for $x$ and $y$ via $a^2=\sqrt{x^2-y^2}$:
\begin{align*}
    \begin{split}
        \left.\frac{\mathrm{d}a^2}{\mathrm{d}t}\right|_{t=0}&=a_f^2\cosh 2(\phi_f-\phi_i)-a_i^2-\mu N_c^2\cosh 2(\phi_i-\phi_*),\\
        \left.\frac{\mathrm{d}a^2}{\mathrm{d}t}\right|_{t=1}&=a_f^2-a_i^2\cosh 2(\phi_f-\phi_i)+\mu N_c^2\cosh 2(\phi_f-\phi_*).
    \end{split}
\end{align*}
}
\begin{align}\label{eq:dPi_dphif_factorized}
    \left.\frac{\mathrm{d}\Pi_i}{\mathrm{d}\phi_f}\right|_{a_f^2}
    =-\frac{\kappa^2a_i^2a_f^2}{N_c^4\left.\partial_N^2 S_c \right|_{N=N_c}}\left.\frac{\mathrm{d}a^2}{\mathrm{d}t}\right|_{t=0}\left.\frac{\mathrm{d}a^2}{\mathrm{d}t}\right|_{t=1}.
\end{align}
For a nondegenerate lapse saddle point and nonvanishing gravitational velocities at both endpoints, the inverse derivative is therefore well defined and given by
\begin{align}\label{eq:physical_endpoint_derivative_saddle}
    \left.\frac{\mathrm{d}\phi_f}{\mathrm{d}\Pi_i}\right|_{a_f^2}
    =-\frac{N_c^4\left.\partial_N^2 S_c \right|_{N=N_c}}{\kappa^2a_i^2a_f^2\left.\dfrac{\mathrm{d}a^2}{\mathrm{d}t}\right|_{t=0}\left.\dfrac{\mathrm{d}a^2}{\mathrm{d}t}\right|_{t=1}}\neq0.
\end{align}
Thus, no physical Dirichlet zero mode exists in the fully coupled theory provided that the lapse saddle point is nondegenerate and the gravitational velocities at both endpoints are nonzero.

\subsection{Leading matter corrections to the lapse action}\label{sec:leading_matter_corrections}

So far, we have focused on how matter backreaction modifies the fluctuation structure.
We now examine its effect on the lapse action.
As shown in Sec.~\ref{section:set_up}, the fully coupled on-shell action has the simple lapse dependence
\begin{align}
    S_c=\kappa\left(AN^3+BN+\frac{C}{N}\right).
\end{align}
We first examine how much of this structure can be reconstructed when the matter field is treated as a probe on a fixed gravitational background.
Here, in contrast to Sec.~\ref{section:instability}, we do not fix the lapse to its background value.
The detailed calculations are given in Appendix~\ref{app:leading_matter_corrections}.

\subsubsection*{\underline{Matter corrections to the $N^3$ and $N$ terms}}

We first consider the constant matter solution $\phi=\phi_*$, for which $U(\phi_*)=\mu$.
For a background cosmological constant $\Lambda_{\mathrm{bg}}$, the gravitational action evaluated on the classical scale factor is
\begin{align}\label{eq:background_lapse_action}
    S_{\mathrm{bg,on}}(N;\Lambda_{\mathrm{bg}})=\kappa\left[\frac{\Lambda_{\mathrm{bg}}^2}{12}N^3+\left(K-\frac{\Lambda_{\mathrm{bg}}}{2}(a_i^2+a_f^2)\right)N-\frac{(a_f^2-a_i^2)^2}{4N}\right].
\end{align}
The corresponding on-shell matter action evaluated on the fixed background is
\begin{align}\label{eq:probe_constant_field}
    S_{\mathrm{m,on}}[a_{\mathrm{bg}},\phi_*,N]=-\kappa(\mu-\Lambda_{\mathrm{bg}})\left[\frac{a_i^2+a_f^2}{2}N-\frac{\Lambda_{\mathrm{bg}}}{6}N^3\right].
\end{align}
As in Sec.~\ref{sec:backreact_pert}, the backreacted result for the constant solution is obtained by replacing the background cosmological constant with $\Lambda_\lambda=\Lambda_{\mathrm{bg}}+\lambda(\mu-\Lambda_{\mathrm{bg}})$.
The exact on-shell action at fixed lapse is therefore
\begin{align}
    S_{\mathrm{exact}}(N;\lambda)=S_{\mathrm{bg,on}}(N;\Lambda_\lambda).
\end{align}
The difference between the exact and probe results is then
\begin{align}\label{eq:missing_N3_response}
    \begin{split}
        S_{\mathrm{exact}}(N;\lambda)&-\Bigl(S_{\mathrm{bg,on}}(N;\Lambda_{\mathrm{bg}})+\lambda S_{\mathrm{m,on}}[a_{\mathrm{bg}},\phi_*,N]\Bigr)\\
        &=\kappa\frac{\lambda^2(\mu-\Lambda_{\mathrm{bg}})^2}{12}N^3.
    \end{split}
\end{align}
Thus, for the constant matter solution, the probe approximation exactly reproduces the matter correction to the coefficient of $N$, whereas it reproduces the correction to the coefficient of $N^3$ only to first order in $\lambda$.
The remaining contribution at order $\lambda^2$ originates from the gravitational response to the matter field.

\subsubsection*{\underline{Matter correction to the $1/N$ term}}

As shown in Sec.~\ref{section:thimble}, the sign of the coefficient $C$ plays a crucial role in the Lefschetz-thimble structure.
In particular, the matter-dominated regime ($C>0$) allows an exponentially suppressed contribution from a lower-half-plane saddle point.

To examine the matter correction to this coefficient for generic matter boundary values, we consider the small-lapse limit $N\to0$, in which the kinetic terms dominate the action.
Solving the leading matter equation of motion on the fixed background gives
\begin{align}\label{eq:probe_C_reconstruction}
    S_{\mathrm{m,on}}=\kappa\frac{a_i^2a_f^2(\phi_f-\phi_i)^2}{N}+O(N).
\end{align}
As shown in Appendix~\ref{app:leading_matter_corrections}, the exact coefficient of $1/N$ is then obtained as
\begin{align}\label{eq:full_C_coefficient}
    C_\lambda=-\frac{(a_f^2-a_i^2)^2}{4}+a_i^2a_f^2\sinh^2\left[\sqrt{\lambda}(\phi_f-\phi_i)\right].
\end{align}
Subtracting the background contribution $C_{\mathrm{bg}}=-(a_f^2-a_i^2)^2/4$ and expanding in powers of $\lambda$, we obtain
\begin{align}
    C_\lambda-C_{\mathrm{bg}}=a_i^2a_f^2\left[\lambda(\phi_f-\phi_i)^2+\frac{\lambda^2}{3}(\phi_f-\phi_i)^4+O(\lambda^3)\right].
\end{align}
The probe approximation thus reproduces the leading matter correction to $C$, the coefficient of $1/N$.
At $\lambda=1$, however, the probe estimate $C_{\mathrm{probe}}=C_{\mathrm{bg}}+a_i^2a_f^2(\phi_f-\phi_i)^2$ can give the wrong sign for $C$ at the same boundary data. 
Using $(a_f^2-a_i^2)/(2a_i a_f)=\sinh\!\left[\ln(a_f/a_i)\right]$, we find that, for $a_i,a_f>0$, $C_{\mathrm{probe}}<0<C_{\lambda=1}$ precisely when
\begin{align}
    \left|\ln\frac{a_f}{a_i}\right|
    < |\phi_f-\phi_i|
    < \frac{\left| a_f^2-a_i^2 \right|}{2a_i a_f}.
\end{align}
For the cosh potential, a common shift of $\phi_i$ and $\phi_f$ leaves
both coefficients unchanged and can lower $B$ below $-2\sqrt{A C_{\lambda=1}}$.
The resulting boundary data lie in Region (Cosh-M-ii), where the lower-half-plane saddle $N_{--}$ contributes with an exponentially suppressed weight.

We therefore find that the probe approximation reproduces the leading matter corrections to the coefficients $A$, $B$, and $C$ in the cases considered above.
Nevertheless, this does not imply that the full lapse dependence is reproduced. In what follows, we show that once deviations from the constant matter configuration are included, the probe action generically generates additional lapse-dependent terms.

\subsection{Lapse dependence in the probe approximation}
\label{sec:recovery_lapse_dependence}

To isolate the backreaction generated by fluctuations of the matter field, we now set $\Lambda_{\mathrm{bg}}=\mu$.
In this way, the contribution from the constant configuration $\phi=\phi_*$ is already absorbed into the background, allowing us to focus on the response induced by deviations from $\phi_*$.
We take the boundary values
\begin{align}
    \phi_i=\phi_*+\epsilon u_i,\qquad \phi_f=\phi_*+\epsilon u_f,
\end{align}
and expand the matter field as
\begin{align}\label{eq:matter_epsilon_expansion}
    \phi-\phi_*=\epsilon\chi_1+\epsilon^3\chi_3+\cdots,
\end{align}
where $\chi_1(0)=u_i$, $\chi_1(1)=u_f$, and $\chi_3(0)=\chi_3(1)=0$.
The corresponding on-shell actions are expanded as
\begin{align}
    \begin{split}
        S_{\mathrm{m,on}}&=\epsilon^2S_{\mathrm{m,on}}^{(2)}+\epsilon^4S_{\mathrm{m,on}}^{(4)}+O(\epsilon^6),\\
        S_\lambda(\epsilon)&=S_\lambda^{(0)}+\epsilon^2S_\lambda^{(2)}+\epsilon^4S_\lambda^{(4)}+O(\epsilon^6).
    \end{split}
\end{align}
The detailed calculations are given in Appendix~\ref{app:recovery_lapse_dependence}.

\subsubsection*{\underline{Agreement at quadratic order}}

Since $\Lambda_{\mathrm{bg}}=\mu$, the background scale factor is given by
\begin{align}
    a_{\mathrm{bg}}^2(t)=a_i^2+(a_f^2-a_i^2)t+\mu N^2t(t-1).
\end{align}
We restrict to lapse values for which $a_{\mathrm{bg}}^2(t)\neq0$ throughout the interval, a condition that holds near $N=0$ for $a_i,a_f>0$.
At $O(\epsilon)$, the matter equation reduces to $\frac{\mathrm{d}^2(a_{\mathrm{bg}}^2\chi_1)}{\mathrm{d}t^2}=0$, and the solution satisfying the Dirichlet boundary conditions is
\begin{align}\label{eq:linear_matter_solution}
    a_{\mathrm{bg}}^2(t)\chi_1(t)=(1-t)a_i^2u_i+ta_f^2u_f.
\end{align}
Using the equation of motion for $\chi_1$ and the solution~\eqref{eq:linear_matter_solution}, the quadratic probe contribution can be evaluated as
\begin{align}\label{eq:probe_second_order}
    \begin{split}
        S_{\mathrm{m,on}}^{(2)}&=\kappa\int_0^1\mathrm{d}t\left[\frac{a_{\mathrm{bg}}^4\dot\chi_1^{\,2}}{N}-2\mu Na_{\mathrm{bg}}^2\chi_1^2\right]\\
        &=\kappa\left[\frac{a_i^2a_f^2(u_f-u_i)^2}{N}-\mu N(a_i^2u_i^2+a_f^2u_f^2)\right].
    \end{split}
\end{align}
Expanding the exact on-shell action at $\lambda=1$ yields precisely the same result:
\begin{align}
    S_{\lambda=1}^{(2)}=S_{\mathrm{m,on}}^{(2)}.
\end{align}
Thus, the probe approximation reproduces the full result through $O(\epsilon^2)$.

This agreement follows from the order at which the gravitational response first contributes to the on-shell action.
The energy-momentum tensor generated by the matter fluctuation starts at $O(\lambda\epsilon^2)$, so that the gravitational response is $\delta a^2=O(\lambda\epsilon^2)$.
Since the background satisfies its equation of motion, the term linear in $\delta a^2$ in the background action vanishes under the Dirichlet boundary conditions.
Consequently, the first contribution from the gravitational response to the on-shell action appears at $O(\lambda^2\epsilon^4)$.

\subsubsection*{\underline{Breakdown of the probe approximation at quartic order}}

At quartic order, using the equation of motion for $\chi_1$ and the boundary conditions $\chi_3(0)=\chi_3(1)=0$, the probe contribution reduces to
\begin{align}\label{eq:probe_fourth_order}
    \begin{split}
        S_{\mathrm{m,on}}^{(4)}
        &=-\kappa\frac{2\mu N}{3}\int_0^1\mathrm{d}t\,\frac{\left[a_{\mathrm{bg}}^2(t)\chi_1(t)\right]^4}{a_{\mathrm{bg}}^6(t)}.
    \end{split}
\end{align}
While the numerator of the integrand is independent of $N$ by Eq.~\eqref{eq:linear_matter_solution}, the denominator depends on $N^2$ through the background scale factor.
Consequently, the expansion of the probe contribution in powers of $N$ generally contains terms proportional to $N^3,N^5,\ldots$ in addition to the term proportional to $N$.

In contrast, the fourth-order expansion of the exact on-shell action at $\lambda=1$ contains only the $N$ and $1/N$ terms:
\begin{align}\label{eq:full_fourth_order}
    S_{\lambda=1}^{(4)}=\kappa\left[-\frac{\mu N}{3}(a_i^2u_i^4+a_f^2u_f^4)+\frac{a_i^2a_f^2(u_f-u_i)^4}{3N}\right].
\end{align}
Thus, at $O(\epsilon^4)$, the probe approximation no longer reproduces the exact lapse dependence.
As shown in Appendix~\ref{app:recovery_lapse_dependence}, gravitational backreaction precisely cancels these additional lapse-dependent terms, thereby restoring the exact lapse dependence of the fully coupled theory.
Matter backreaction is therefore essential not only for reproducing the coefficients of the lapse action, but also for preserving its functional form.

%%%%%%%%%%%%%%%%%%%%%%%%%%%%%%%%%%%%%%%%%%%%%%%%%%%%%%%%%%%
%%%%%%%%%%%%%%%%%%%%%%%%%%%%%%%%%%%%%%%%%%%%%%%%%%%%%%%%%%%
\section{Conclusion and Discussion}
\label{section:conclusions}
%%%%%%%%%%%%%%%%%%%%%%%%%%%%%%%%%%%%%%%%%%%%%%%%%%%%%%%%%%%
%%%%%%%%%%%%%%%%%%%%%%%%%%%%%%%%%%%%%%%%%%%%%%%%%%%%%%%%%%%

In this paper, we studied Lorentzian quantum cosmology 
in an exactly solvable minisuperspace model of four-dimensional Einstein gravity coupled to a homogeneous scalar field. 
By imposing generic Dirichlet boundary conditions at both the initial and final boundaries, we systematically classified the Lefschetz-thimble structure of the resulting transition amplitudes.
For the exponential potential, the lapse integral takes the same form
as in JT quantum cosmology~\cite{vrcy-y61l}.
For the cosh potential, we explored a wider range of boundary data than
in the study of homogeneous inflationary transitions by Bramberger,
Di Tucci, and Lehners~\cite{Bramberger:2019zks}.
In the geometry-dominated regions of the cosh model, we reproduced the saddle structure of four-dimensional pure gravity~\cite{PhysRevD.95.103508,PhysRevD.110.083508}.
Both potentials also admit a matter-dominated regime absent in pure gravity, $C>0$, when the scalar-field displacement satisfies $|\phi_f-\phi_i|>|\ln(a_f/a_i)|$.

In this matter-dominated regime, a saddle on the negative imaginary lapse axis can contribute with an exponentially suppressed semiclassical weight for either potential.
An example of such a contribution was previously found in Ref.~\cite{Bramberger:2019zks}.
Such saddle points are of no-boundary type according to the lapse-based criterion but of tunneling type according to the amplitude-based criterion.
Since these saddles are purely imaginary, their leading semiclassical contributions have no oscillatory WKB phase, and hence their outgoing or incoming character cannot be determined within the corresponding parameter regions.
For the backgrounds considered here, tensor perturbations exhibit Gaussian suppression around contributing lower-half-plane saddles and inverse-Gaussian enhancement around contributing upper-half-plane saddles.
Thus, in contrast to creation from nothing in four-dimensional pure gravity \cite{PhysRevLett.119.171301,PhysRevD.97.023509} and in analogy with JT quantum cosmology \cite{vrcy-y61l}, an exponentially suppressed background contribution can coexist with perturbative suppression.
The tensor perturbations around the lower-half-plane saddle in the present model thus support the no-boundary-type classification inferred from its direction of Wick rotation.

In Region (Cosh-M-iii), only the real saddle $N_{++}$ contributes in the limit $\arg{\hbar}\to0_-$, whereas the saddle $N_{--}$ on the negative imaginary lapse axis also contributes in the limit $\arg{\hbar}\to0_+$.
Using resurgence theory, we showed that this additional contribution exactly cancels the difference between the two lateral Borel sums of the semiclassical expansion around $N_{++}$.
The full transition amplitude therefore remains continuous across the Stokes line even though the set of contributing saddles changes.

To clarify the role of matter backreaction, we introduced a parameter $\lambda$ interpolating between the probe approximation ($\lambda\to0_+$) and the fully coupled theory ($\lambda=1$).
While the linearized scalar equation around the potential minimum can admit Dirichlet zero modes in the probe approximation, these modes disappear at finite parameter values as the full backreaction is restored.
On the minus branch of the real-lapse solutions, Dirichlet zero modes are excluded for all $\mu$ once $\lambda$ is sufficiently close to one.
On the plus branch, the zero-mode condition can persist as $\lambda\to1$ only if $\mu\to\infty$.
More generally, we showed that physical Dirichlet zero modes are absent in the fully coupled theory provided that $a_i,a_f>0$, the lapse saddle is nonzero and nondegenerate, and $\frac{\mathrm{d}a^2}{\mathrm{d}t}$ is nonzero at both endpoints.

We also examined how accurately the probe approximation reproduces the on-shell lapse action.
For the constant scalar solution, the probe approximation reproduces the leading matter corrections to $A$ and $B$.
It also reproduces the leading correction to $C$ for general scalar boundary data.
For a finite scalar-field displacement, however, it underestimates $C$ and can even give the wrong sign.
In such cases, the probe approximation classifies the boundary data as geometry-dominated ($C<0$), while the fully coupled theory classifies the same data as matter-dominated ($C>0$).
Matter backreaction thus enlarges the range of matter-dominated boundary data.
For the cosh potential, some of the newly included data lie in Region
(Cosh-M-ii), where the lower-half-plane saddle $N_{--}$ contributes
with an exponentially suppressed semiclassical weight.
With $\Lambda_{\mathrm{bg}}=U(\phi_*)$, the probe and fully coupled on-shell actions agree through quadratic order in the boundary displacements $\phi_i-\phi_*$ and $\phi_f-\phi_*$, both of order $\epsilon$.
At $O(\epsilon^4)$, the gravitational response cancels the extra powers of $N$ in the small-$N$ expansion of the probe action and supplies the missing $1/N$ term, restoring the exact lapse dependence.
Matter backreaction can thus change the sign of $C$, which distinguishes the geometry-dominated and matter-dominated regimes, and is essential for recovering the exact functional form of the lapse action.

An important open question concerns the physical interpretation of complex saddle points. 
Our results show that the semiclassical weight of a complex saddle point does not necessarily determine its perturbative stability, whereas the location of the lapse saddle point is closely related to the Gaussian behavior of tensor perturbations in the model studied here.
Understanding the physical origin of these relations will be important for clarifying the physical interpretation of complex saddle points in Lorentzian quantum cosmology.

It would also be interesting to examine whether these relations persist beyond the present exactly soluble homogeneous minisuperspace model. In particular, extending the analysis to more general scalar potentials and boundary conditions, as well as to inhomogeneous matter fluctuations including their gravitational backreaction, would clarify whether the lapse structure, perturbative stability, and associated Picard--Lefschetz properties found here survive in more general settings.

%%%%%%%%%%%%%%%%%%%%%%%
%%%%%%%%%%%%%%%%%%%%%%%
\section*{Acknowledgement}
%%%%%%%%%%%%%%%%%%%%%%%
%%%%%%%%%%%%%%%%%%%%%%%
We would like to thank Katsuki Aoki, Katsumi Itoh, Masashi Kawahira, Tomotaka Kuroda, Hiroki Matsui, Takeshi Morita, Jun-ichi Sakamoto and Ryosuke Suda for fruitful discussions.
The work of M. H. is supported by JST CREST Grant Number JPMJCR24I3, JSPS KAKENHI Grant Number JP22H01222 and the Royal Society grants ICA/R2/242058 and IEC/R3/243103.
The work of K. Y. was supported in part by JSPS KAKENHI Grant No. JP22H05115, 25K07313, the Asahipen Hikari Foundation and the Daiwa Anglo-Japanese Foundation.
%%%%%%%%%%%%%%%%%%%%%%%%%%%%%%%%%%%%%%%%%%%%%%%%%%%%%%%%%%%%%%%%%%%%%%%%%%%%%%%%%%%%%%%%%%%%%%%%%%%%%%%%%%%%%%%%%%%%%%%%%%%%%%%%%%%%%%%%%%%%%%%%%%%%%%%%%%%%%%%%%%%%%%%%%%%%%%%%%%%%%%%%%%%%%%%%%%%%%%%%%%%%%%%%%%%%%%%%%%%%%%%%%%%%%%%%%%%%%%%%%%%%%%%%%%%%%%%%%%%%%
\appendix
%%%%%%%%%%%%%%%%%%%%%%%%%%%%%%%%%%%%%%%%%%%%%%%%%%%%%%%%%%%
\section{Parameter regions in minisuperspace}
\label{app:parameter_regions}
%%%%%%%%%%%%%%%%%%%%%%%%%%%%%%%%%%%%%%%%%%%%%%%%%%%%%%%%%%%

In this appendix, we illustrate how the parameter regions classified in Section~\ref{section:thimble} are realized in minisuperspace and how they are related to the classical evolution of the universe.
For convenience, we summarize the defining conditions, the types of lapse saddle points, and the physical interpretations of the parameter regions in Table~\ref{tab:parameter_regions}.
We first visualize these regions by fixing the initial boundary data $(a_i,\phi_i)$ and varying the final boundary data $(a_f,\phi_f)$.
We then consider representative real Lorentzian classical trajectories to illustrate how the corresponding parameter region changes as the universe evolves along a given classical solution.
We also examine the distinction between outgoing and incoming waves for matter-dominated boundary separations.
Finally, we briefly comment on the relation between these parameter regions and inflation.

%%%%%%%%%%%%%%%%%%%%%%%%%%%%%%%%%%%%%%%%%%%%%%%%%%%%%%%%%%%
\begin{table}[tp]
  \centering
  \small
  \setlength{\tabcolsep}{5pt}
  \renewcommand{\arraystretch}{1.25}
  \begin{tabular}{@{}llll@{}}
    \toprule
    Region & Conditions & Lapse saddles & Physical interpretation \\
    \midrule
    (Exp-G-i)   & $C<0,\ B<0$ & Real & Classically allowed \\
    (Exp-G-ii)  & $C<0,\ B>0$ & Purely imaginary & Classically forbidden \\
    (Exp-M-i)   & $C>0,\ B>0$ & Real & Classically allowed \\
    (Exp-M-ii)  & $C>0,\ B<0$ & Purely imaginary & Classically forbidden \\
    \midrule
    (Cosh-G-i)   & $C<0,\ D>0,\ B<0$ & Real & Lorentzian--Lorentzian \\
    (Cosh-G-ii)  & $C<0,\ D<0$ & Genuinely complex & Euclidean--Lorentzian \\
    (Cosh-G-iii) & $C<0,\ D>0,\ B>0$ & Purely imaginary & Euclidean--Euclidean \\
    (Cosh-M-i)   & $C>0,\ B>-2\sqrt{AC}$ & Real and imaginary & Curvature-dominated \\
    (Cosh-M-ii)  & $C>0,\ B<-2\sqrt{AC}$ & Real and imaginary & Potential-dominated \\
    (Cosh-M-iii) & $C>0,\ B=-2\sqrt{AC}$ & Real and imaginary & Balanced \\
    \bottomrule
  \end{tabular}
  \caption{
  Summary of the parameter regions classified in Section~\ref{section:thimble}, where $D:=B^2+12AC$.
  The labels G and M denote geometry-dominated and matter-dominated boundary separations, respectively.
  The physical interpretations of Regions (Cosh-G-i)--(Cosh-G-iii) refer to the case in which the scalar field is held at its potential minimum.
  The interpretations of Regions (Cosh-M-i)--(Cosh-M-iii) refer to the competition between the spatial curvature and effective potential terms integrated along the trajectory in the extended $(x,y)$ minisuperspace at the real lapse saddle $N_{++}$.}
  \label{tab:parameter_regions}
\end{table}
%%%%%%%%%%%%%%%%%%%%%%%%%%%%%%%%%%%%%%%%%%%%%%%%%%%%%%%%%%%

\subsection{Classification in terms of boundary data}
In this subsection, we illustrate how the parameter regions classified in Section~\ref{section:thimble} are realized in terms of the boundary data of the scale factor and the scalar field.
A related classification of saddle points in the $(x,y)$ variables was studied in Ref.~\cite{PhysRevD.43.2572}.
Here we fix the initial boundary data $(a_i,\phi_i)$ and vary the final boundary data $(a_f,\phi_f)$.
For $a_i,a_f>0$, it is convenient to introduce the variables
\begin{align}
  u:=\ln\frac{a_f}{a_i},\qquad
  v:=\phi_f-\phi_i.
  \label{eq:boundary_separation_uv}
\end{align}
The parameter $C$ in \eqref{eq:parameter} can then be written as
\begin{align}
  C=a_i^4 e^{2u}\left(\sinh^2 v-\sinh^2 u\right).
\end{align}
Thus, the boundaries between the geometry-dominated and matter-dominated regions are given by $C=0$, or equivalently $v=\pm u$, independently of the scalar potential and the initial boundary data.
On these boundaries, the magnitudes of the logarithmic change in the scale factor and the displacement of the scalar field are equal.
The geometry-dominated regions lie in $|u|>|v|$, while the matter-dominated regions lie in $|u|<|v|$.
The right (left) half of the $(u,v)$ plane corresponds to a final scale factor larger (smaller) than the initial one.

Another physically relevant condition is $a^2U(\phi)=K$, which represents a local balance between the spatial curvature and effective potential terms.
To clarify its physical meaning, we recall the Hamiltonian constraint following from \eqref{equation:action_origin}:
\begin{align}
  \left(\frac{a\dot a}{N}\right)^2
  -\left(\frac{a^2\dot\phi}{N}\right)^2
  =a^2U(\phi)-K.
  \label{eq:boundary_regions_constraint}
\end{align}
The condition $a^2U(\phi)=K$ corresponds to a balance between the kinetic terms of the scale factor and the scalar field.
For $a^2U(\phi)<K$, a nonzero scalar-field velocity is necessary for a real Lorentzian solution.
When the scalar field is held at a potential minimum, the condition $a^2U(\phi)=K$ reduces to the classical turning-point condition of pure gravity.
In this sense, it generalizes the pure-gravity turning-point condition to the minisuperspace including the scalar field, although it does not in general represent a turning point of the scale factor.

\subsubsection*{\underline{Exponential scalar potential ($A=0$)}}

%%%%%%%%%%%%%%%%%%%%%%%%%%%%%%%%%%%%%%%%%%%%%%%%%%%%%%%%%%%
\begin{figure}[tp]
  \centering
  \includegraphics[keepaspectratio,width=\linewidth]{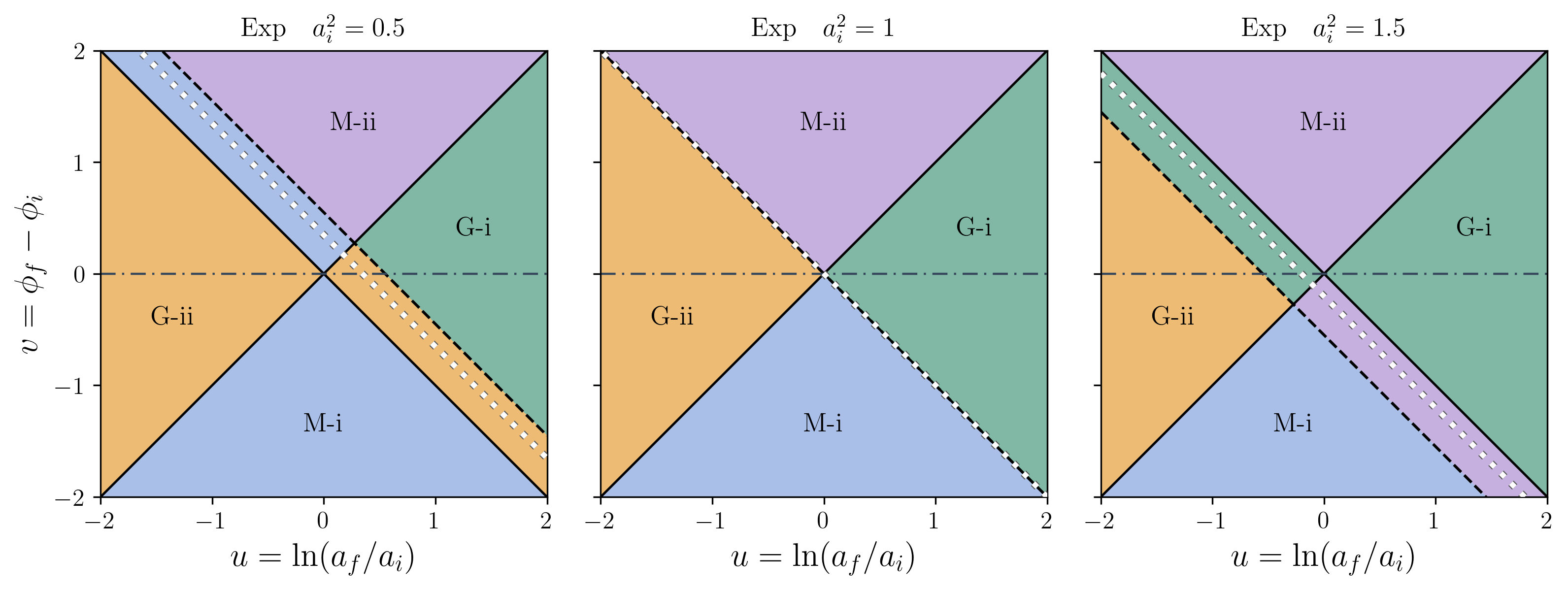}
  \caption{
  Parameter regions in the $(u,v)$ plane for the exponential scalar potential with $K=\alpha=\beta=1$ and $\phi_i=0$.
  The initial scale factor is chosen as $a_i^2=0.5$, $1$, and $1.5$ from left to right.
  The black solid and black dashed lines represent $C=0$ and $B=0$, respectively, while the white dotted line represents $a_f^2U(\phi_f)=K$.
  The dash-dotted horizontal line corresponds to $\phi_f=\phi_i$.
  }
  \label{figure:parameter_regions_exp}
\end{figure}
%%%%%%%%%%%%%%%%%%%%%%%%%%%%%%%%%%%%%%%%%%%%%%%%%%%%%%%%%%%

Fig.~\ref{figure:parameter_regions_exp} illustrates the parameter regions for the exponential scalar potential $U(\phi)=\alpha e^{2\phi}$.
In terms of $(u,v)$, the parameter $B$ is given by
\begin{align}
  B=K-\frac{\alpha a_i^2 e^{2\phi_i}}{2}\left(1+e^{2(u+v)}\right).
\end{align}
The condition $B=0$ represents a balance between the spatial curvature term and the average of the effective potential term $a^2U(\phi)$ at the two boundaries.

As discussed in Section~\ref{section:thimble}, the lapse saddle points $N_c=\pm\sqrt{C/B}$ are real when $B$ and $C$ have the same sign and purely imaginary when they have opposite signs.
Thus, the lines $B=0$ and $C=0$ separate the classically allowed and forbidden regions.

When $a_i^2U(\phi_i)<2K$, the boundary $B=0$ is a straight line parallel to $v=-u$.
For $a_i^2U(\phi_i)\geq 2K$, $B$ is negative for all finite $u$ and $v$.
For the initial data satisfying $a_i^2U(\phi_i)=K$, this line coincides with both $v=-u$ and the white dotted line, as shown in the middle panel.
Changing the initial scale factor shifts the $B=0$ line, when it exists, relative to the $C=0$ lines and thus changes the portions of the geometry-dominated (G) and matter-dominated (M) regions that admit a real lapse saddle point.

\subsubsection*{\underline{$\cosh$ scalar potential ($A\neq0$)}}

%%%%%%%%%%%%%%%%%%%%%%%%%%%%%%%%%%%%%%%%%%%%%%%%%%%%%%%%%%%
\begin{figure}[tp]
  \centering
  \includegraphics[keepaspectratio,width=\linewidth]{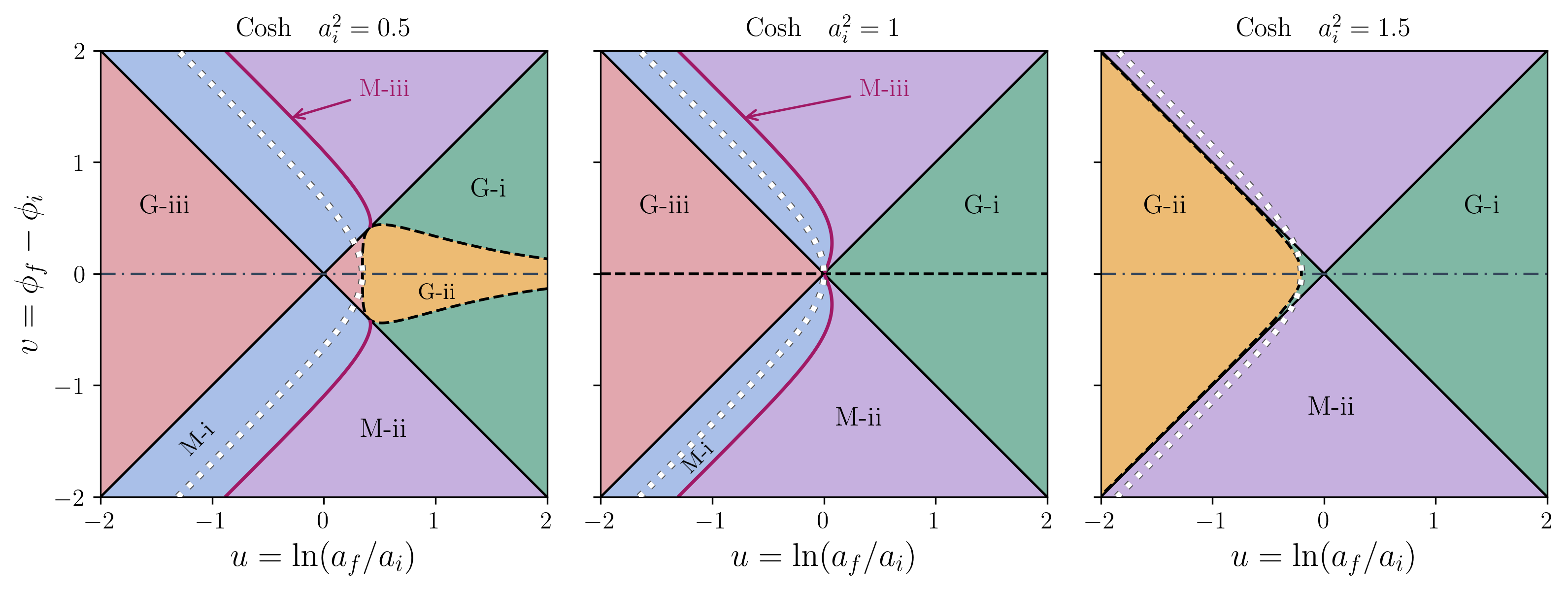}
  \caption{
  A plot similar to Fig.~\ref{figure:parameter_regions_exp} for the $\cosh$ scalar potential with $K=\alpha=1$ and $\beta=\phi_i=0$.
  The black dashed curves now represent $D:=B^2+12AC=0$.
  The magenta solid curves represent Region (Cosh-M-iii), given by $C>0$ and $B=-2\sqrt{AC}$.
  The horizontal line $v=0$ coincides with $D=0$ in the middle panel.
  The other lines have the same meanings as in Fig.~\ref{figure:parameter_regions_exp}.
  }
  \label{figure:parameter_regions_cosh}
\end{figure}
%%%%%%%%%%%%%%%%%%%%%%%%%%%%%%%%%%%%%%%%%%%%%%%%%%%%%%%%%%%

Fig.~\ref{figure:parameter_regions_cosh} illustrates the corresponding regions for the $\cosh$ scalar potential $U(\phi)=\alpha\cosh(2\phi)$.
Since the initial scalar field is chosen at the potential minimum, the parameter regions are symmetric under $v\to-v$.
In this case, the discriminant $D:=B^2+12AC$ can be expressed as
\begin{align}
  D={}&(\alpha a_i^2-K)(a_f^2U(\phi_f)-K)
       +\frac{\alpha^2a_f^4}{4}\sinh^2(2\phi_f).
\end{align}
In particular, on the horizontal axis $v=0$, the scalar field remains at its potential minimum along the classical solution within the physical domain, and the classification reduces to that of pure gravity, with
\begin{align}
  D=(\alpha a_i^2-K)(\alpha a_f^2-K).
\end{align}
The three panels correspond to initial scale factors below, at, and above the pure-gravity turning point $a_i^2=K/\alpha$, respectively.
The intersection of the white dotted curve with the horizontal axis corresponds to the pure-gravity turning point $a_f^2=K/\alpha$.
For $a_i^2=K/\alpha$, the discriminant is nonnegative throughout the plane, so Region (Cosh-G-ii) is absent and $D=0$ along $v=0$.

Away from the horizontal axis, the matter-dominated regions become accessible for $|v|>|u|$.
The magenta curves distinguish Regions (Cosh-M-i) and (Cosh-M-ii), where the spatial curvature and effective potential terms dominate, respectively, when integrated along the trajectory at the real lapse saddle $N_{++}$.
%the real classical trajectory.
Both Region (Cosh-M-i) and its boundary with Region (Cosh-M-ii) are absent in the right panel.

Finally, in the limit $a_i\to0$ at fixed $a_f>0$ and finite scalar boundary values, one has $u\to+\infty$ while $v$ remains finite.
The transition therefore lies in the geometry-dominated region, consistently with $C\to-a_f^4/4<0$.
The parameters $(A,B,C)$ are invariant under the interchange of the initial and final boundary data, so the same observation applies to the reverse limit $a_f\to0$ at fixed $a_i>0$.

%%%%%%%%%%%%%%%%%%%%%%%%%%%%%%%%%%%%%%%%%%%%%%%

%%%%%%%%%%%%%%%%%%%%%%%%%%%%%%%%%%%%%%%%%%%%%%%%%%%%%%%%%%%
\subsection{Representative classical trajectories}
\label{app:classical_trajectories}
%%%%%%%%%%%%%%%%%%%%%%%%%%%%%%%%%%%%%%%%%%%%%%%%%%%%%%%%%%%

To illustrate how the parameter regions discussed above are related to the classical evolution of the universe, we consider representative real Lorentzian trajectories in minisuperspace.
Here, the trajectories are chosen to exhibit characteristic transitions between different parameter regions and to clarify the role of scalar-field motion through comparison with pure gravity.

Introducing the parameter $\lambda:=Nt$, we can express the general classical solution as
\begin{align}
  x(\lambda)&=x_i+p\lambda+\alpha\lambda^2,\\
  y(\lambda)&=y_i+q\lambda-\beta\lambda^2,
\end{align}
where $p$ and $q$ are the initial velocities with respect to $\lambda$.
The Hamiltonian constraint requires
\begin{align}
  p^2-q^2=4\left[a_i^2U(\phi_i)-K\right].
\end{align}
For fixed initial boundary data, fixing $p$ and $q$ is equivalent to fixing the initial velocities with respect to proper time.
We then choose the final boundary data $(a_f,\phi_f)$ along a given classical trajectory and examine how the corresponding parameter region changes.
For an endpoint at $\lambda=\lambda_f>0$, the segment of the trajectory from $\lambda=0$ to $\lambda=\lambda_f$ corresponds to a real lapse saddle $N_c=\lambda_f$ in our convention $t\in[0,1]$.
Thus, varying the final boundary amounts to considering different segments of the same classical solution.

%%%%%%%%%%%%%%%%%%%%%%%%%%%%%%%%%%%%%%%%%%%%%%%%%%%%%%%%%%%
\begin{figure}[tp]
  \centering
  \includegraphics[keepaspectratio,width=\linewidth]{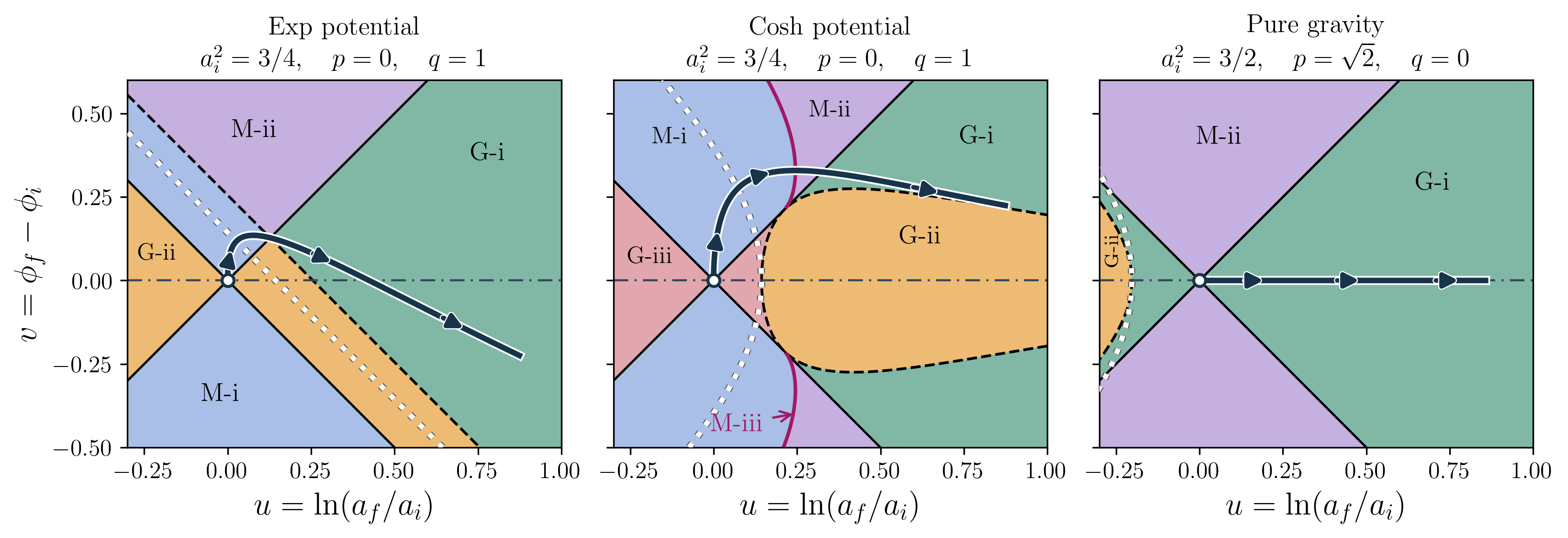}
  \caption{
  Representative real Lorentzian classical trajectories superimposed on the parameter regions in the $(u,v)$ plane.
  The left and middle panels show the trajectories for the exponential and $\cosh$ scalar potentials, respectively, with the same initial conditions $a_i^2=3/4$, $\phi_i=0$, $p=0$, and $q=1$.
  The right panel shows a pure-gravity trajectory with the scalar field held at the minimum of the $\cosh$ potential, for which we choose $a_i^2=3/2$, $\phi_i=0$, $p=\sqrt{2}$, and $q=0$.
  We set $K=\alpha=1$ in all panels.
  The dark blue curves represent the classical trajectories, with the arrows indicating the direction of classical evolution and the open circles marking the initial boundary data.
  The meanings of the colored regions and their boundaries are the same as in Figs.~\ref{figure:parameter_regions_exp} and \ref{figure:parameter_regions_cosh}.
}
  \label{figure:classical_region_trajectories}
\end{figure}
%%%%%%%%%%%%%%%%%%%%%%%%%%%%%%%%%%%%%%%%%%%%%%%%%%%%%%%%%%%

Fig.~\ref{figure:classical_region_trajectories} shows three representative classical trajectories.
For both the exponential and $\cosh$ scalar potentials, we choose $a_i^2=3/4$, $\phi_i=0$, $p=0$, and $q=1$, with $K=\alpha=1$.
These initial conditions correspond to a vanishing initial velocity of the scale factor and a nonvanishing initial velocity of the scalar field.
In particular, the scalar-field motion allows real Lorentzian evolution from an initial configuration satisfying $a_i^2U(\phi_i)<K$, which would be classically forbidden in the absence of scalar-field motion.
For comparison, we also consider a pure-gravity trajectory with the scalar field held at its potential minimum.

%%%%%%%%%%%%%%%%%%%%%%%%%%%%%%%%%%%%%%%%%%%%%%%%%%%%%%%%%%%
\subsubsection*{\underline{Exponential scalar potential} ($A=0$)}
%%%%%%%%%%%%%%%%%%%%%%%%%%%%%%%%%%%%%%%%%%%%%%%%%%%%%%%%%%%

For the exponential scalar potential ($\beta=\alpha=1$), the classical trajectory starts in the classically allowed matter-dominated region (Exp-M-i) for sufficiently small positive $\lambda_f$ and subsequently enters the classically allowed geometry-dominated region (Exp-G-i).
At the intersection of the two regions, both $B$ and $C$ vanish, and the isolated saddle-point description becomes degenerate.
This trajectory illustrates how an initially matter-dominated boundary separation becomes geometry-dominated as the universe expands.

%%%%%%%%%%%%%%%%%%%%%%%%%%%%%%%%%%%%%%%%%%%%%%%%%%%%%%%%%%%
\subsubsection*{\underline{$\cosh$ scalar potential} ($A\neq 0$)}
%%%%%%%%%%%%%%%%%%%%%%%%%%%%%%%%%%%%%%%%%%%%%%%%%%%%%%%%%%%

For the $\cosh$ scalar potential ($\beta=0$), the trajectory initially lies in the curvature-dominated region (Cosh-M-i), crosses the boundary where the spatial curvature and effective potential contributions balance (Cosh-M-iii), and enters the effective-potential-dominated region (Cosh-M-ii), before eventually reaching the classically allowed geometry-dominated region (Cosh-G-i).
In contrast to the exponential case, the trajectory exhibits a change in the contributing saddle-point configuration within the matter-dominated regime.
In particular, crossing Region (Cosh-M-iii) corresponds to a change in the sign of the on-shell action at the real saddle $N_{++}$, while the underlying classical solution remains smooth.

%%%%%%%%%%%%%%%%%%%%%%%%%%%%%%%%%%%%%%%%%%%%%%%%%%%%%%%%%%%
\subsubsection*{\underline{Comparison with pure gravity}}
%%%%%%%%%%%%%%%%%%%%%%%%%%%%%%%%%%%%%%%%%%%%%%%%%%%%%%%%%%%

The right panel of Fig.~\ref{figure:classical_region_trajectories} shows a pure-gravity trajectory obtained by holding the scalar field at the minimum of the $\cosh$ potential.
Unlike the preceding two examples, we choose $a_i^2=3/2$, since the Hamiltonian constraint does not admit a real pure-gravity solution starting at $a_i^2=3/4$ for $K=\alpha=1$.
With $p=\sqrt{2}$ and $q=0$, the universe undergoes expansion while the scalar field remains constant.
The corresponding trajectory therefore stays on the horizontal axis $v=0$ and remains in Region (Cosh-G-i) for all $\lambda_f>0$.

These examples illustrate how scalar-field motion gives rise to a richer variety of transitions between parameter regions than in pure gravity.
We emphasize that each point along a classical trajectory is classified according to the transition from the fixed initial boundary to that point, rather than the instantaneous state of the universe.
Thus, changes in the contributing saddle-point configuration reflect changes in the structure of the transition amplitude as the final boundary varies.

%%%%%%%%%%%%%%%%%%%%%%%%%%%%%%%%%%%%%%%%%%%%%%%%%%%%%%%%%%%
\subsection{Outgoing and incoming waves in the matter-dominated regime}
\label{subsec:outgoing_matter}
%%%%%%%%%%%%%%%%%%%%%%%%%%%%%%%%%%%%%%%%%%%%%%%%%%%%%%%%%%%
As discussed in Section~\ref{section:thimble}, the sign of $\operatorname{Re}N_c$ alone does not determine whether the corresponding wave is outgoing or incoming for matter-dominated boundary separations.
Here, we examine this distinction for $C>0$ with $a_f>a_i$, focusing on the contributing positive real lapse saddles.

For a real Lorentzian trajectory, the Hubble parameter is defined as
\begin{align}
    H:=\frac{1}{a}\frac{\mathrm{d}a}{\mathrm{d}\tau}=\frac{\dot a}{N_c},
\end{align}
where $\tau$ is the proper time defined by $\mathrm{d}\tau=N_c\mathrm{d}t/a$.
Using the classical solution \eqref{eq:classical_solution}, Eq.~\eqref{eq:outgoing_condition} can be written as
\begin{align}
    \frac{\partial\operatorname{Re}S_c(N_c)}{\partial a_f}=-\frac{3V_3a_f^2}{4\pi G}H_f,
\end{align}
where $H_f:=H(1)$.
Thus, outgoing and incoming waves correspond to classical trajectories that are expanding ($H_f>0$) and contracting ($H_f<0$) at the final boundary, respectively.
The existence of a real lapse saddle does not necessarily imply the existence of a real Lorentzian trajectory that remains within the physical domain throughout the evolution.
In what follows, we refer to trajectories satisfying
\begin{align}
    x_c(t)>|y_c(t)|,\qquad t\in[0,1],
\end{align}
as regular trajectories.

%%%%%%%%%%%%%%%%%%%%%%%%%%%%%%%%%%%%%%%%%%%%%%%%%%%%%%%%%%%
\begin{figure}[tp]
  \centering
  \includegraphics[keepaspectratio,width=\linewidth]{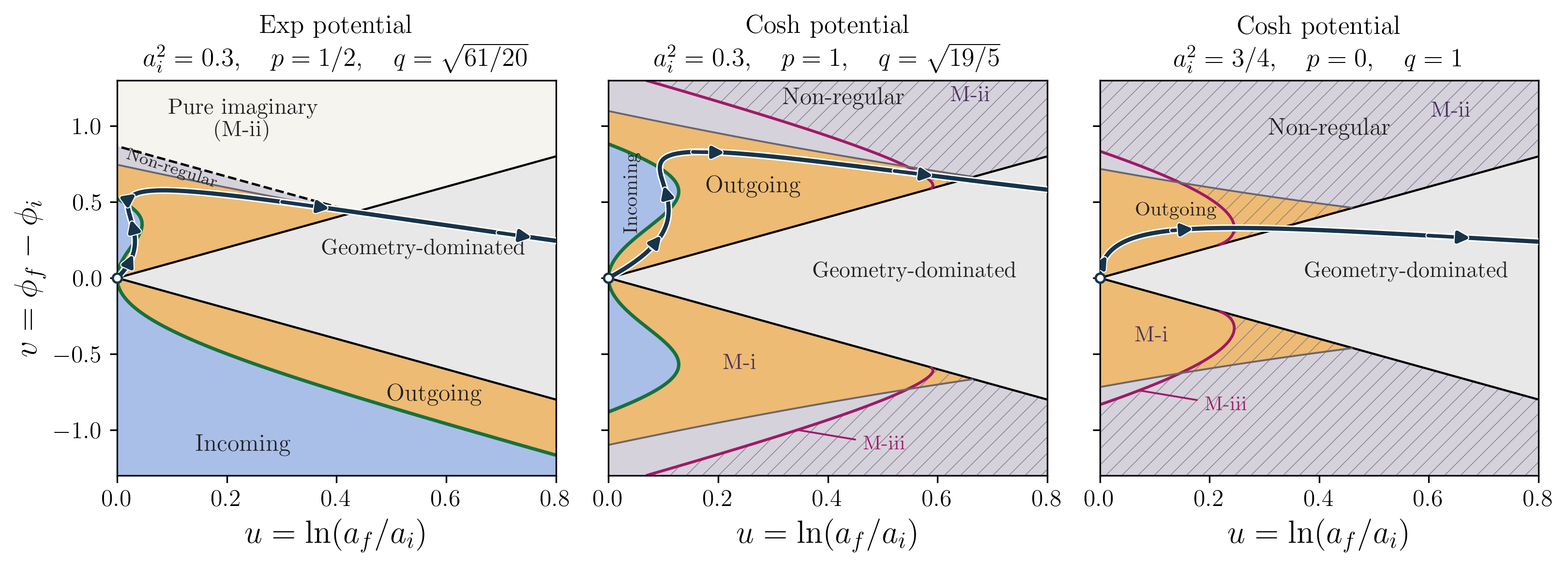}
  \caption{
  Classification of matter-dominated boundary separations in the $(u,v)$ plane according to the outgoing or incoming character of the contributing real lapse saddle.
  We set $K=\alpha=1$ and $\phi_i=0$ in all panels.
  The black solid and black dashed lines have the same meanings as in Fig.~\ref{figure:parameter_regions_exp}.
  The green solid curves represent $H_f=0$, while the gray solid curves separate regular and non-regular trajectories.
  The meanings of the dark blue curves, arrows, and open circles are the same as in Fig.~\ref{figure:classical_region_trajectories}.
  }
  \label{figure:outgoing_regions}
\end{figure}
%%%%%%%%%%%%%%%%%%%%%%%%%%%%%%%%%%%%%%%%%%%%%%%%%%%%%%%%%%%

Fig.~\ref{figure:outgoing_regions} illustrates the classification of outgoing and incoming waves for representative initial boundary data.
The left and middle panels show that both outgoing and incoming waves are possible for regular trajectories in Regions (Exp-M-i) and (Cosh-M-i), respectively.
A comparison of the middle and right panels shows that the existence of incoming waves in Region (Cosh-M-i) depends on the choice of initial boundary data.
In contrast, regular trajectories in Regions (Cosh-M-ii) and (Cosh-M-iii) correspond only to outgoing waves in both panels.
We show analytically that the latter property is not restricted to the particular parameters chosen in the figure.

\subsubsection*{\underline{Outgoing character of regular trajectories in Regions (Cosh-M-ii) and (Cosh-M-iii)}}

Introducing the variables $X_\pm:=x\pm y=a^2e^{\pm2\phi}$, we can express the classical solution \eqref{eq:classical_solution} as
\begin{align}
    X_{\pm,c}(t)=(1-t)X_{\pm,i}+tX_{\pm,f}-(\alpha\mp\beta)N_c^2t(1-t).
\end{align}
The regularity condition $X_{\pm,c}(t)>0$ throughout the interval is equivalent to
\begin{align}
    (\alpha\mp\beta)N_c^2<\left(a_ie^{\pm\phi_i}+a_fe^{\pm\phi_f}\right)^2.
    \label{eq:regularity_condition}
\end{align}

Without loss of generality, we shift the scalar field so that the potential takes the form $U(\phi)=\mu\cosh(2\phi)$, where $\mu:=\sqrt{\alpha^2-\beta^2}>0$.
Since $C>0$, one of the variables $X_\pm$ increases between the two boundaries while the other decreases.
By the reflection symmetry of the potential, we may assume $X_{+,i}>X_{+,f}$ and $X_{-,i}<X_{-,f}$.
We introduce
\begin{align}
    d:=\frac{X_{+,i}}{X_{+,f}}-1,\qquad b:=1-\frac{X_{-,i}}{X_{-,f}},
\end{align}
where $d>0$ and $0<b<1$.
The condition $a_f>a_i$ implies
\begin{align}
    (1+d)(1-b)<1.
    \label{eq:outgoing_scale_factor_condition}
\end{align}

In Regions (Cosh-M-ii) and (Cosh-M-iii), where $B\leq-2\sqrt{AC}$, the real lapse saddle given in Eq.~\eqref{eq:saddleN-cosh} satisfies
\begin{align}
    N_{++}^4\geq\frac{C}{A}\quad\Rightarrow\quad\frac{\mu^2N_{++}^4}{a_f^4}\geq3db,
    \label{eq:outgoing_lapse_bound}
\end{align}
where we have used $A=\mu^2/12$ and $C=a_f^4db/4$.

Suppose that $H_f\leq0$.
It then follows from the classical solution and Eq.~\eqref{eq:outgoing_lapse_bound} that
\begin{align}
    d-b\geq\mu N_{++}^2\left(\frac{1}{X_{+,f}}+\frac{1}{X_{-,f}}\right)\geq2\sqrt{3db}.
\end{align}
This implies $d>12b$, which, together with Eq.~\eqref{eq:outgoing_scale_factor_condition}, gives
\begin{align}
    1-b<\frac{b}{d}<\frac{1}{12}.
\end{align}
Furthermore, since $\mu N_{++}^2/X_{+,f}<d$, Eq.~\eqref{eq:outgoing_lapse_bound} implies
\begin{align}
    \frac{\mu N_{++}^2}{X_{-,f}}>3b>\frac{9}{4}.
\end{align}
However, the regularity condition \eqref{eq:regularity_condition} for $X_-$ requires
\begin{align}
    \frac{\mu N_{++}^2}{X_{-,f}}<\left(1+\sqrt{1-b}\right)^2<\frac{9}{4},
\end{align}
which leads to a contradiction.
Therefore, $H_f>0$ for every regular trajectory in Regions (Cosh-M-ii) and (Cosh-M-iii) with $a_f>a_i$.

%%%%%%%%%%%%%%%%%%%%%%%%%%%%%%%%%%%%%5555
\subsection{Comments on the relation to inflation}\label{subsec:inflation}
%%%%%%%%%%%%%%%%%%%%%%%%%%%%%%%%%%%%%%%%%%5
Here, we briefly comment on the relation to inflation.
In our conventions, the potential slow-roll parameters \cite{PhysRevD.50.7222} are given by
\begin{align}
    \epsilon_V:=\frac{1}{12}\left(\frac{1}{U}\frac{\mathrm{d}U}{\mathrm{d}\phi}\right)^2, \qquad \eta_V:=\frac{1}{6U}\frac{\mathrm{d}^2U}{\mathrm{d}\phi^2}.
\end{align}

For the scalar potential (2.8), we obtain
\begin{align}
    A=\frac{U^2}{12}(1-3\epsilon_V), \qquad \eta_V=\frac{2}{3}.
\end{align}
Thus, the parameter $A$ is related to the height and steepness of the scalar potential.

To interpret the parameters $B$ and $C$, we recall the Friedmann equations in our conventions,
\begin{align}
    H^2=\left(\frac{\mathrm{d}\phi}{\mathrm{d}\tau}\right)^2+U-\frac{K}{a^2}, \qquad \frac{\mathrm{d}H}{\mathrm{d}\tau}=-3\left(\frac{\mathrm{d}\phi}{\mathrm{d}\tau}\right)^2+\frac{K}{a^2},
\end{align}
where $\tau$ is the proper time and $H:=a^{-1}\mathrm{d}a/\mathrm{d}\tau$ is the Hubble parameter, as defined in Appendix~\ref{subsec:outgoing_matter}.
For a real classical trajectory, the parameter $B$ can therefore be expressed as
\begin{align}
    B=-\frac{1}{2}\left[a_i^2\left(H_i^2-\left.\left(\frac{\mathrm{d}\phi}{\mathrm{d}\tau}\right)^2\right|_{\tau=\tau_i}\right)+a_f^2\left(H_f^2-\left.\left(\frac{\mathrm{d}\phi}{\mathrm{d}\tau}\right)^2\right|_{\tau=\tau_f}\right)\right].
\end{align}
When both the scalar kinetic energy and the spatial curvature are negligible compared with the potential contribution, we have $H^2\simeq U$ and hence
\begin{align}
    B\simeq-\frac{1}{2}\left[(a_iH_i)^2+(a_fH_f)^2\right]<0.
\end{align}
In particular, when the scalar kinetic energy and the spatial curvature are negligible at both boundaries, we have $-B/K\gg 1$ for $K>0$.

Introducing the number of e-folds $\mathcal{N}_e:=\ln(a_f/a_i)$ and the scalar-field displacement $\Delta\phi:=\phi_f-\phi_i$, we can express the parameter $C$ as
\begin{align}
    C=a_i^2a_f^2\left[\sinh^2(\Delta\phi)-\sinh^2\mathcal{N}_e\right].
\end{align}
The Hubble slow-roll parameter $\epsilon_H:=-H^{-2}\mathrm{d}H/\mathrm{d}\tau$ is related to the scalar-field variation through
\begin{align}
    \epsilon_H=3\left(\frac{\mathrm{d}\phi}{\mathrm{d}\ln a}\right)^2-\frac{K}{a^2H^2}.
\end{align}
In the spatially flat limit, a monotonically expanding classical trajectory undergoing inflation ($\epsilon_H<1$) throughout the interval satisfies
\begin{align}
    |\Delta\phi|\leq\frac{1}{\sqrt{3}}\int_0^{\mathcal{N}_e}\mathrm{d}n\,\sqrt{\epsilon_H}<\frac{\mathcal{N}_e}{\sqrt{3}},
\end{align}
where $n:=\ln(a/a_i)$.
Thus, classical inflationary evolution in the spatially flat limit belongs to the geometry-dominated regions ($C<0$).

\subsubsection*{\underline{Exponential scalar potential} ($A=0$)}

For the exponential scalar potential $U(\phi)=\alpha e^{2\phi}$, we have $\epsilon_V=1/3$.
In the spatially flat limit, this potential admits an exact power-law inflationary solution \cite{PhysRevD.32.1316,Halliwell1987Exponential,PhysRevD.43.2572},
\begin{align}
    a(\tau)\propto\tau^3, \qquad \phi(\tau)=-\ln(\tau/\tau_0)+\phi_0,
\end{align}
where $\tau_0$ and $\phi_0$ satisfy $\alpha e^{2\phi_0}\tau_0^2=8$.
On this solution, we have $\epsilon_H=1/3$ and $H^{-1}\mathrm{d}\phi/\mathrm{d}\tau=-1/3$.
The parameters $B$ and $C$ are then given by
\begin{align}
    \begin{split}
        B&=-\frac{4}{9}\left[(a_iH_i)^2+(a_fH_f)^2\right]<0, \\
        C&=a_i^2a_f^2\left[\sinh^2\left(\frac{\mathcal{N}_e}{3}\right)-\sinh^2\mathcal{N}_e\right]<0.
    \end{split}
\end{align}
Thus, power-law inflation with negligible spatial curvature corresponds to Region (Exp-G-i).

\subsubsection*{\underline{$\cosh$ scalar potential} ($A\neq 0$)}

The inflationary properties of the $\cosh$ scalar potential have been discussed in Refs.~\cite{PhysRevD.43.2572,Bramberger:2019zks}.
For this potential, the potential slow-roll parameter is given by
\begin{align}
    \epsilon_V=\frac{1}{3}\tanh^2[2(\phi-\phi_*)].
\end{align}
Although $\epsilon_V\ll 1$ near the potential minimum $\phi_*$, the conventional potential slow-roll conditions are not simultaneously satisfied since $\eta_V=2/3$.
Nevertheless, inflation is possible near the potential minimum when the scalar kinetic energy and the spatial curvature are sufficiently small.
In this regime, we have
\begin{align}
    A\simeq\frac{H^4}{12}>0, \qquad B<0, \qquad C<0.
\end{align}
Furthermore, the discriminant $D:=B^2+12AC$ can be expressed as
\begin{align}
    \begin{split}
        D=(a_i^2U_i-K)(a_f^2U_f-K) +\frac{1}{16}\left(a_f^2\left.\frac{\mathrm{d}U}{\mathrm{d}\phi}\right|_{\phi=\phi_f}-a_i^2\left.\frac{\mathrm{d}U}{\mathrm{d}\phi}\right|_{\phi=\phi_i}\right)^2,
    \end{split}
\end{align}
which is positive when the spatial curvature is negligible compared with the potential contribution at both boundaries.
Thus, inflation near the potential minimum with negligible spatial curvature corresponds to Region (Cosh-G-i).

Finally, let us comment on the matter-dominated regions ($C>0$).
For a monotonically expanding real classical trajectory with $H>0$, the Friedmann constraint implies
\begin{align}
    1-\left(\frac{\mathrm{d}\phi}{\mathrm{d}\ln a}\right)^2=\frac{1}{H^2}\left(U-\frac{K}{a^2}\right).
\end{align}
If $a^2U\geq K$ throughout the trajectory, we necessarily have $|\Delta\phi|\leq\mathcal{N}_e$, and hence $C\leq 0$.
Therefore, the realization of a matter-dominated transition by a monotonically expanding real classical trajectory requires $a^2U<K$ at some stage of the evolution.
In this sense, the matter-dominated regions are relevant to transitions in which the spatial curvature cannot be neglected.

%%%%%%%%%%%%%%%%%%%%%%%%%%%%%%%%%%%%%%%%%%%%%%%%%%
\section{A note on alternative lapse integration ranges}\label{app:alternative_path}
%%%%%%%%%%%%%%%%%%%%%%%%%%%%%%%%%%%%%%%%%%%%%%%%%%
Our choice of the lapse integration range $N \in (0,\infty)$ in sec.~\ref{section:thimble} ensures causality. However, it is also possible to consider the alternative integration range $N \in (-\infty,\infty)$. In this case, an ambiguity arises as to whether the integration contour should avoid the singularity at the origin from above or below ~\cite{PhysRevD.96.043505,PhysRevD.97.023509}. Previous works have argued that deforming the contour below the origin yields the Hartle–Hawking no-boundary wave function ~\cite{PhysRevD.96.043505}. 
In this appendix, following the complex-contour prescription of Refs.~\cite{PhysRevD.43.2572,PhysRevD.96.043505}, we first consider the holomorphic continuation of the positive-lapse integrand to the complex lapse plane.
This prescription retains the prefactor $1/N$, rather than $1/|N|$, which would arise from performing the Gaussian path integrals over real fluctuation variables separately for positive and negative real lapse~\cite{PhysRevD.53.6979}.
Unlike the prefactor $1/\sqrt{N}$ in four-dimensional pure gravity, the prefactor $1/N$ has only a simple pole at $N=0$, so no branch-cut prescription is required for the measure~\cite{PhysRevD.97.023509,PhysRevD.110.083508}.
Nevertheless, the integration contour must still be specified to avoid the singularity at the origin.
We comment on the prescription with the prefactor $1/|N|$ at the end of this appendix.

The contributing saddle points for each parameter region are summarized in Table~\ref{tab:alternative_lapse_contour}, together with the differences between the upper- and lower-half-plane contours, the classifications based on the lapse and amplitude criteria, and the presence or absence of Stokes phenomena.\footnote{
At $B=2\sqrt{AC}$, the lapse-based criterion classifies $N_{+-}$ as
tunneling-type, while its vanishing action leaves it unclassified by
the amplitude-based criterion.
}
The lapse integral vanishes exactly in all four cases marked ``None'' in Table~\ref{tab:alternative_lapse_contour}.
In the Region (Exp), Jordan's lemma allows us to close the contour in the upper half-plane for $B>0$ and in the lower half-plane for $B<0$.
In all four cases, the origin then lies outside the closed contour, which therefore encloses no singularities.

\begin{table}[t]
\centering
\footnotesize
\renewcommand{\arraystretch}{1.15}
\begin{tabularx}{\textwidth}{
  @{}ll>{\raggedright\arraybackslash}Xll@{}
}
\toprule
Region & Contour & Contributing saddle points
& \shortstack[l]{Classification\\mismatch}
& \shortstack[l]{$\theta$\\dependence} \\
\midrule

(Exp-G-i)
 & Upper & $N_+,N_-$
 & -- & -- \\
 & Lower & None
 & -- & -- \\

\addlinespace
(Exp-M-i)
 & Upper & None
 & -- & -- \\
 & Lower & $N_+,N_-$
 & -- & -- \\

\addlinespace
(Exp-G-ii)$^\ast$
 & Upper & None
 & -- & No \\
 & Lower & $N_+,N_-$
 & No & No \\

\addlinespace
(Exp-M-ii)$^\ast$
 & Upper & $N_+,N_-$
 & Yes ($N_\pm$) & No \\
 & Lower & None
 & -- & No \\

\midrule

(Cosh-G-i)
 & Upper & $N_{++},N_{+-},N_{-+},N_{--}$
 & -- & -- \\
 & Lower & $N_{++},N_{-+}$
 & -- & -- \\

\addlinespace
(Cosh-G-ii)$^\ast$
 & Upper & $N_{++},N_{--}$
 & No & No \\
 & Lower ($0_+$) & $N_{++},N_{+-},N_{-+}$
 & No & Yes \\
 & Lower ($0_-$) & $N_{+-},N_{-+},N_{--}$
 & No & Yes \\

\addlinespace
(Cosh-G-iii)$^\ast$
 & Upper & $N_{+-}$
 & No & No \\
 & Lower & $N_{++},N_{+-},N_{-+}$
 & No & No \\

\addlinespace
(Cosh-M-i)
 & Upper & $N_{+-}$
 & Yes ($B<2\sqrt{AC}$) & -- \\
 &  & 
 & No ($B>2\sqrt{AC}$) & -- \\
 & Lower & $N_{++},N_{-+}$
 & -- & -- \\

\addlinespace
(Cosh-M-ii)$^\ast$
 & Upper & $N_{++},N_{-+},N_{+-},N_{--}$
 & Yes ($N_{+-},N_{--}$) & No \\
 & Lower & $N_{++},N_{-+}$
 & -- & No \\

\addlinespace
(Cosh-M-iii)$^{\ast}$
 & Upper ($0_+$) & $N_{+-}, N_{-+}$ %$N_{++},N_{+-},N_{--}$
 & Yes ($N_{+-}$) & Yes \\
 & Upper ($0_-$) & $N_{++},N_{+-}$
 & Yes ($N_{+-}$) & Yes \\
 & Lower & $N_{++},N_{-+},N_{--}$
 & Yes ($N_{--}$) & No \\

\bottomrule
\end{tabularx}

\caption{
Contributing saddle points for the alternative
lapse integration range $N\in(-\infty,\infty)$.
Upper and Lower denote contours avoiding the
origin through the upper and lower half-planes,
respectively.
The classification mismatch column indicates
whether the lapse-based and amplitude-based
criteria yield different classifications, with
the relevant saddle points shown in parentheses.
The classification mismatch is assessed only
for saddle points with a nonzero imaginary
part of the lapse, $\operatorname{Im}N\neq 0$.
The last column indicates whether the contributing
saddles depend on the sign of the deformation
angle $\theta$.
An asterisk marks regions lying on Stokes lines.
}
\label{tab:alternative_lapse_contour}

\end{table}

%%%%%%%%%%%%%%%%%%%%%%%%%%%%%%%%%%%%%%%%%%%%%%%%%%%%%%%%%%%
\subsection{Saddle-point contributions in Region (Exp)}
%%%%%%%%%%%%%%%%%%%%%%%%%%%%%%%%%%%%%%%%%%%%%%%%%%%%%%%%%%%

\subsubsection*{\underline{Region (Exp-G-i)}}

In region (Exp-G-i), both saddle points $N_+$ and $N_-$ contribute when the integration contour avoids the origin through the upper half-plane.

\subsubsection*{\underline{Region (Exp-M-i)}}

In region (Exp-M-i), the opposite behavior is observed.
Both saddle points $N_+$ and $N_-$ contribute when the integration contour avoids the origin through the lower half-plane.

\subsubsection*{\underline{Region (Exp-G-ii)}}

Although this region lies on a Stokes line, the contributing saddle points are independent of the sign of $\theta$.
Both saddle points $N_+$ and $N_-$ contribute when the integration contour avoids the origin through the lower half-plane.
The lapse-based and amplitude-based criteria agree for both saddle points.

\subsubsection*{\underline{Region (Exp-M-ii)}}

As in Region (Exp-G-ii), the contributing saddle points are independent of the sign of $\theta$.
However, both saddle points $N_+$ and $N_-$ contribute when the integration contour avoids the origin through the upper half-plane.
The lapse-based and amplitude-based criteria disagree for both saddle points.

%%%%%%%%%%%%%%%%%%%%%%%%%%%%%%%%%%%%%%%%%%%%%%%%%%%%%%%%%%%
\subsection{Saddle-point contributions in Region (Cosh)}
%%%%%%%%%%%%%%%%%%%%%%%%%%%%%%%%%%%%%%%%%%%%%%%%%%%%%%%%%%%

\subsubsection*{\underline{Region (Cosh-G-i)}}

In region (Cosh-G-i), all saddle points contribute when the integration contour avoids the origin through the upper half-plane.
On the other hand, when the integration contour avoids the origin through the lower half-plane, only the saddle points $N_{++}$ and $N_{-+}$ contribute.

\subsubsection*{\underline{Region (Cosh-G-ii)}}

Region (Cosh-G-ii) lies on a Stokes line and the contributing saddle points are dependent on the sign of the deformation angle $\theta$ when the integration contour avoids the origin through the lower half-plane.

For the upper-half-plane contour, in addition to the tunneling-type saddle point $N_{++}$, which contributes for $N\in(0,\infty)$, another tunneling-type saddle point $N_{--}$ contributes.

For the lower-half-plane contour, regardless of the sign of $\theta$ two no-boundary-type saddle points $N_{+-},N_{-+}$ contribute.
However, for $\theta\rightarrow0_+$, an additional tunneling-type saddle $N_{++}$ contributes, whereas for $\theta\rightarrow0_-$, an additional tunneling-type saddle $N_{--}$ contributes.
The lapse-based and amplitude-based criteria yield the same classification for all contributing saddle points.

\subsubsection*{\underline{Region (Cosh-G-iii)}}

Region (Cosh-G-iii) also lies on a Stokes line.
While the analysis for $N\in(0,\infty)$ exhibits a Stokes phenomenon in which the contributing saddle points depend on the sign of the deformation angle $\theta$, no such dependence arises for $N\in(-\infty,\infty)$.

When the contour avoids the origin through the upper half-plane, the tunneling-type saddle point $N_{++}$ ceases to contribute for the same reason as in region (Exp), and instead another tunneling-type saddle point $N_{+-}$ contributes.

On the other hand, when the contour avoids the origin through the lower half-plane, both tunneling-type saddle points $N_{++}$ and $N_{+-}$, together with the no-boundary-type saddle point $N_{-+}$, contribute.
The lapse-based and amplitude-based criteria yield the same classification for all these saddle points.

\subsubsection*{\underline{Region (Cosh-M-i)}}

In region (Cosh-M-i), when the integration contour avoids the origin through the upper half-plane, only one saddle point $N_{+-}$ , on the positive imaginary axis contributes.
For this saddle point, the lapse-based and amplitude-based criteria yield different classifications when $B<2\sqrt{AC}$, whereas, when $B>2\sqrt{AC}$, they yield the same classifications.

On the other hand, when the integration contour avoids the origin through the lower half-plane, the two saddle points $N_{++}$ and $N_{-+}$ on the real axis contribute.

\subsubsection*{\underline{Region (Cosh-M-ii)}}

Region (Cosh-M-ii) lies on a Stokes line.
Nevertheless, the contributing saddle points are independent of the sign of the deformation angle $\theta$.

For $N\in(0,\infty)$, the saddle points $N_{++}$ on the real axis and $N_{--}$ on the imaginary axis contribute.
For $N\in(-\infty,\infty)$, when the integration contour avoids the origin through the upper half-plane, all four saddle points contribute, namely $N_{++}$ and $N_{-+}$ on the real axis and $N_{+-}$ and $N_{--}$ on the imaginary axis.

In contrast, when the contour avoids the origin through the lower half-plane, only the two saddle points $N_{++}$ and $N_{-+}$ on the real axis contribute.
The two imaginary-axis saddle points $N_{+-}$ and $N_{--}$ are classified as tunneling-type and no-boundary-type, respectively, according to the lapse-based criterion, whereas the amplitude-based criterion gives the opposite classifications.

\subsubsection*{\underline{Region (Cosh-M-iii)}}

Region (Cosh-M-iii) also lies on a Stokes line.
The upper-half-plane contour exhibits a Stokes phenomenon in which the contributing saddle points depend on the sign of the deformation angle $\theta$.

For $\theta\to 0_+$, the saddle point $N_{-+}$ on the real axis and the saddle point $N_{+-}$ on the positive imaginary axis contribute.
In contrast, for $\theta\to 0_-$, the contributing real-axis saddle point switches to $N_{++}$, while the contributing imaginary-axis saddle point remains unchanged.
This Stokes jump differs from that observed for $N\in(0,\infty)$.

On the other hand, when the contour avoids the origin through the lower half-plane, no ambiguity arises from the sign of $\theta$.
In this case, the two real-axis saddle points $N_{++}$ and $N_{-+}$, together with the saddle point $N_{--}$ on the negative imaginary axis, contribute.
The two imaginary-axis saddle points $N_{+-}$ and $N_{--}$ are classified differently by the lapse-based and amplitude-based criteria.

% \subsubsection*{\underline{A comment on the absolute-value measure}}
\subsection{A comment on the absolute-value measure}

Alternatively, if the Gaussian path integrals over real fluctuation variables are performed separately for positive and negative real lapse, the resulting prefactor is proportional to $1/|N|$ rather than $1/N$~\cite{PhysRevD.53.6979}.
In this prescription, the positive- and negative-lapse integrals are defined separately.
Hence, unlike in the holomorphic prescription, there is no ambiguity associated with the choice between contours passing above or below the origin, although the convergence of each integral must still be ensured.

Since $S_c(-N)=-S_c(N)$ for real boundary data, the transition amplitude integrated over the entire real lapse axis is given by
\begin{align}
 G_{\mathbb{R}}=G_++G_+^*=2\operatorname{Re}G_+,
\end{align}
where $G_+$ denotes the transition amplitude obtained by integrating over the positive real lapse axis, with complex-conjugate convergence prescriptions for the two integrals.
Although the saddle points and the flow equations remain unchanged, the relative sign between the positive- and negative-lapse contributions differs from that in the holomorphic prescription discussed above.
Consequently, the saddle-point contributions that cancel in the holomorphic prescription need not cancel in this prescription.
In particular, the saddle point $N_+$ contributes in Regions (Exp-G-ii) and (Exp-M-ii), while the contributions from $N_{++}$ in Region (Cosh-G-iii) and $N_{--}$ in Region (Cosh-M-ii) also survive.
Even when the set of contributing saddle points coincides with that obtained for one of the holomorphic contours, the resulting transition amplitudes generally differ between the two prescriptions.

% \subsubsection*{\underline{Relation to the outgoing-wave boundary condition}}
\subsection{Relation to the outgoing-wave boundary condition}

Finally, we examine whether the alternative lapse integration ranges considered in this appendix lead to an outgoing WKB wave in the sense of Vilenkin's tunneling proposal~\cite{PhysRevD.30.509,PhysRevD.98.066003}.

For real boundary data, the on-shell action satisfies
\begin{align}
 S_c(-N^*)=-S_c(N)^*.
\end{align}
Consequently, for any saddle point $N_c$, there exists a saddle point $-N_c^*$ satisfying
\begin{align}
 \operatorname{Re}S_c(-N_c^*)&=-\operatorname{Re}S_c(N_c),\\
 \operatorname{Im}S_c(-N_c^*)&=\operatorname{Im}S_c(N_c).
\end{align}
The two saddles thus have the same semiclassical exponential weight but opposite WKB phases.\footnote{For purely imaginary lapse saddles, $-N_c^*=N_c$ and $\operatorname{Re}S_c(N_c)=0$, so the distinction between outgoing and incoming WKB branches cannot be made at leading semiclassical order.}
In particular, for geometry-dominated boundary separations with $a_f>a_i$, Eq.~\eqref{eq:outgoing_condition} implies that saddles with positive and negative real parts of the lapse correspond to outgoing and incoming WKB branches, respectively, in the semiclassical Lorentzian regime.

For example, in Region (Cosh-G-ii), the upper-half-plane contour receives contributions from the outgoing saddle $N_{++}$ and the incoming saddle $N_{--}$.
For the lower-half-plane contour, the two dominant saddles $N_{+-}$ and $N_{-+}$ likewise have opposite WKB phases, although the subdominant saddle contribution depends on the lateral limit of $\theta$.

More generally, let $G_{\mathcal C}$ denote the transition amplitude evaluated along a contour $\mathcal C$ extending from negative to positive real lapse.
For the holomorphic measure $1/N$ and real and positive $\hbar$, if the contour and its convergence prescription are invariant under $N\mapsto -N^*$ up to orientation reversal, we obtain
\begin{align}
 G_{\mathcal C}^*=-G_{\mathcal C}.
\end{align}
For the absolute-value measure $1/|N|$, on the other hand, the relation $G_{\mathbb R}=G_++G_+^*$ implies that the amplitude is real.
Thus, under the above assumptions, the full transition amplitude in either prescription is real up to an overall constant phase, and hence its Wheeler--DeWitt current~\cite{PhysRev.160.1113,PhysRevD.33.3560} vanishes.
This statement applies to the full amplitude rather than to individual lateral thimble decompositions on Stokes lines.

Therefore, even when the contributing saddle points possess oscillatory WKB phases, the full amplitude obtained from the entire real lapse axis does not represent a nonvanishing purely outgoing wave.
The lapse-based and amplitude-based classifications should thus be distinguished from the outgoing-wave boundary condition, also for the alternative lapse integration ranges.

\section{Analytical derivation of the Stokes 
jump in Region (Cosh-M-iii)}
\label{app:stokes_IIvi}

In this appendix, we derive the exact relation
\eqref{eq:resurgent_relation_IIvi} by analyzing the integral representation of the thimble contribution associated with the saddle point $N_{++}$.
We first obtain its Laplace representation and identify the corresponding density with the Borel
%--Le Roy 
transform of the semiclassical expansion. We then analyze the branch structure of the inverse map and derive the Stokes discontinuity in Region (Cosh-M-iii).

\subsection{Laplace representation of the thimble integral}

Using the variables introduced in Subsec.~\ref{subsection:resurgence}, the thimble integral associated with the saddle point $N_{++}$ can be written, up to an overall normalization common to the transition amplitude, as
\begin{align}\label{eq:app-Iu}
    I_{++}(h)=\int_{\mathcal J_{++}}\mathrm{d}u\,\exp\left[\frac{i}{h}f(u)\right],
\end{align}
where
\begin{align}\label{eq:app-fu}
    f(u)=e^{3u}-2e^u+e^{-u}=4e^u\sinh^2u.
\end{align}
Introducing $v:=e^u$ and defining $f(u)=\tilde f(e^u)$, we find
\begin{align}
    \tilde f(v)=v^3-2v+\frac{1}{v}.
\end{align}
The saddle-point equation is
\begin{align}
    \frac{\mathrm{d}f}{\mathrm{d}u}=\frac{(v^2-1)(3v^2+1)}{v}=0.
\end{align}
The four saddle points are therefore located at
\begin{align}
    v=1,\quad -1,\quad\frac{i}{\sqrt{3}},\quad-\frac{i}{\sqrt{3}},
\end{align}
which correspond respectively to $N_{++}$, $N_{-+}$, $N_{+-}$, and $N_{--}$. Their actions satisfy
\begin{align}
\begin{split}
        \tilde f(1)&=\tilde f(-1)=0,\\
        \tilde f\left(\frac{i}{\sqrt{3}}\right)&=-i\frac{16}{3\sqrt{3}},\quad \tilde f\left(-\frac{i}{\sqrt{3}}\right)=i\frac{16}{3\sqrt{3}}.
\end{split}
\end{align}
Using the Borel variable defined in Subsec.~\ref{subsection:resurgence},
\begin{align}\label{eq:app-tdef}
    t=-if(u),
\end{align}
the relation between $v$ and $t$ is determined implicitly by
\begin{align}
    P(v,t):=v^4-2v^2+1-itv=0,
\end{align}
and the corresponding Jacobian is
\begin{align}
    D(v):=\frac{\mathrm{d}u}{\mathrm{d}t} =\frac{iv}{(v^2-1)(3v^2+1)}.
\end{align}

To determine the two inverse branches emerging from $v=1$, we expand the action around $u=0$:
\begin{align}\label{eq:app-f-expansion}
    f(u)=4u^2+4u^3+\frac{10}{3}u^4+2u^5+\frac{91}{90}u^6+\mathcal{O}(u^7).
\end{align}
Since $t=-4iu^2+\cdots$, the two local inverse branches $u_\pm(t)$ satisfy
\begin{align}
    u_\pm=\pm\frac{e^{i\pi/4}}{2}\sqrt{t}+\cdots.
\end{align}
The corresponding inverse branches $v_{B,\pm}(t):=e^{u_\pm(t)}$ are
\begin{align}
    v_{B,\pm}(t)=1\pm\frac{e^{i\pi/4}}{2}\sqrt{t}+\cdots.
\end{align}
Taking the orientations of the two branches into account, we define the Laplace density by
\begin{align}\label{eq:app-rho-def}
\begin{split}
    \rho_{++}(t)&:=\frac{\mathrm{d}u_+}{\mathrm{d}t}-\frac{\mathrm{d}u_-}{\mathrm{d}t}\\
    &=D\bigl(v_{B,+}(t)\bigr)-D\bigl(v_{B,-}(t)\bigr).
\end{split}
\end{align}
The branch $u_-(t)$ is oriented toward the saddle, while $u_+(t)$ is oriented away from it.
The lateral thimble integrals are then given by
\begin{align}\label{eq:app-lateral-I}
    I_{++}^{\pm}(h)=\int_0^{e^{\pm i0}\infty}\mathrm{d}t\,e^{-t/h}\rho_{++}(t),
\end{align}
where the $+$ and $-$ prescriptions correspond to contours passing above and below the positive real axis, respectively.
The necessity of these lateral prescriptions will become clear from the branch structure analyzed below.
The identification of $\rho_{++}(t)$ with the Borel
%--Le Roy 
transform of the semiclassical expansion is established in the following subsection.

\subsection{Perturbative expansion and Borel transform}\label{subsection:Borel}

In this subsection, we explicitly verify that the function $\rho_{++}(t)$ defined in Eq.~\eqref{eq:app-rho-def} is identified with the Borel transform of the perturbative expansion around the $N_{++}$ saddle point. 
We first construct the semiclassical expansion directly from the original $u$ integral by performing Gaussian integrals around the saddle point. We then independently expand $\rho_{++}(t)$ around $t=0$ and compare the two expansions order by order.

To construct the formal perturbative expansion, it is sufficient to consider the neighborhood of the saddle point. 
Taking the positive real limit of $h$, we therefore deform $\mathcal{J}_{++}$ locally to the straight line tangent to the steepest-descent direction at $u=0$. Since the quadratic part of the exponent is
\begin{align}
    \frac{i}{h}f(u)\simeq \frac{4i}{h}u^2,
\end{align}
the steepest-descent direction through the saddle point is
\begin{align}
    u=e^{i\pi/4}s,\quad s\in\mathbb{R}.
\end{align}
For the purpose of evaluating the perturbative coefficients, this local contour may be extended to the corresponding straight Gaussian contour. Introducing
\begin{align}
    s=\frac{\sqrt{h}}{2}r,
\end{align}
or equivalently,
\begin{align}\label{eq:app-rescaling}
    u=\frac{e^{i\pi/4}}{2}\sqrt{h}\,r,
\end{align}
the quadratic term becomes
\begin{align}
    \frac{4i}{h}u^2=-r^2.
\end{align}
Using Eq.~\eqref{eq:app-f-expansion}, the exponent is expanded as
\begin{align}\label{eq:app-exponent}
\begin{split}
    \frac{i}{h}f(u)&=-r^2-\frac{e^{i\pi/4}}{2}h^{1/2}r^3-\frac{5i}{24}hr^4\\
    &\quad+\frac{e^{-i\pi/4}}{16}h^{3/2}r^5+\frac{91}{5760}h^2r^6+\mathcal{O}(h^{5/2}).
\end{split}
\end{align}
Thus, the formal perturbative expansion of Eq.~\eqref{eq:app-Iu} takes the form
\begin{align}\label{eq:app-gaussian-form}
\begin{split}
    I_{++}^{\rm pert}(h)&=\frac{e^{i\pi/4}}{2}\sqrt{h}\int_{-\infty}^{\infty}\mathrm{d}r\,e^{-r^2}\\
    &\quad\times\exp\Biggl[-\frac{e^{i\pi/4}}{2}h^{1/2}r^3-\frac{5i}{24}hr^4\\
    &\qquad+\frac{e^{-i\pi/4}}{16}h^{3/2}r^5+\frac{91}{5760}h^2r^6+\cdots\Biggr].
\end{split}
\end{align}
Expanding the second exponential and performing the Gaussian
integrals order by order, we use
\begin{align}
    \int_{-\infty}^{\infty}\mathrm{d}r\,e^{-r^2}r^{2n}=\Gamma\left(n+\frac{1}{2}\right),
\end{align}
while all odd moments vanish. We then obtain
\begin{align}\label{eq:app-direct-pert}
    I_{++}^{\rm pert}(h)=\frac{e^{i\pi/4}\sqrt{\pi}}{2}h^{1/2}\left[1+\frac{5i}{64}h+\frac{231}{8192}h^2+\mathcal{O}(h^3)\right].
\end{align}

We now derive the same expansion from the Laplace representation in Eq.~\eqref{eq:app-lateral-I}.
Solving Eq.~\eqref{eq:app-tdef} perturbatively around $t=0$, we find
\begin{align}\label{eq:app-u-inverse}
\begin{split}
    u_{\pm}(t)&=\pm\frac{e^{i\pi/4}}{2}t^{1/2}-\frac{i}{8}t\\
    &\quad\pm\frac{5i e^{i\pi/4}}{192}t^{3/2}\pm\frac{77e^{i\pi/4}}{20480}t^{5/2}+\mathcal{O}(t^3).
\end{split}
\end{align}
The terms with integer powers of $t$ are common to the two branches and therefore cancel in their difference.
Using Eq.~\eqref{eq:app-u-inverse} in Eq.~\eqref{eq:app-rho-def}, we obtain
\begin{align}\label{eq:app-rho-expansion}
    \rho_{++}(t)=\frac{e^{i\pi/4}}{2\sqrt{t}}\left[1+\frac{5i}{32}t +\frac{77}{2048}t^2 +\mathcal{O}(t^3)\right].
\end{align}
Although the two lateral integrals in Eq.~\eqref{eq:app-lateral-I} differ nonperturbatively, as shown below, they have the same formal asymptotic expansion around $h=0$. Substituting the local expansion Eq.~\eqref{eq:app-rho-expansion} into either lateral integral and integrating term by term, we use
\begin{align}\label{eq:app-gamma}
    \int_0^\infty \mathrm{d}t\,e^{-t/h}t^{n-1/2}=\Gamma\left(n+\frac{1}{2}\right)h^{n+1/2}.
\end{align}
Here no lateral prescription is required, since Eq.~\eqref{eq:app-gamma} is applied separately to each term of the local expansion around $t=0$ and does not contain any of the nonzero singularities of the full density.

We therefore obtain
\begin{align}\label{eq:app-laplace-pert}
\begin{split}
     I_{++}^{\pm}(h)\sim&\frac{e^{i\pi/4}}{2}\Biggl[\Gamma\left(\frac{1}{2}\right)h^{1/2}+\frac{5i}{32}\Gamma\left(\frac{3}{2}\right)h^{3/2}+\frac{77}{2048}\Gamma\left(\frac{5}{2}\right)h^{5/2}+\mathcal{O}(h^{7/2})\Biggr]\\
    =&\frac{e^{i\pi/4}\sqrt{\pi}}{2}h^{1/2}\left[1+\frac{5i}{64}h+\frac{231}{8192}h^2+\mathcal{O}(h^3)\right].
\end{split}
\end{align}
This agrees precisely with Eq.~\eqref{eq:app-direct-pert}, obtained by directly expanding the original $u$ integral around the $N_{++}$ saddle point.

More generally, let the perturbative expansion around $N_{++}$ be written as
\begin{align}\label{eq:app-general-series}
    I_{++}^{\rm pert}(h)=\sum_{n=0}^{\infty}c_n h^{n+1/2}.
\end{align}
Since the expansion starts with a half-integer power of $h$, it is natural to introduce the corresponding Borel transform,
\begin{align}\label{eq:app-borel-lero}
    \mathcal{B}I_{++}(t):=\sum_{n=0}^{\infty}\frac{c_n}{\Gamma\left(n+\frac{1}{2}\right)}t^{n-1/2} 
\end{align}
Its two lateral Laplace resummations along the positive real direction are
\begin{align}\label{eq:app-lateral-borel}
    \mathcal{S}_{0_\pm}I_{++}(h):=\int_0^{e^{\pm i0}\infty}dt\,e^{-t/h}\mathcal{B}I_{++}(t).
\end{align}

On the other hand, Eq.~\eqref{eq:app-lateral-I} gives the exact Laplace representation of the lateral thimble integrals.
Since $f(u)$ is analytic and has a nondegenerate critical point at $u=0$, the two inverse branches are analytic in $\sqrt{t}$ near $t=0$. Their derivative difference therefore admits a convergent local expansion of the form
\begin{align}
    \rho_{++}(t)=\sum_{n=0}^{\infty}a_n t^{n-1/2}.
\end{align}
Moreover, since $D(v)$ is rational in $v$ and $v(t)$ is algebraic, the density has at most algebraic growth at infinity along the lateral contours. Applying Watson's lemma to Eq.~\eqref{eq:app-lateral-I} and using Eq.~\eqref{eq:app-gamma}, we obtain
\begin{align}
    I_{++}^{\pm}(h)\sim\sum_{n=0}^{\infty}
    a_n\Gamma\left(n+\frac{1}{2}\right)h^{n+1/2}.
\end{align}
By the uniqueness of the formal asymptotic expansion of the same thimble integral, these coefficients must agree with those in Eq.~\eqref{eq:app-general-series}:
\begin{align}
    c_n=a_n\Gamma\left(n+\frac{1}{2}\right),\qquad n\geq 0.
\end{align}
Comparing with Eq.~\eqref{eq:app-borel-lero}, we identify
\begin{align}\label{eq:app-rho-borel}
    \rho_{++}(t)=\mathcal{B}I_{++}(t)
\end{align}
as a local expansion about the origin, with the branch of $\sqrt{t}$ fixed by the inverse branches above. This identification extends to their analytic continuations along the same paths. Thus, the function $\rho_{++}(t)$ obtained directly from the inverse map $t=-if(u)$ is precisely the Borel transform associated with the semiclassical expansion around the $N_{++}$ saddle point. In particular,
\begin{align}\label{eq:app-exact-rho}
    I_{++}^{\pm}(h)=\mathcal{S}_{0_\pm}I_{++}(h).
\end{align}
The explicit agreement between Eqs.~\eqref{eq:app-direct-pert} and \eqref{eq:app-laplace-pert} provides an order-by-order verification of this identification. The distinction between the two lateral resummations appears only through the nonperturbative ambiguity associated with the nonzero branch point on the positive real Borel axis, as discussed in the following subsections, and is therefore invisible at any finite order of the perturbative expansion.

\subsection{Branch structure on the Borel plane}\label{subsection:Branch_structure}

The possible singularities of $\rho_{++}(t)$ arise at the ramification points of the inverse map $v(t)$, where
\begin{align}
    P(v,t)=0,\qquad\partial_vP(v,t)=0.
\end{align}
Solving these equations gives
\begin{align}
    v=\pm1,\quad v=\pm\frac{i}{\sqrt{3}},
\end{align}
with the corresponding values
\begin{align}
    t=0,\quad t=\mp\frac{16}{3\sqrt{3}}.
\end{align}
The only possible nonzero singularity on the positive real Borel axis is therefore located at
\begin{align}
    t_*=\frac{16}{3\sqrt{3}},
\end{align}
corresponding to the saddle point $v_*=-i/\sqrt{3}$, namely $N_{--}$.
At $t=t_*$, the polynomial factorizes as
\begin{align}
    P(v,t_*)=\left(v+\frac{i}{\sqrt{3}}\right)^2\left(v^2-\frac{2i}{\sqrt{3}}v-3\right),
\end{align}
showing that $v=v_*$ is a double root.
Writing
\begin{align}
    v=v_*+\delta v,\qquad t=t_*+\delta t,
\end{align}
and expanding $P(v,t)=0$, we obtain
\begin{align}
    0=-\frac{\delta t}{\sqrt{3}}-4(\delta v)^2+\cdots.
\end{align}
Thus,
\begin{align}
    \delta v\simeq\pm\sqrt{-\frac{\delta t}{4\sqrt{3}}}.
\end{align}
For $0<t<t_*$, the branch $v_{B,-}(t)$ remains in the fourth quadrant. Indeed, the equation $P(v,t)=0$ has no roots on either the real or imaginary axis in this interval. At $t=t_*$, the two remaining simple roots lie in the upper half-plane. Therefore, $v_{B,-}(t)$ approaches the double root $v_*$ from the right:
\begin{align}
    v_{B,-}(t)=-\frac{i}{\sqrt{3}}+\frac{\sqrt{t_*-t}}{2\cdot3^{1/4}}+\cdots.
\end{align}
Analytically continuing around the branch point, we find the two lateral values for $t>t_*$:
\begin{align}
\begin{split}
        v_{B,-}(t+i0)&=-\frac{i}{\sqrt{3}}-\frac{i\sqrt{t-t_*}}{2\cdot3^{1/4}}+\cdots,\\
    v_{B,-}(t-i0)&=-\frac{i}{\sqrt{3}}+\frac{i\sqrt{t-t_*}}{2\cdot3^{1/4}}+\cdots.
\end{split}
\end{align}

\subsection{Relation to the thimble associated with $N_{--}$ and Exact resurgent relation}\label{subsection:Relation_to_thimble}

Writing $v=-ir$ with $r>0$, we obtain
\begin{align}
    \tilde f(-ir)=i\left(r^3+2r+\frac{1}{r}\right).
\end{align}
We define
\begin{align}
    T(r):=r^3+2r+\frac{1}{r}.
\end{align}
The function $T(r)$ has a unique minimum at
\begin{align}
    r_0=\frac{1}{\sqrt{3}},\qquad T(r_0)=t_*.
\end{align}
For every $t>t_*$, the equation $T(r)=t$ has two positive real solutions $r_1(t)$ and $r_2(t)$, satisfying
\begin{align}
    0<r_1(t)<r_0<r_2(t).
\end{align}

By matching the local expansions near $t=t_*$, the lateral continuations of $v_{B,-}(t)$ are identified as
\begin{align}
\begin{split}
    v_{B,-}(t+i0)&=-ir_2(t),\\
    v_{B,-}(t-i0)&=-ir_1(t).
\end{split}
\end{align}
Since no further ramification points occur for $t>t_*$, these identifications hold along the entire branch cut.
The thimble through $N_{--}$ lies along
\begin{align}
    u=\log r-\frac{i\pi}{2},\qquad r>0.
\end{align}
Its contribution is therefore
\begin{align}
    I_{--}(h) =\int_0^\infty\frac{\mathrm{d}r}{r}\exp\left[-\frac{1}{h}\left(r^3+2r+\frac{1}{r}\right)\right].
\end{align}
Changing variables from $r$ to $t=T(r)$ gives
\begin{align}
    I_{--}(h)=\int_{t_*}^{\infty}\mathrm{d}t\,e^{-t/h}\rho_{--}(t),
\end{align}
where
\begin{align}
\begin{split}
    \rho_{--}(t)&:=D\bigl(-ir_2(t)\bigr)-D\bigl(-ir_1(t)\bigr),\\
    D(-ir)&=\frac{r}{(1+r^2)(3r^2-1)}.
\end{split}
\end{align}

Since the branch $v_{B,+}(t)$ remains in the first quadrant for $0<t<t_*$, it approaches one of the simple roots at $t=t_*$. It therefore remains analytic across the positive real axis at $t=t_*$, and, since no further ramification points occur for $t>t_*$, the discontinuity of $\rho_{++}(t)$ arises entirely from $v_{B,-}(t)$.
It follows that
\begin{align}
\begin{split}
    \operatorname{Disc}\rho_{++}(t)&:=\rho_{++}(t+i0)-\rho_{++}(t-i0)\\
    &=-\left[D\bigl(v_{B,-}(t+i0)\bigr)-D\bigl(v_{B,-}(t-i0)\bigr)\right]\\
    &=-\left[D(-ir_2(t))-D(-ir_1(t))\right].
\end{split}
\end{align}
Hence, we obtain the exact identity
\begin{align}
    \operatorname{Disc}\rho_{++}(t)=-\rho_{--}(t),\qquad t>t_*.
\end{align}
The difference between the two lateral Borel resummations is therefore
\begin{align}
\begin{split}
        I_{++}^{+}(h)-I_{++}^{-}(h)&=\int_{t_*}^{\infty}\mathrm{d}t\,e^{-t/h}\operatorname{Disc}\rho_{++}(t)\\
    &=-\int_{t_*}^{\infty}\mathrm{d}t\,e^{-t/h}\rho_{--}(t)\\
    &=-I_{--}(h).
\end{split}
\end{align}
This completes the derivation of Eqs.~\eqref{eq:resurgent_relation_IIvi} and \eqref{eq:stokes_discontinuity_IIvi}.

%%%%%%%%%%%%%%%%%%%%%%%%%%%%%%%%%%%%%%
%%%%%%%%%%%%%%%%%%%%%%%%%%%%%%%%%%%%%%
\section{Perturbations at the Complex Saddle Point in Region (Cosh-G-ii)}
%%%%%%%%%%%%%%%%%%%%%%%%%%%%%%%%%%%%%%
%%%%%%%%%%%%%%%%%%%%%%%%%%%%%%%%%%%%%%
In this appendix, we examine the stability of tensor and matter-field perturbations at the genuinely complex saddle point in Region (Cosh-G-ii). Since the background geometry is also complex, the stability cannot be inferred directly from the sign of $\operatorname{Im}N_c$. We therefore evaluate the real part of the quadratic on-shell actions explicitly and show that both types of perturbations exhibit inverse-Gaussian enhancement.
\subsection{Tensor Perturbations}\label{app:complex_saddle}
In this subsection, we evaluate the real part of the quadratic on-shell action for the tensor perturbation $h$ obtained in Sec.~\ref{section:instability}, 
\begin{align}\label{eq:tensor_stability}
\operatorname{Re}\left(iS_{\mathrm{on}}^{(2)}\right)=\frac{\mathcal{N}}{2}\int_0^1 \mathrm{d}t\,\left[\rho(t)|\dot h|^2+\sigma \ell(\ell+2)|h|^2\right].
\end{align}
where
\begin{align}
\rho(t):=\operatorname{Re}\left(\frac{iD(t)}{N_c}\right),\quad
D(t):= a_c^4 (t) , \quad  \sigma:=\operatorname{Im}N_c.
\end{align}

In the case of Region~(Cosh-G-ii), $C<0,\,  B^2+12AC<0$, the contributing saddle point $N_{++}$ is genuinely complex, 
\begin{align}
N_{++}^2 = \frac{-B+i\sqrt{-(B^2+12AC)}}{6A}, \quad \operatorname{Im}N_{++}>0.
\end{align}
Since $N_{++}$ is neither real nor purely imaginary, the sign of
\begin{align}
\rho(t) = \operatorname{Re} \left( \frac{iD(t)}{N_{++}} \right)
\end{align}
cannot be inferred from $\operatorname{Im}N_{++}$ alone, because the phase of the background quantity $D(t)$ also contributes. To determine the sign of $\rho(t)$, we introduce
\begin{align}
u:=x+y=a^2e^{2\phi},\quad v:=x-y=a^2e^{-2\phi},
\end{align}
so that
\begin{align}
D(t)=a_c^4(t)=u_c(t)v_c(t).
\end{align}
The classical solutions are
\begin{align}
\begin{split}
    u_c(t)&=(1-t)u_i+tu_f-(\alpha-\beta)N_{++}^2t(1-t),\\
v_c(t)&=(1-t)v_i+tv_f-(\alpha+\beta)N_{++}^2t(1-t).
\end{split}
\end{align}
Since $\operatorname{Im}N_{++}^2>0$ and $\alpha\pm\beta>0$, both $u_c$ and $v_c$ have nonvanishing imaginary parts for $0<t<1$. Hence,
\begin{align}
D(t)\neq0, \quad 0<t<1.
\end{align}
Expanding $D=u_cv_c$ and using $\rho=-\operatorname{Im}(D/N_{++})$, we obtain
\begin{align}\label{eq:rho_complex_saddle}
\begin{split}
    \frac{\rho(t)}{\operatorname{Im}N_{++}}&=\frac{\left[(1-t)u_i+tu_f\right]\left[(1-t)v_i+tv_f\right]}{|N_{++}|^2}\\
&+\Bigl[(\alpha+\beta)\left((1-t)u_i+tu_f\right)+(\alpha-\beta)\left((1-t)v_i+tv_f\right)\Bigr]t(1-t)\\
&-(\alpha^2-\beta^2)\left[|N_{++}|^2+2\operatorname{Re}N_{++}^2\right]t^2(1-t)^2.
\end{split}
\end{align}
We now derive a lower bound on $\rho(t)$. Since $\operatorname{Im}N_{++}^2\neq0$, $|N_{++}|^2+2\operatorname{Re}N_{++}^2<3|N_{++}|^2.$
Moreover, the arithmetic-geometric mean inequality gives
\begin{align}
\begin{split}
    &(\alpha+\beta)\left[(1-t)u_i+tu_f\right]+(\alpha-\beta)\left[(1-t)v_i+tv_f\right]\\
&\quad\geq2\sqrt{(\alpha^2-\beta^2)\left[(1-t)u_i+tu_f\right]\left[(1-t)v_i+tv_f\right]}.
\end{split}
\end{align}
It follows that
\begin{align}\label{eq:rho_complex_bound}
\begin{split}
        \frac{\rho(t)}{\operatorname{Im}N_{++}}>&\frac{1}{|N_{++}|^2}\Biggl[\sqrt{\left[(1-t)u_i+tu_f\right]\left[(1-t)v_i+tv_f\right]}-\sqrt{\alpha^2-\beta^2}\,|N_{++}|^2 t(1-t)\Biggr]\\
        &\times\Biggl[\sqrt{\left[(1-t)u_i+tu_f\right]\left[(1-t)v_i+tv_f\right]}+3\sqrt{\alpha^2-\beta^2}\,|N_{++}|^2 t(1-t)\Biggr].
\end{split}
\end{align}

The second factor on the right-hand side is manifestly positive. It therefore remains to show that the first factor is positive.
We now use the saddle-point equation. Since the two roots of
\begin{align}
3A(N_c^2)^2+BN_c^2-C=0
\end{align}
are complex conjugates in Region~(Cosh-G-ii), their product gives
\begin{align}
|N_{++}|^4 =-\frac{C}{3A}.
\end{align}
Using the definitions of $A$ and $C$, this becomes
\begin{align}\label{eq:saddle_relation_uv}
(\alpha^2-\beta^2)|N_{++}|^4=(u_f-u_i)(v_f-v_i).
\end{align}
Since $C<0$, the two differences $u_f-u_i$ and $v_f-v_i$ have the same sign. For $0<t<1$, one therefore finds
\begin{align}
\left[(1-t)u_i+tu_f\right]\left[(1-t)v_i+tv_f\right]>(u_f-u_i)(v_f-v_i)t^2(1-t)^2.
\end{align}
Together with Eq.~\eqref{eq:saddle_relation_uv}, this implies
\begin{align}
    \sqrt{\left[(1-t)u_i+tu_f\right]\left[(1-t)v_i+tv_f\right]}>\sqrt{\alpha^2-\beta^2}\,|N_{++}|^2t(1-t).
\end{align}
Both factors on the right-hand side of Eq.~\eqref{eq:rho_complex_bound} are therefore positive, and hence
\begin{align}
\rho(t)>0,\quad 0<t<1.
\end{align}
Since $\sigma=\operatorname{Im}N_{++}>0$,
 both terms in Eq.~\eqref{eq:tensor_stability} are positive. Therefore,
\begin{align}
\operatorname{Re}\left(iS_{\mathrm{on}}^{(2)}\right)>0.
\end{align}
Thus, the genuinely complex saddle point in Region~(Cosh-G-ii) also belongs to class~(A), and the gravitational tensor perturbation is inverse-Gaussian and unstable.

\subsection{Matter-field perturbation}\label{app:matter_pertubation}

In this subsection, we examine the stability of matter-field perturbations around the genuinely complex upper-half-plane saddle point of the fixed gravitational background. We introduce
\begin{align}
    z:=\frac{a_{\mathrm{bg}}\dot{a}_{\mathrm{bg}}}{N_{\mathrm{bg}}}.
\end{align}
The background equation and the Hamiltonian constraint give
\begin{align}
    \dot{z}=\Lambda_{\mathrm{bg}}N_{\mathrm{bg}},\qquad z^2=\Lambda_{\mathrm{bg}}a_{\mathrm{bg}}^2-K.
\end{align}
In particular, the boundary values satisfy
\begin{align}
    z_i^2=\Lambda_{\mathrm{bg}}a_i^2-K,\qquad z_f^2=\Lambda_{\mathrm{bg}}a_f^2-K.
\end{align}
For a genuinely complex lapse saddle point, one of the two endpoints lies on the real axis and the other on the imaginary axis. Since
\begin{align}
    z_f-z_i=\Lambda_{\mathrm{bg}}N_{\mathrm{bg}},
\end{align}
the imaginary segment is traversed in the direction of increasing $\operatorname{Im}z$ for $\operatorname{Im}N_{\mathrm{bg}}>0$.
The original trajectory in the complex $z$ plane can be continuously deformed into real and imaginary segments connected at $z=0$, without crossing the singularities $z=\pm i\sqrt{K}$.
In terms of $z$, the quadratic matter action is given by
\begin{align}
    S_m^{(2)}=\kappa\int_{\mathcal C}\mathrm{d}z\,    \left[\Lambda_{\mathrm{bg}}a_{\mathrm{bg}}^4\left(\frac{\mathrm{d}\chi}{\mathrm{d}z}\right)^2-\frac{2\mu}{\Lambda_{\mathrm{bg}}}a_{\mathrm{bg}}^2\chi^2\right],
\end{align}
where $\mathcal C$ denotes the deformed contour. The corresponding perturbation equation is
\begin{align}
    \frac{\mathrm{d}}{\mathrm{d}z}\left(\Lambda_{\mathrm{bg}}a_{\mathrm{bg}}^4\frac{\mathrm{d}\chi}{\mathrm{d}z}\right)+\frac{2\mu}{\Lambda_{\mathrm{bg}}}a_{\mathrm{bg}}^2\chi=0.
\end{align}
Using the reality of the boundary perturbations, the quadratic on-shell action can be expressed as
\begin{align}
S_{m,\mathrm{on}}^{(2)}=\kappa\left[\Lambda_{\mathrm{bg}}a_{\mathrm{bg}}^4\chi^*\frac{\mathrm{d}\chi}{\mathrm{d}z}\right]_{z_i}^{z_f}.
\end{align}
We evaluate this boundary term separately along the real and imaginary segments.

On the real segment, the perturbation equation implies
\begin{align}
    \frac{\mathrm{d}}{\mathrm{d}z}\left(\Lambda_{\mathrm{bg}}a_{\mathrm{bg}}^4\chi^*\frac{\mathrm{d}\chi}{\mathrm{d}z}\right)=\Lambda_{\mathrm{bg}}a_{\mathrm{bg}}^4\left|\frac{\mathrm{d}\chi}{\mathrm{d}z}\right|^2-\frac{2\mu}{\Lambda_{\mathrm{bg}}}a_{\mathrm{bg}}^2|\chi|^2.
\end{align}
Since the right-hand side is real, this segment does not contribute to $\operatorname{Re}(iS_{m,\mathrm{on}}^{(2)})$.

On the imaginary segment, we write
\begin{align}
    z=iq,\qquad a_{\mathrm{bg}}^2=\frac{K-q^2}{\Lambda_{\mathrm{bg}}}>0.
\end{align}
The perturbation equation then gives
\begin{align}
    \frac{\mathrm{d}}{\mathrm{d}q}\left(\Lambda_{\mathrm{bg}}a_{\mathrm{bg}}^4\chi^*\frac{\mathrm{d}\chi}{\mathrm{d}z}\right)=-i\left[\Lambda_{\mathrm{bg}}a_{\mathrm{bg}}^4\left|\frac{\mathrm{d}\chi}{\mathrm{d}q}\right|^2+\frac{2\mu}{\Lambda_{\mathrm{bg}}}a_{\mathrm{bg}}^2|\chi|^2\right].
\end{align}
Combining the two segments, the boundary terms at $z=0$ cancel, yielding
\begin{align}
\operatorname{Re}\left(iS_{m,\mathrm{on}}^{(2)}\right)=\kappa\int_{q_1}^{q_2}\mathrm{d}q\,\left[\Lambda_{\mathrm{bg}}a_{\mathrm{bg}}^4\left|\frac{\mathrm{d}\chi}{\mathrm{d}q}\right|^2+\frac{2\mu}{\Lambda_{\mathrm{bg}}}a_{\mathrm{bg}}^2|\chi|^2\right]>0,
\end{align}
where $q_1<q_2$ follows from $\operatorname{Im}N_{\mathrm{bg}}>0$. The strict inequality holds for a nontrivial perturbation.

Thus, independently of whether the initial or final endpoint lies on the imaginary axis, the genuinely complex upper-half-plane lapse saddle point gives an inverse-Gaussian enhancement of matter-field perturbations and is therefore unstable.

\section{Details of the matter backreaction analysis}
\label{app:matter_backreaction}

In this appendix, we provide the details of the matter backreaction analysis presented in Sec.~\ref{section:backreaction}.
We first examine the disappearance of Dirichlet zero modes on the two real-lapse branches, then derive the leading matter corrections to the lapse action,
and finally explicitly verify that the gravitational response restores the exact lapse dependence at quartic order in the scalar-field displacement from the potential minimum.

\subsection{Disappearance of Dirichlet zero modes}
\label{app:dirichlet_zero_modes}

In this subsection, we provide the detailed derivations of the disappearance of Dirichlet zero modes discussed in Sec.~\ref{sec:disappearance_zero_modes}.

Let us first recall the relevant equations for perturbations around the constant solution $\phi=\phi_*$.
The effective cosmological constant and the corresponding background scale factor are given by
\begin{align}
    \Lambda_\lambda:=\Lambda_{\rm bg}+\lambda(\mu-\Lambda_{\rm bg}),
\end{align}
\begin{align}
    a_\lambda^2(t;N_\lambda)=a_i^2+(a_f^2-a_i^2)t+\Lambda_\lambda N_\lambda^2t(t-1).
\end{align}
Introducing $r_\lambda(t):=a_\lambda^2(t)u(t)$, the Dirichlet zero-mode equation takes the form
\begin{align}
    \ddot{r}_\lambda+W_\lambda(t)r_\lambda=0,\qquad W_\lambda(t):=\frac{2(1-\lambda)(\mu-\Lambda_{\rm bg})N_\lambda^2}{a_\lambda^2(t)},
    \label{eq:app_zero_mode_equation}
\end{align}
with $r_\lambda(0)=r_\lambda(1)=0$.
For a nontrivial solution to exist, integration by parts gives
\begin{align}
    \int_0^1\mathrm{d}t\,|\dot{r}_\lambda|^2=\int_0^1\mathrm{d}t\,W_\lambda(t)|r_\lambda|^2.
    \label{eq:app_zero_mode_integral}
\end{align}
Together with the Poincaré inequality
\begin{align}
    \int_0^1\mathrm{d}t\,|\dot{r}_\lambda|^2\geq\pi^2\int_0^1\mathrm{d}t\,|r_\lambda|^2,
\end{align}
this implies the necessary condition
\begin{align}
    \sup_{t\in[0,1]}W_\lambda(t)\geq\pi^2.
    \label{eq:app_zero_mode_necessary}
\end{align}

We now examine this condition separately on the two real-lapse branches for $0<\lambda<1$.
The saddle-point values of the lapse satisfy
\begin{align}
    \Lambda_\lambda N_{\lambda,\pm}^2=a_i^2+a_f^2-\frac{2K}{\Lambda_\lambda}\pm2\sqrt{a_i^2a_f^2-\frac{K(a_i^2+a_f^2)}{\Lambda_\lambda}+\frac{K^2}{\Lambda_\lambda^2}}.
    \label{eq:app_real_lapse_branches}
\end{align}
Completing the square in the background solution, we obtain
\begin{align}
    a_{\lambda,\pm}^2(t)=\frac{K}{\Lambda_\lambda}+\Lambda_\lambda N_{\lambda,\pm}^2(t-t_\pm)^2,
    \label{eq:app_backreacted_background}
\end{align}
where
\begin{align}
    t_\pm:=\frac{\Lambda_\lambda N_{\lambda,\pm}^2-(a_f^2-a_i^2)}{2\Lambda_\lambda N_{\lambda,\pm}^2}.
    \label{eq:app_turning_point}
\end{align}
The essential difference between the two nondegenerate branches is whether the minimum of the quadratic background solution lies inside or outside the interval $[0,1]$.

\subsubsection{The $N_{\lambda,-}$ branch}
\label{app:zero_mode_minus}

For the minus branch, Eq.~\eqref{eq:app_real_lapse_branches} gives
\begin{align}
    \Lambda_\lambda N_{\lambda,-}^2<|a_f^2-a_i^2|.
    \label{eq:app_minus_lapse_bound}
\end{align}
It follows from Eq.~\eqref{eq:app_turning_point} that $t_-\notin[0,1]$, and hence the minimum of the background scale factor on the interval is attained at one of the endpoints:
\begin{align}
    a_{\lambda,-}^2(t)\geq\min\{a_i^2,a_f^2\}.
    \label{eq:app_minus_background_bound}
\end{align}

The existence of a Dirichlet zero mode requires $\mu-\Lambda_\lambda>0$.
Using the definition of $\Lambda_\lambda$, we find
\begin{align}
    \frac{\mu-\Lambda_\lambda}{\Lambda_\lambda}<\frac{1-\lambda}{\lambda}.
\end{align}
Combining this inequality with Eqs.~\eqref{eq:app_minus_lapse_bound} and \eqref{eq:app_minus_background_bound}, the effective potential is bounded from above as
\begin{align}
    0<W_{\lambda,-}(t)<\frac{2(1-\lambda)}{\lambda}\frac{|a_f^2-a_i^2|}{\min\{a_i^2,a_f^2\}}=:M(\lambda).
    \label{eq:app_minus_potential_bound}
\end{align}
The necessary condition~\eqref{eq:app_zero_mode_necessary} therefore reduces to
\begin{align}
    \pi^2<M(\lambda).
\end{align}
Since $M(\lambda)\to0$ as $\lambda\to1$, this condition cannot be satisfied for $\lambda$ sufficiently close to one.
Moreover, since the upper bound is independent of $\mu$, the absence of Dirichlet zero modes near $\lambda=1$ holds irrespective of the value of $\mu$.

\subsubsection{The $N_{\lambda,+}$ branch}
\label{app:zero_mode_plus}

For the plus branch, Eq.~\eqref{eq:app_real_lapse_branches} gives
\begin{align}
    \Lambda_\lambda N_{\lambda,+}^2>|a_f^2-a_i^2|.
\end{align}
Unlike the minus branch, the minimum of the background scale factor is attained at $t_+\in(0,1)$.
Equation~\eqref{eq:app_backreacted_background} then implies
\begin{align}
    a_{\lambda,+}^2(t)\geq\frac{K}{\Lambda_\lambda}.
\end{align}
Consequently, in the parameter region where the effective potential is positive, its maximum is given by
\begin{align}
    0<W_{\lambda,+}(t)\leq W_{\lambda,+}(t_+)=\frac{2(1-\lambda)(\mu-\Lambda_{\rm bg})\Lambda_\lambda N_{\lambda,+}^2}{K}.
    \label{eq:app_plus_potential_bound}
\end{align}

On any bounded interval $0\leq\mu\leq L$, there exists a constant $C_L$ independent of $\lambda$ such that
\begin{align}
    \|W_{\lambda,+}\|_\infty\leq C_L(1-\lambda)\to0\qquad(\lambda\to1).
\end{align}
The necessary condition~\eqref{eq:app_zero_mode_necessary} thus cannot be satisfied on any bounded interval of $\mu$ for $\lambda$ sufficiently close to one.
Therefore, if a Dirichlet zero mode persists as $\lambda\to1$, the corresponding parameter value $\mu_+(\lambda)$ must diverge.

To examine the asymptotic behavior of this divergence, we consider the large-$\mu$ limit.
Since $\Lambda_\lambda\to\infty$ as $\mu\to\infty$, Eqs.~\eqref{eq:app_real_lapse_branches} and \eqref{eq:app_turning_point} yield
\begin{align}
    \Lambda_\lambda N_{\lambda,+}^2\to(a_i+a_f)^2,\qquad t_+\to t_0:=\frac{a_i}{a_i+a_f}.
    \label{eq:app_plus_asymptotic_background}
\end{align}
The background scale factor near its minimum therefore behaves as
\begin{align}
    a_{\lambda,+}^2(t)\simeq\frac{K}{\Lambda_\lambda}+(a_i+a_f)^2(t-t_+)^2.
\end{align}
As a result, the effective potential becomes increasingly localized around $t_0$, with its height scaling as $(1-\lambda)\mu$ and its width as $\mu^{-1/2}$.
A nontrivial limiting profile is thus obtained by taking $\lambda\to1$ and $\mu\to\infty$ while keeping
\begin{align}
    \xi:=(1-\lambda)\sqrt{\mu}
    \label{eq:app_zero_mode_scaling}
\end{align}
fixed.

Introducing the rescaled variable
\begin{align}
    s:=\sqrt{\frac{\Lambda_\lambda^2N_{\lambda,+}^2}{K}}(t-t_+),
\end{align}
we find that, for any smooth test function $f(t)$,
\begin{align}
    \int_0^1\mathrm{d}t\,f(t)W_{\lambda,+}(t)\to\frac{2(a_i+a_f)}{\sqrt{K}}\xi f(t_0)\int_{-\infty}^{\infty}\frac{\mathrm{d}s}{1+s^2}.
\end{align}
Evaluating the integral, we obtain the distributional limit
\begin{align}
    W_{\lambda,+}(t)\to\frac{2\pi(a_i+a_f)}{\sqrt{K}}\xi\delta(t-t_0)=:G\delta(t-t_0).
    \label{eq:app_delta_potential}
\end{align}

The Dirichlet zero-mode equation~\eqref{eq:app_zero_mode_equation} therefore reduces to
\begin{align}
    -\ddot{r}=G\delta(t-t_0)r.
\end{align}
Away from $t=t_0$, the solution is linear in $t$, and the Dirichlet boundary conditions together with continuity at $t=t_0$ give
\begin{align}
    r(t)=r(t_0)\begin{cases}\dfrac{t}{t_0},&t<t_0,\\[4pt]\dfrac{1-t}{1-t_0},&t>t_0.\end{cases}
\end{align}
Integrating the zero-mode equation across $t=t_0$, we obtain the matching condition
\begin{align}
    \dot{r}(t_0+0)-\dot{r}(t_0-0)=-Gr(t_0).
\end{align}
For a nontrivial solution, this requires
\begin{align}
    G=\frac{1}{t_0(1-t_0)}.
\end{align}
Using Eqs.~\eqref{eq:app_plus_asymptotic_background} and \eqref{eq:app_delta_potential}, the critical value of $\xi$ is determined as
\begin{align}
    \xi_c=\frac{\sqrt{K}(a_i+a_f)}{2\pi a_i a_f}.
\end{align}
Finally, substituting this result into Eq.~\eqref{eq:app_zero_mode_scaling}, we obtain the asymptotic behavior of the zero-mode parameter in this scaling limit:
\begin{align}
    \mu_+(\lambda)\sim\frac{K(a_i+a_f)^2}{4\pi^2a_i^2a_f^2(1-\lambda)^2},\qquad\lambda\to1^-.
\end{align}
Thus, the Dirichlet zero mode escapes to infinity in parameter space as the full backreaction is restored.

\subsection{Derivation of the leading matter corrections to the lapse action}
\label{app:leading_matter_corrections}

In this subsection, we provide the detailed calculations of the matter corrections to the coefficients of the lapse action discussed in Sec.~\ref{sec:leading_matter_corrections}.

\subsubsection{Matter corrections to the $N^3$ and $N$ terms}

For a background cosmological constant $\Lambda_{\mathrm{bg}}$, the classical scale factor at fixed lapse $N$ is given by
\begin{align}
    a_{\mathrm{bg}}^2(t)=a_i^2+(a_f^2-a_i^2)t+\Lambda_{\mathrm{bg}}N^2t(t-1).
\end{align}
Substituting this solution into the gravitational action, we obtain the on-shell background action~\eqref{eq:background_lapse_action}.
For the constant matter solution $\phi=\phi_*$, the matter action evaluated on the fixed background is
\begin{align}
%\label{eq:probe_constant_field}
    \begin{split}
        S_{\mathrm{m,on}}[a_{\mathrm{bg}},\phi_*,N]&=-\kappa(\mu-\Lambda_{\mathrm{bg}})N\int_0^1\mathrm{d}t\,a_{\mathrm{bg}}^2(t)\\
        &=-\kappa(\mu-\Lambda_{\mathrm{bg}})\left[\frac{a_i^2+a_f^2}{2}N-\frac{\Lambda_{\mathrm{bg}}}{6}N^3\right].
    \end{split}
\end{align}
On the other hand, the exact on-shell action including the gravitational backreaction is obtained by replacing $\Lambda_{\mathrm{bg}}$ with $\Lambda_\lambda=\Lambda_{\mathrm{bg}}+\lambda(\mu-\Lambda_{\mathrm{bg}})$:
\begin{align}
    S_{\mathrm{exact}}(N;\lambda)=S_{\mathrm{bg,on}}(N;\Lambda_\lambda).
\end{align}
Comparing this expression with the probe result $S_{\mathrm{bg,on}}(N;\Lambda_{\mathrm{bg}})+\lambda S_{\mathrm{m,on}}[a_{\mathrm{bg}},\phi_*,N]$, we obtain Eq.~\eqref{eq:missing_N3_response}.

\subsubsection{Matter correction to the $1/N$ term}

We now consider generic matter boundary values $\phi(0)=\phi_i$ and $\phi(1)=\phi_f$.
In the small-lapse limit $N\to0$, the leading matter equation of motion on the fixed background is
\begin{align}
    \frac{\mathrm{d}}{\mathrm{d}t}\left(a_{\mathrm{bg}}^4\dot\phi\right)=0.
\end{align}
Integrating this equation and imposing the Dirichlet boundary conditions, we obtain
\begin{align}
    \dot\phi(t)=\frac{\phi_f-\phi_i}{a_{\mathrm{bg}}^4(t)}\left[\int_0^1\frac{\mathrm{d}t'}{a_{\mathrm{bg}}^4(t')}\right]^{-1}
\end{align}
to leading order in $N$.
The leading on-shell matter action is therefore
\begin{align}
    S_{\mathrm{m,on}}=\frac{\kappa(\phi_f-\phi_i)^2}{N}\left[\int_0^1\frac{\mathrm{d}t}{a_{\mathrm{bg}}^4(t)}\right]^{-1}+O(N).
\end{align}
Using $a_{\mathrm{bg}}^2(t)=(1-t)a_i^2+ta_f^2+O(N^2)$, we obtain
\begin{align}
    \int_0^1\frac{\mathrm{d}t}{a_{\mathrm{bg}}^4(t)}=\frac{1}{a_i^2a_f^2}+O(N^2),
\end{align}
which yields the probe result in Eq.~\eqref{eq:probe_C_reconstruction}.

To obtain the coefficient of $1/N$ nonperturbatively in $\lambda$, we consider the kinetic sector of the coupled theory,
\begin{align}
    S_{\mathrm{kin}}=\frac{\kappa}{N}\int_0^1\mathrm{d}t\left[-a^2\dot a^{\,2}+\lambda a^4\dot\phi^{\,2}\right].
\end{align}
Introducing the variables
\begin{align}
    X:=a^2\cosh(2\sqrt{\lambda}\phi),\qquad Y:=a^2\sinh(2\sqrt{\lambda}\phi),
\end{align}
we can rewrite the kinetic action as
\begin{align}
    S_{\mathrm{kin}}=-\frac{\kappa}{4N}\int_0^1\mathrm{d}t\,(\dot X^2-\dot Y^2).
\end{align}
The equations of motion are $\ddot X=\ddot Y=0$, and hence the classical solutions satisfying the Dirichlet boundary conditions are linear in $t$.
Substituting these solutions into the kinetic action gives the leading small-lapse behavior
\begin{align}
    S_\lambda=\frac{\kappa}{4N}\left[-(X_f-X_i)^2+(Y_f-Y_i)^2\right]+O(N).
\end{align}
Expressing the boundary values of $X$ and $Y$ in terms of $(a_i,\phi_i)$ and $(a_f,\phi_f)$, we obtain the exact coefficient $C_\lambda$ given in Eq.~\eqref{eq:full_C_coefficient}.

\subsection{Recovery of the exact lapse dependence}
\label{app:recovery_lapse_dependence}

In this subsection, we provide the derivations of the perturbative results presented in Sec.~\ref{sec:recovery_lapse_dependence} and demonstrate how gravitational backreaction restores the exact lapse dependence at quartic order.
As in the main text, we set $\Lambda_{\mathrm{bg}}=\mu$ and consider perturbations around the constant matter solution $\phi=\phi_*$.

\subsubsection{Derivation of the perturbative results}

The potential expanded around its minimum is
\begin{align}
    U(\phi)-\mu=2\mu(\phi-\phi_*)^2+\frac{2}{3}\mu(\phi-\phi_*)^4+O((\phi-\phi_*)^6).
\end{align}
Substituting the matter-field expansion into the matter equation of motion, we obtain at $O(\epsilon)$
\begin{align}
    a_{\mathrm{bg}}^2\ddot\chi_1+2\frac{\mathrm{d}a_{\mathrm{bg}}^2}{\mathrm{d}t}\dot\chi_1+2\mu N^2\chi_1=0.
\end{align}
Since $\mathrm{d}^2a_{\mathrm{bg}}^2/\mathrm{d}t^2=2\mu N^2$, this equation can be rewritten as
\begin{align}
    \frac{\mathrm{d}^2}{\mathrm{d}t^2}(a_{\mathrm{bg}}^2\chi_1)=0.
\end{align}
Imposing the Dirichlet boundary conditions $\chi_1(0)=u_i$ and $\chi_1(1)=u_f$ gives
\begin{align}
    a_{\mathrm{bg}}^2(t)\chi_1(t)=(1-t)a_i^2u_i+ta_f^2u_f.
\end{align}

Using the equation of motion for $\chi_1$, the quadratic probe action reduces to the boundary term
\begin{align}
    S_{\mathrm{m,on}}^{(2)}=\frac{\kappa}{N}\left[a_{\mathrm{bg}}^4\chi_1\dot\chi_1\right]_0^1.
\end{align}
Evaluating this expression using the above solution yields the quadratic probe contribution in Eq.~\eqref{eq:probe_second_order}.

At quartic order, substituting the matter-field expansion into the probe action yields
\begin{align}
    S_{\mathrm{m,on}}^{(4)}=\kappa\int_0^1\mathrm{d}t\left[\frac{2a_{\mathrm{bg}}^4\dot\chi_1\dot\chi_3}{N}-4\mu Na_{\mathrm{bg}}^2\chi_1\chi_3-\frac{2}{3}\mu Na_{\mathrm{bg}}^2\chi_1^4\right].
\end{align}
Integrating the terms involving $\chi_3$ by parts, we obtain
\begin{align}
    &\int_0^1\mathrm{d}t\left[\frac{2a_{\mathrm{bg}}^4\dot\chi_1\dot\chi_3}{N}-4\mu N a_{\mathrm{bg}}^2\chi_1\chi_3\right]\nonumber\\
    &\qquad=\frac{2}{N}\left[a_{\mathrm{bg}}^4\dot\chi_1\chi_3\right]_0^1
    -\frac{2}{N}\int_0^1\mathrm{d}t\,\chi_3
    \left[\frac{\mathrm{d}}{\mathrm{d}t}(a_{\mathrm{bg}}^4\dot\chi_1)+2\mu N^2a_{\mathrm{bg}}^2\chi_1\right].
\end{align}
The boundary term vanishes due to $\chi_3(0)=\chi_3(1)=0$, while the integral vanishes by the equation of motion for $\chi_1$.
The remaining contribution therefore originates entirely from the quartic term in the potential:
\begin{align}
    S_{\mathrm{m,on}}^{(4)}=-\frac{2\kappa\mu N}{3}\int_0^1\mathrm{d}t\,a_{\mathrm{bg}}^2\chi_1^4,
\end{align}
which yields Eq.~\eqref{eq:probe_fourth_order}.

For comparison, we also expand the exact on-shell action of the fully coupled theory at $\lambda=1$.
For the boundary values $\phi_i=\phi_*+\epsilon u_i$ and $\phi_f=\phi_*+\epsilon u_f$, the coefficients of the exact lapse action are given by
\begin{align}
    A&=\frac{\mu^2}{12},\\
    B&=K-\frac{\mu}{2}\left[a_i^2\cosh(2\epsilon u_i)+a_f^2\cosh(2\epsilon u_f)\right],\\
    C&=-\frac{(a_f^2-a_i^2)^2}{4}+a_i^2a_f^2\sinh^2\left[\epsilon(u_f-u_i)\right].
\end{align}
Expanding these coefficients in powers of $\epsilon$, we obtain
\begin{align}
    \begin{split}
        B={}&K-\frac{\mu}{2}(a_i^2+a_f^2)
        -\epsilon^2\mu(a_i^2u_i^2+a_f^2u_f^2)\\
        &-\frac{\epsilon^4\mu}{3}(a_i^2u_i^4+a_f^2u_f^4)+O(\epsilon^6),
    \end{split}\\
    \begin{split}
        C={}&-\frac{(a_f^2-a_i^2)^2}{4}
        +\epsilon^2a_i^2a_f^2(u_f-u_i)^2\\
        &+\frac{\epsilon^4}{3}a_i^2a_f^2(u_f-u_i)^4+O(\epsilon^6).
    \end{split}
\end{align}
The quadratic-order contribution to the exact on-shell action is therefore
\begin{align}
    S_{\lambda=1}^{(2)}
    =\kappa\left[\frac{a_i^2a_f^2(u_f-u_i)^2}{N}-\mu N(a_i^2u_i^2+a_f^2u_f^2)\right],
\end{align}
which agrees with the quadratic probe contribution.
At quartic order, we obtain
\begin{align}
    S_{\lambda=1}^{(4)}
    =\kappa\left[\frac{a_i^2a_f^2(u_f-u_i)^4}{3N}-\frac{\mu N}{3}(a_i^2u_i^4+a_f^2u_f^4)\right],
\end{align}
which reproduces Eq.~\eqref{eq:full_fourth_order}.
Since $A$ is independent of the matter boundary values, neither the quadratic-order nor the quartic-order contribution contains an $N^3$ term.

\subsubsection{Cancellation of additional lapse-dependent terms}

To identify the contribution missing in the probe approximation, we include the leading gravitational response as
\begin{align}\label{eq:gravity_response}
    a^2=a_{\mathrm{bg}}^2+\lambda\epsilon^2\rho_2+O(\epsilon^4),
\end{align}
where $\rho_2(0)=\rho_2(1)=0$.
The fourth-order on-shell action can then be decomposed into the probe contribution and the gravitational response:
\begin{align}\label{eq:full_fourth_lambda}
    S_\lambda^{(4)}
    =\lambda S_{\mathrm{m,on}}^{(4)}
    +\lambda^2\Delta S_{\mathrm{BR}}^{(4)}.
\end{align}

Substituting the expansion~\eqref{eq:gravity_response} into the gravitational equation of motion, we obtain at $O(\lambda\epsilon^2)$
\begin{align}\label{eq:rho2_equation}
    \ddot\rho_2
    +4a_{\mathrm{bg}}^2\dot\chi_1^{\,2}
    -4\mu N^2\chi_1^2=0.
\end{align}
Using the equation of motion for $\chi_1$, we find
\begin{align}
    \frac{\mathrm{d}^2}{\mathrm{d}t^2}
    (a_{\mathrm{bg}}^2\chi_1^2)
    =2a_{\mathrm{bg}}^2\dot\chi_1^{\,2}
    -2\mu N^2\chi_1^2.
\end{align}
Equation~\eqref{eq:rho2_equation} can therefore be rewritten as
\begin{align}
    \frac{\mathrm{d}^2}{\mathrm{d}t^2}
    \left(\rho_2+2a_{\mathrm{bg}}^2\chi_1^2\right)=0.
\end{align}
Imposing the Dirichlet boundary conditions $\rho_2(0)=\rho_2(1)=0$, we obtain
\begin{align}\label{eq:rho2_solution}
    \rho_2(t)=2\left[
        (1-t)a_i^2u_i^2+ta_f^2u_f^2
        -\frac{\left[a_{\mathrm{bg}}^2(t)\chi_1(t)\right]^2}
        {a_{\mathrm{bg}}^2(t)}
    \right].
\end{align}

Substituting the gravitational and matter-field expansions into the action, the contribution from the gravitational response at $O(\lambda^2\epsilon^4)$ is given by
\begin{align}
    \Delta S_{\mathrm{BR}}^{(4)}
    =\kappa\int_0^1\mathrm{d}t\left[
        -\frac{\dot\rho_2^{\,2}}{4N}
        +\frac{2a_{\mathrm{bg}}^2\rho_2\dot\chi_1^{\,2}}{N}
        -2\mu N\rho_2\chi_1^2
    \right].
\end{align}
Using Eq.~\eqref{eq:rho2_equation} and integrating by parts with the Dirichlet boundary conditions for $\rho_2$, we obtain
\begin{align}\label{eq:BR_fourth_order}
    \Delta S_{\mathrm{BR}}^{(4)}=\frac{\kappa}{4N}\int_0^1\mathrm{d}t\,\dot\rho_2^{\,2}.
\end{align}

Substituting the solution~\eqref{eq:rho2_solution} into this expression and integrating by parts using the relations
\begin{align}
    \frac{\mathrm{d}^2}{\mathrm{d}t^2}
    (a_{\mathrm{bg}}^2\chi_1)=0,
    \qquad
    \frac{\mathrm{d}^2a_{\mathrm{bg}}^2}{\mathrm{d}t^2}
    =2\mu N^2,
\end{align}
we obtain
\begin{align}
    \begin{split}
        \frac{1}{4N}\int_0^1\mathrm{d}t\,\dot\rho_2^{\,2}
        &=\frac{1}{N}\int_0^1\mathrm{d}t
        \left[
            \frac{\mathrm{d}}{\mathrm{d}t}
            (a_{\mathrm{bg}}^2\chi_1^2)
        \right]^2
        -\frac{(a_f^2u_f^2-a_i^2u_i^2)^2}{N}\\
        &=\frac{1}{3N}\left[
            4a_{\mathrm{bg}}^4\chi_1^3\dot\chi_1
            +3a_{\mathrm{bg}}^2\chi_1^4
            \frac{\mathrm{d}a_{\mathrm{bg}}^2}{\mathrm{d}t}
        \right]_0^1\\
        &\quad
        -\frac{(a_f^2u_f^2-a_i^2u_i^2)^2}{N}
        +\frac{2\mu N}{3}
        \int_0^1\mathrm{d}t\,a_{\mathrm{bg}}^2\chi_1^4.
    \end{split}
\end{align}
Evaluating the boundary terms, we obtain the following identity for general boundary values $u_i$ and $u_f$:
\begin{align}\label{eq:general_backreaction_identity}
    \begin{split}
        \frac{1}{4N}\int_0^1\mathrm{d}t\,\dot\rho_2^{\,2}
        &=\frac{a_i^2a_f^2(u_f-u_i)^4}{3N}
        -\frac{\mu N}{3}(a_i^2u_i^4+a_f^2u_f^4)\\
        &\quad
        +\frac{2\mu N}{3}\int_0^1\mathrm{d}t\,
        \frac{\left[a_{\mathrm{bg}}^2(t)\chi_1(t)\right]^4}
        {a_{\mathrm{bg}}^6(t)}.
    \end{split}
\end{align}

The last term in Eq.~\eqref{eq:general_backreaction_identity}, when multiplied by $\kappa$ as in Eq.~\eqref{eq:BR_fourth_order}, has precisely the opposite sign to the probe contribution in Eq.~\eqref{eq:probe_fourth_order}.
Hence, at $\lambda=1$, these integral contributions cancel exactly, leaving
\begin{align}
    S_{\lambda=1}^{(4)}
    &=S_{\mathrm{m,on}}^{(4)}+\Delta S_{\mathrm{BR}}^{(4)}
    \nonumber\\
    &=\kappa\left[
        \frac{a_i^2a_f^2(u_f-u_i)^4}{3N}
        -\frac{\mu N}{3}(a_i^2u_i^4+a_f^2u_f^4)
    \right],
\end{align}
which agrees precisely with the exact fourth-order action in Eq.~\eqref{eq:full_fourth_order}.
In particular, the cancellation removes not only the additional powers $N^5, N^7, \ldots$, but also the quartic-order correction to the coefficient of $N^3$. This is consistent with the fact that $A$ is independent of the matter boundary values in the fully coupled theory.

\subsubsection{Example with symmetric boundary values}

To illustrate explicitly how the additional powers of the lapse cancel, we consider the symmetric boundary configuration
\begin{align}
    a_i^2=a_f^2=:a_b^2,\qquad u_i=-\frac{u}{2},\qquad u_f=\frac{u}{2}.
\end{align}
For this configuration, the background scale factor and the linear matter solution are given by
\begin{align}
    a_{\mathrm{bg}}^2(t)=a_b^2+\mu N^2t(t-1),\qquad a_{\mathrm{bg}}^2(t)\chi_1(t)=a_b^2u\left(t-\frac{1}{2}\right).
\end{align}
Substituting these expressions into Eq.~\eqref{eq:probe_fourth_order} and expanding in powers of $N$, we obtain
\begin{align}\label{eq:probe_higher_lapse_terms}
    \lambda S_{\mathrm{m,on}}^{(4)}=\lambda\kappa u^4\left[-\frac{\mu a_b^2}{120}N-\frac{\mu^2}{560}N^3-\frac{\mu^3}{2520a_b^2}N^5+O(N^7)\right].
\end{align}
Similarly, substituting the solution~\eqref{eq:rho2_solution} into Eq.~\eqref{eq:BR_fourth_order} gives
\begin{align}\label{eq:BR_higher_lapse_terms}
    \lambda^2\Delta S_{\mathrm{BR}}^{(4)}=\lambda^2\kappa u^4\left[\frac{a_b^4}{3N}-\frac{\mu a_b^2}{30}N+\frac{\mu^2}{560}N^3+\frac{\mu^3}{2520a_b^2}N^5+O(N^7)\right].
\end{align}
At $\lambda=1$, the terms proportional to $N^3$ and $N^5$ cancel explicitly between Eqs.~\eqref{eq:probe_higher_lapse_terms} and \eqref{eq:BR_higher_lapse_terms}, and the higher-order terms also cancel by Eq.~\eqref{eq:general_backreaction_identity}.
Their sum is therefore
\begin{align}
    S_{\lambda=1}^{(4)}=\kappa u^4\left[\frac{a_b^4}{3N}-\frac{\mu a_b^2}{24}N\right],
\end{align}
which agrees with the exact quartic-order action~\eqref{eq:full_fourth_order} evaluated for the symmetric boundary configuration.

\bibliographystyle{JHEP}
\bibliography{citation}

\end{document}